# Core-Level Binding Energies, Chemical States, and Electronic Structure of Metal Sulfide Thin Films of $Eu_3S_4$, EuS, $HfS_2$, $MoS_2$, and $ReS_2$ Studied by Depth-Resolved XPS

Engin Ciftyürek[*,1], Zheshen Li[2] and Klaus Schierbaum[1,3]

[1] Department of Materials Science, Institute for Experimental Condensed Matter Physics, Heinrich Heine University of Düsseldorf, 40225 Düsseldorf, Germany.

[2] ASTRID2 Synchrotron Light Source, ISA, Centre for Storage Ring Facilities, Department of Physics and Astronomy, Aarhus University, Ny Munkegade 120, 8000 Aarhus C, Denmark.

[3] FES Sensor Technology GmbH, Krefeld, Germany.

* Correspondence: enginciftyurek@gmail.com, engin.ciftyuerek@hhu.de

## Abstract

Metal sulfides constitute an important class of functional materials for magnetic, electronic, optoelectronic, sensing and catalytic applications, in which surface chemical composition, metal–ligand coordination and electronic energy-level alignment govern interfacial properties. Here, a comprehensive comparative investigation of $Eu_3S_4$, EuS, $HfS_2$, $MoS_2$ and $ReS_2$ thin films is conducted using photon-energy-dependent synchrotron X-ray photoelectron spectroscopy (XPS), enabling nondestructive depth profiling of surface and subsurface chemical and electronic structures without ion sputtering. The investigation provides an extensive experimental determination and systematic literature comparison of Eu 4d, Hf 4f, Mo 3d, Re 4f, S 2p and O 1s core-level binding energies, chemical shifts, oxidation states, and chemical-state distributions. Comprehensive comparison tables compile experimentally determined spectroscopic parameters alongside reported literature values, facilitating the evaluation of chemical-state assignments across different materials, preparation methods, surface conditions and data acquisition depths. The combined analysis of europium, sulfur and oxygen core levels distinguishes intrinsic mixed valence in $Eu_3S_4$ from oxidation-related $Eu^{3+}$ contributions in formally divalent EuS. $HfS_2$ and $ReS_2$ exhibit pronounced near-surface oxygen enrichment and increasingly dominant metal–sulfur coordination at greater acquisition depths, while $MoS_2$ retains predominantly sulfide-associated $Mo^{4+}$ alongside minority oxide-associated $Mo^{6+}$ environments. Comparative S 2p and O 1s analyses reveal material-dependent variations in lattice sulfur coordination, undercoordinated sulfur, sulfur–sulfur bonding, oxygen incorporation, hydroxylation and surface adsorption. Valence-band spectroscopy establishes the respective contributions of localized Eu 4f states and hybridized transition-metal d–S 3p states to the occupied electronic structures. Valence-band positions and work functions are determined experimentally, and the corresponding ionization energies are derived to establish vacuum-referenced electronic energy alignment across the five sulfides. These electronic-energy parameters and orbital assignments are systematically evaluated against published experimental and theoretical findings, with particular attention to the influence of surface chemistry, specimen preparation and measurement conditions. The combined experimental investigation and extensive critical evaluation of published spectroscopic data provide a comprehensive reference for chemical-state identification, core-level spectral interpretation and electronic-structure characterization using both conventional laboratory-based XPS and synchrotron-based photoelectron spectroscopy, with broader implications for thin-film engineering, semiconductor interfaces, electrical contacts, surface functionalization and chemical sensing.

# 1. Introduction

## 1.1 Functional metal sulfides: surface chemistry and electronic structure

Metal sulfides constitute an important class of functional materials whose electronic, optical, magnetic, catalytic and sensing properties are governed by the interplay between crystal structure, chemical bonding, metal oxidation states and defect chemistry. Surface and subsurface chemical environments are particularly important because they govern interfacial charge transfer, molecular adsorption and chemical reactivity. The outermost atomic layers of a metal sulfide are the first to meet a deposited contact, an adsorbing molecule, or an electrolyte. Their composition can depart from that of the underlying crystal while the material retains its bulk structure. Sulfur loss, replacement of sulfur by oxygen, and adsorption and dissociation of water can thus change the chemical environment at a contact or reaction site without an obvious change in the bulk phase. In a catalyst, the small fraction of sites exposed at an edge can account for much of its reactivity [1, 2]. In a europium sulfide, trivalent europium near the surface can have a different chemical origin from trivalent europium in the crystal [3]. Which metal and sulfur environments are present where electrons are exchanged with the surroundings?

The five sulfides considered here allow the surface and subsurface chemical environments to be examined from two directions. $Eu_3S_4$ and EuS retain the same metal and ligand while differing in their formal europium valence states. $HfS_2$, $MoS_2$, and $ReS_2$ retain the disulfide stoichiometry and a layered framework while changing the metal, its coordination, and the filling of its d states [1, 4]. The sulfur core level can therefore be followed across the series even where the metal spectra have very different forms. The role of the metal spectrum is to identify which cation environments accompany a change at sulfur. Sulfur bonded to a europium ion, to a transition metal in an intact layer, or to a metal at a partially oxidized boundary can contribute within a comparatively narrow range of S 2p binding energies. Combined analysis of metal and sulfur core levels is therefore essential for differentiating changes in local coordination, chemical-state distributions and collective binding-energy shifts associated with surface and subsurface electronic environments [5–9].

The functional significance of sulfide surface chemistry has been demonstrated in catalytic and chemical-sensing applications. Jaramillo and co-workers related hydrogen-evolution activity in $MoS_2$ nanocatalysts to the number of exposed edge sites [2]. Late and co-workers used atomically thin $MoS_2$ transistors to measure the electrical response to adsorbed gases [10]. An earlier comparison of eight tungstates and molybdates by Çiftyürek and co-workers approached sulfur sensing from the opposite chemical direction, identifying $SrMoO_4$ as a promising resistive sensing material for sulfur-containing gases at high temperature [11]. Complementary investigations of nanostructured metal oxide sensors demonstrated the importance of surface chemical composition, cation oxidation states and gas–solid interactions in the electrical detection of $SO_2$ and $H_2S$ at elevated temperatures [12, 13]. More recently, investigations of $MgMoO_4$ and $NiWO_4$ chemiresistive microsensors combined X-ray photoelectron spectroscopy with electrical and microstructural characterization to examine the relationships between surface chemical states, cation redox processes, microstructural reconstruction and $SO_2$ sensing behavior [14]. Although the interaction of sulfur-containing gas molecules with oxide surfaces and sulfur coordination within sulfide lattices represent distinct chemical processes, these studies collectively emphasize the importance of identifying local sulfur environments and their interactions with metal sites when interpreting catalytic activity, adsorption and electronic transduction.

While $MoS_2$ has been extensively investigated by photoelectron spectroscopy, comparable spectroscopic investigations of $Eu_3S_4$, EuS, $HfS_2$, and $ReS_2$ remain relatively limited, particularly with respect to systematic depth-dependent chemical-state analysis. Furthermore, the availability of reference core-level binding energies in established spectroscopic databases varies considerably among these sulfides. Direct comparisons of their surface and subsurface chemical environments and electronic structures therefore remain challenging. Published binding energies are influenced by surface preparation, electrical referencing, instrumental resolution, and the depth sampled. Even two measurements on the same film can give different proportions of surface and subsurface sulfur. Existing studies of crystalline $HfS_2$, $MoS_2$, and $ReS_2$ provide valuable benchmarks for the underlying electronic structures. Their relevance to a processed film must be judged against the chemical state of the measured surface [6–8, 15]. X-ray photoelectron spectroscopy (XPS) distinguishes local environments through chemical shifts, spin–orbit splitting, multiplet structure, and satellite features. Our approach is to follow each metal from the survey spectrum to its resolved core levels, use sulfur to connect the compounds, and employ variable-photon-energy synchrotron photoelectron spectroscopy for nondestructive depth profiling of their chemical environments. The core-level analysis is complemented by valence-band spectroscopy, work function and ionization energy measurements to examine the relationships between chemical coordination and electronic energy-level alignment. The acquisition conditions attached to each spectrum are part of that comparison [16–19].

## 1.2 Europium sulfides (EuS and $Eu_3S_4$): mixed valence, electronic structure and functional applications

EuS provides the chemically simpler starting point for the europium pair. In the rock-salt crystal structure, charge balance with $S^{2-}$ gives $Eu^{2+}$ and a nominal half-filled $4f^7$ shell. The localized 4f electrons govern much of the magnetic character and contribute distinctive occupied-state intensity in photoemission. Eastman and co-workers compared the electronic spectra of EuO, EuS, and EuSe, distinguishing features associated with europium from those that evolve with the surrounding anion [3]. An intact EuS lattice supplies a divalent reference, whereas surface oxidation can introduce additional europium coordination environments and trivalent contributions. $Eu_3S_4$ changes the meaning of a trivalent signal. Charge balance requires one $Eu^{2+}$ and two $Eu^{3+}$ ions per formula unit in the simplest ionic description. Using synchrotron diffraction, Ohara and co-workers examined the charge ordering that develops upon cooling through the structural transition near 189 K [5, 20]. Mixed-valent lanthanide sulfide nanoparticles have also been investigated, extending the question of valence to materials with a large surface contribution [21]. Unlike EuS, $Eu_3S_4$ exhibits intrinsic mixed valence even in the absence of surface oxidation. Distinguishing lattice-associated $Eu^{3+}$ from $Eu^{3+}$ associated with oxygen-containing surface environments is therefore essential.

The combination of magnetic ordering and semiconducting properties makes europium sulfides attractive for spintronics, magnetic heterostructures and quantum technologies. EuS is a ferromagnetic semiconductor with a bulk Curie temperature of approximately 16.6 K. Hao and co-workers demonstrated electron-spin polarization of up to 85% using EuS tunnel barriers [22], while De Simoni and co-workers reported resistance variations of up to 900% in EuS-based superconducting spin valves [23]. These properties offer opportunities for spin-selective tunneling, cryogenic magnetic memories and superconducting spintronics. In contrast, $Eu_3S_4$ provides a model material for investigating the coupling between mixed valence, charge ordering, structural transitions and magnetic properties [5, 20, 21, 24]. Changes in Eu–S and Eu–O coordination are particularly relevant to these applications because they can modify interfacial electronic states, magnetic exchange and energy-level alignment. The photoemission signatures of $Eu^{2+}$ ($4f^7$) and $Eu^{3+}$ ($4f^6$) extend over several peaks because interactions between the core hole and open 4f shell produce multiple final states. Electron removal from the occupied 4f shell likewise generates characteristic multiplet structures. Reference spectra of EuS, $EuF_3$ and oxygen-coordinated Eu(III) compounds provide benchmarks for distinguishing europium valence and ligand environments. The shape and integrated spectral weight of the multiplet envelopes, including consistently assigned satellite contributions, are more informative than individual peak intensities [3, 9, 25].

Depth-dependent measurements, ligand identity and occupied 4f emission provide complementary criteria for identifying the origin of trivalent europium. Surface-enhanced $Eu^{3+}$ accompanied by oxygen-related contributions supports surface oxidation, whereas its persistence alongside lattice sulfur at greater acquisition depths is compatible with intrinsic mixed valence in $Eu_3S_4$. The formal $Eu^{2+}$:$Eu^{3+}$ ratio of 1:2 provides a stoichiometric benchmark, although measured multiplet spectral weights cannot be directly equated with ionic populations [5, 9, 20, 25]. Combined evaluation of the Eu 4d, S 2p and O 1s core levels and occupied valence-band states therefore provides a framework for differentiating intrinsic mixed valence from surface-induced changes in europium coordination.

## 1.3 Transition-metal sulfides ($HfS_2$, $MoS_2$ and $ReS_2$): structure, electronic properties and functional applications

$HfS_2$, $MoS_2$ and $ReS_2$ belong to the family of layered transition-metal dichalcogenides (TMDs), exhibiting distinct metal–sulfur coordination, d-electron configurations and electronic properties. In $HfS_2$, the metal occupies an octahedral site between sulfur planes. The formal Hf(IV) ion has a $5d^0$ configuration, and sulfur-derived states make an important contribution to the occupied valence band. Traving and co-workers combined photoemission and inverse photoemission to examine the occupied and unoccupied states of the layered crystal [6]. $HfS_2$ has attracted interest in nanoelectronics, field-effect transistors and near-infrared photodetection. Fu and co-workers demonstrated $HfS_2$ transistors with on/off current ratios exceeding $10^8$ and near-infrared phototransistors with photoresponsivities exceeding $3.08 \times 10^5$ A $W^{-1}$ [26]. However, environmental stability remains an important consideration because oxygen can replace part of the local sulfur coordination. Hf is formally tetravalent in both $HfS_2$ and $HfO_2$; consequently, Hf 4f chemical shifts can distinguish ligand environments without requiring an increase in formal hafnium valence. Thin-film oxidation studies and in situ microscopy demonstrate that oxidation can substantially alter the near-surface structure of $HfS_2$ [27, 28].

Mattinen and co-workers demonstrated atomic layer deposition (ALD) of $HfS_2$ and $ZrS_2$ [29], whereas the 15 nm $HfS_2$ film examined here was grown by the metalorganic chemical vapor deposition (MOCVD) process described by Glauber and co-workers [30]. In our earlier work with Zanders and co-workers, plasma-enhanced ALD produced $HfO_2$ films exhibiting considerable surface chemical stability under hydrogen, oxygen and water vapor, as investigated by near-ambient-pressure XPS at temperatures up to 500 °C [31]. For $HfS_2$, the corresponding question is how the proportion of oxygen-coordinated Hf changes with sampling depth. Combined depth-dependent analysis of Hf 4f and S 2p is particularly important because partial oxygen substitution and complete local sulfur replacement can both generate higher-binding-energy Hf contributions [28].

$MoS_2$ supplies a different electronic reference. In the common 2H structure, Mo exhibits trigonal-prismatic sulfur coordination, with a formal Mo(IV) $4d^2$ configuration. Momentum-resolved photoemission and electronic-structure calculations establish the importance of Mo 4d and S 3p states to the occupied bands. The transition to a direct optical gap in monolayer $MoS_2$ illustrates the influence of layer thickness on electronic excitations [7, 15, 32]. These properties have enabled applications in nanoelectronics, optoelectronics, chemical sensing and electrocatalysis. Radisavljevic and co-workers demonstrated single-layer $MoS_2$ field-effect transistors [33], while Lopez-Sanchez and co-workers reported monolayer photodetectors with photoresponsivities reaching 880 A $W^{-1}$ [34]. Its exposed edge sites and gas-responsive electronic properties further support applications in hydrogen-evolution catalysis and chemical sensing [2, 10]. In our work with Wree and colleagues, elemental sulfur supplied the chalcogen in an MOCVD process for $MoS_2$ [35]. In a related study with Mattinen and colleagues, we prepared molybdenum and tungsten oxides by ALD and investigated their gas-sensing properties [36]. These studies provide experimentally characterized sulfide and oxide reference systems for assessing chemically modified Mo environments.

Chemical-state assignments in $MoS_2$ must also account for intermediate coordination and sulfur vacancies. Oxygen substitution in the basal plane of monolayer $MoS_2$ has been observed at the atomic scale under ambient conditions [37]. Grünleitner and co-workers investigated the generation and passivation of sulfur vacancies using in situ X-ray photoelectron spectromicroscopy [38], while molybdenum oxysulfide films demonstrate the coexistence of oxygen and sulfur within the coordination sphere of Mo [39]. Such modifications are particularly relevant to electronic transport, molecular adsorption and catalytic activity. Combined analysis of Mo 3d, S 2p and O 1s therefore provides a basis for distinguishing metal oxidation, intermediate coordination and changes in the sulfur environment [7].

$ReS_2$ introduces structural distortion in addition to a different d-electron configuration. In its distorted 1T-type structure, formally $5d^3$ Re(IV) ions form Re–Re motifs along a preferred in-plane direction. Angle-resolved photoemission reveals direction-dependent occupied-band dispersion, while optical and vibrational studies have identified relatively weak thickness dependence for certain properties [8, 40, 41]. Its intrinsic in-plane anisotropy makes $ReS_2$ particularly attractive for directional electronic transport, polarization-sensitive photodetection and anisotropic optoelectronic devices. Liu and co-workers demonstrated few-layer $ReS_2$ transistors with carrier mobilities of approximately 40 $cm^2$ $V^{-1}$ $s^{-1}$, on/off current ratios of approximately $10^5$ and polarization-dependent photoresponses [42]. Sulfur-vacancy studies on $ReS_2$ transistors, together with investigations of anisotropy and surface electron accumulation, further emphasize the importance of local coordination and surface electronic potentials [43, 44]. In ALD-grown $ReS_2$ films, depth-dependent Re 4f and S 2p measurements can identify chemically modified environments even when the measured valence spectrum averages over crystallite orientations [45]. Understanding these surface and subsurface chemical environments is therefore essential for establishing relationships between sulfur coordination, electronic structure and the functional properties of $ReS_2$.

## 1.4 Surface and subsurface chemistry: sulfur coordination, defects and oxidation

The surface and subsurface chemistry of metal sulfides is governed by the interplay between local metal–sulfur coordination, sulfur nonstoichiometry, structural defects and interactions with environmental species. These processes can modify the local electronic structure, charge-carrier transport, magnetic interactions, surface reactivity and interfacial energy-level alignment without necessarily inducing a transformation of the underlying crystalline phase. Their chemical consequences, however, differ among the five sulfides investigated here. In EuS and $Eu_3S_4$, oxygen incorporation can modify europium coordination and the distribution of divalent and trivalent europium environments. In $HfS_2$, replacement of sulfur by oxygen can substantially alter local coordination while preserving the formal tetravalent state of hafnium. In $MoS_2$ and $ReS_2$, sulfur deficiency and oxygen incorporation can modify metal–ligand hybridization, defect-related electronic states and surface electronic potentials. Differentiating these processes is particularly important for understanding environmental stability and establishing relationships between surface chemistry and functional material properties [3, 9, 25, 27, 28, 37–41, 43, 44].

In europium sulfides, deviations from stoichiometric composition can have important consequences for magnetic and magnetotransport properties. Guilaran and co-workers demonstrated that sulfur deficiency in EuS thin films varied systematically with the deposition temperature, modifying electron concentrations and producing an anomalous Hall response associated with defect-mediated electron scattering [46]. Complementary investigations by De Siena and co-workers established that chemical modification of the $Eu^{2+}/Eu^{3+}$ distribution in EuS nanocrystals influenced their ferromagnetic properties [47]. These investigations demonstrate the importance of distinguishing intrinsic europium valence configurations from those arising from nonstoichiometry, impurity incorporation and surface oxidation, particularly when designing magnetic semiconductors, spin-filtering barriers and spintronic heterostructures.

In layered transition-metal sulfides, oxygen incorporation can be associated with both environmental degradation and functional interface engineering. Chae and co-workers demonstrated that unprotected $HfS_2$ field-effect transistors experienced severe degradation following two days of atmospheric exposure, whereas boron nitride-passivated devices maintained on/off current ratios of approximately $10^5$ for more than one week [27]. More recent investigations demonstrated that atmospheric humidity substantially accelerates the oxidation of $HfS_2$ and identified $Al_2O_3$ encapsulation as an effective protective strategy [48]. Conversely, Lai and co-workers employed controlled plasma oxidation to convert the surface of $HfS_2$ into a high-permittivity $HfO_2$ dielectric. Field-effect transistors fabricated using the resulting $HfO_2/HfS_2$ heterostructure exhibited an on/off current ratio exceeding $10^7$ and an interfacial trap density of $6 \times 10^{11}$ $cm^{-2}$ $eV^{-1}$ [49]. These findings illustrate how controlling the extent and spatial distribution of oxygen incorporation can transform an otherwise detrimental chemical degradation process into a functional interface-engineering strategy.

Sulfur-vacancy engineering has similarly demonstrated considerable potential for modifying the electronic and optoelectronic properties of $MoS_2$. Kim and co-workers reported that sulfur passivation through post-deposition annealing at 160 °C increased the field-effect mobility of monolayer $MoS_2$ transistors from 8 to 95 $cm^2\ V^{-1}\ s^{-1}$ while reducing the subthreshold swing from 0.21 to 0.10 $V\ dec^{-1}$ [50]. Shen and co-workers employed oxygen-incorporated chemical vapor deposition to promote Mo–O bonding at sulfur-vacancy sites, reporting enhanced photoluminescence, increased work function and reduced Schottky barrier heights to below 40 meV at metal/$MoS_2$ interfaces [51]. These investigations demonstrate that modifications of local sulfur and oxygen coordination can directly influence charge-carrier transport, optical emission and electrical contact properties.

Comparable relationships have been established in $ReS_2$. Dhakal and co-workers combined temperature- and polarization-dependent photoluminescence, oxygen plasma treatment and XPS to identify an additional optical emission associated with oxygen-containing sulfur-vacancy environments [52]. Shim and co-workers demonstrated oxygen-plasma-treated $ReS_2$ transistors and photodetectors exhibiting field-effect mobilities of 7.6 $cm^2\ V^{-1}\ s^{-1}$ and photoresponsivities reaching $2.5 \times 10^7\ A\ W^{-1}$ under their reported experimental conditions [53]. More recently, Peng and co-workers employed thermally induced oxygen defect engineering in $ReS_2$-based van der Waals heterojunctions, achieving a photoresponsivity of 0.64 $A\ W^{-1}$ at 785 nm and rise and decay times of 6.98 and 5.65 μs, respectively, in a self-powered $WSe_2/ReS_2$ photodetector [54]. These studies further illustrate the functional significance of oxygen-related chemical environments, defect-associated electronic states and interfacial charge transfer in sulfide-based optoelectronic devices.

The functional consequences of sulfur defects also extend to chemical sensing and electrocatalysis. Xu and co-workers demonstrated the participation of sulfur-vacancy sites in $ReS_2$ in molecular adsorption and electronic interactions with $O_2$ and $NH_3$ [43]. Liu and co-workers employed 4-nitrothiophenol to modify sulfur-vacancy sites in $MoS_2$, reducing the $NO_2$ detection limit to 10 ppb at 25 °C [55]. In electrocatalysis, Li and co-workers identified sulfur vacancies as active sites for hydrogen evolution in $MoS_2$, reporting an estimated intrinsic turnover frequency of 3.2 $s^{-1}$ and an optimum sulfur-vacancy concentration of approximately 7–10% under their investigated conditions [56]. Collectively, these studies demonstrate that the functional consequences of sulfur vacancies depend on their concentration, chemical termination, local coordination and the intended application.

The S 2p core level provides a common spectroscopic fingerprint for evaluating sulfur coordination across the five sulfides. Chemically shifted contributions can arise from sulfur atoms adjacent to structural defects, undercoordinated metal sites, mixed metal–oxygen–sulfur environments or oxidized sulfur species. Pető and co-workers demonstrated spontaneous oxygen substitution at sulfur sites in monolayer $MoS_2$ under ambient conditions [37], while Grünleitner and co-workers employed synchrotron-based X-ray photoelectron spectromicroscopy to investigate sulfur-vacancy generation and subsequent oxygen passivation [38]. A sulfur vacancy itself, however, does not generate an S 2p photoelectron signal. Chemically shifted sulfur contributions instead reflect modifications of the electronic and coordination environments of the remaining sulfur atoms. Their integrated spectral fractions therefore represent distinguishable sulfur chemical environments rather than absolute sulfur-vacancy concentrations [57, 58].

Oxygen incorporation introduces further chemical complexity through the formation of metal oxides, mixed metal oxysulfide environments, chemisorbed oxygen species and hydroxylated surface structures. In our earlier synchrotron XPS investigation of $WO_3$, O 1s contributions at 530.30, 531.10 and 532.21 eV were assigned to lattice oxygen, chemisorbed oxygen and water/hydroxyl species, respectively, at 25 °C [59]. Increasing the temperature to 250 °C increased the relative chemisorbed oxygen contribution from 27.01% to 40.33%, illustrating the sensitivity of surface oxygen populations to environmental and operational conditions. Nevertheless, O 1s binding-energy assignments established for one material cannot be directly transferred to another solely on the basis of binding-energy similarities. Idriss highlighted the limitations of directly attributing O 1s contributions near 531–532 eV to oxygen vacancies, particularly in materials exposed to atmospheric water and hydroxylation [60]. Complementary evaluation of O 1s, S 2p and the corresponding metal core levels is therefore essential for distinguishing metal–oxygen coordination, mixed oxysulfide environments and adsorbed oxygen-containing species.

The relationships between surface chemical states and functional material properties have also been investigated extensively in our previous studies of semiconducting metal oxides. Synchrotron-based XPS, ultraviolet photoelectron spectroscopy (UPS) and near-ambient-pressure XPS were employed to investigate the evolution of the surface chemical and electronic structures of $SnO_2$ and $WO_3$ under conditions relevant to gas sensing [61]. More recently, our combined operando XPS, mass spectrometry and electrochemical impedance spectroscopy investigation of amorphous–crystalline $SnO_2$ thin films established the predominant participation of chemisorbed oxygen in CO oxidation at 200 °C, with no measurable contribution from lattice oxygen within the sensitivity limits of the experiments [62]. Our collaborative investigations of CVD-grown $WO_3$, engineered-porosity ZnO and plasma-enhanced ALD-grown ZnO further demonstrated the importance of processing conditions, surface morphology and chemical composition in governing gas–solid interactions [63–65].

Corresponding considerations are relevant to metal sulfides, particularly layered transition-metal sulfides, in which exposed basal planes, crystallite edges, grain boundaries and structural defects can exhibit different susceptibilities to oxygen incorporation, molecular adsorption and chemical degradation. Chemically modified environments may therefore be distributed both laterally across the material surface and vertically within the subsurface structure. Establishing their distribution is particularly important for nanoscale sulfide films used in magnetic, electronic, optoelectronic, sensing and catalytic devices. Photon-energy-dependent synchrotron XPS enables nondestructive investigation of these chemical environments by systematically varying the photoelectron kinetic energy and effective information depth, without introducing the preferential sputtering, reduction or structural damage potentially associated with ion-sputtering-based depth profiling. The combined depth-dependent investigation of metal core levels, S 2p and O 1s consequently provides a framework for distinguishing intrinsic lattice coordination from surface-induced chemical modifications and establishing relationships between local chemical environments, electronic structure and material functionality.

## 1.5 Variable-energy synchrotron photoelectron spectroscopy and nondestructive depth profiling

Variable-energy synchrotron X-ray photoelectron spectroscopy (XPS) enables nondestructive investigation of the surface and subsurface chemical and electronic structures of functional materials. By systematically varying the incident photon energy, the kinetic energies and attenuation lengths of emitted photoelectrons can be controlled, providing access to different data acquisition depths. This capability is particularly important for metal sulfides because conventional ion-sputtering-based depth profiling can introduce preferential sulfur removal, chemical reduction and structural modifications. Ma and co-workers demonstrated that argon-ion irradiation of monolayer $MoS_2$ resulted in an approximately 10% decrease in sulfur content, accompanied by nearly 80% quenching of its photoluminescence [66]. Variable-energy synchrotron XPS therefore provides important advantages for investigating native surface and subsurface chemical environments without introducing sputtering-induced modifications [16, 67, 68].

The technological significance of nondestructive depth profiling has been demonstrated in chemical sensors, superconducting quantum devices, semiconductor heterostructures and energy-storage systems. In our previous synchrotron-based investigation of $WO_3$, photon energies of 100, 300, 600 and 1000 eV were employed to investigate depth-dependent surface chemistry and tungsten oxidation states [61]. McLellan and co-workers employed variable-energy XPS to differentiate native tantalum oxide and subsurface suboxide environments in materials used for superconducting quantum circuits [69].

Narayanan and co-workers combined soft and hard X-ray photoelectron spectroscopy to investigate lithium/$Li_6PS_5Cl$ interfaces relevant to all-solid-state batteries [70], while Yasuno and co-workers demonstrated the capabilities of high-energy synchrotron photoelectron spectroscopy at photon energies reaching 30 keV for investigating deeply buried semiconductor interfaces [71]. Pan [72] reviewed the use of synchrotron X-ray techniques to study passive films on industrial alloys. These investigations highlight the importance of depth-resolved chemical and electronic characterization in understanding surface and interface functionality.

Quantitative interpretation of photon-energy-dependent spectra requires consideration of electron attenuation lengths, photoionization cross sections and analyzer transmission functions. Each spectrum represents an attenuation-weighted contribution from overlapping depths rather than an isolated atomic layer. The data acquisition depth is defined here as the depth accounting for 95% of the detected photoelectron intensity under the specified acquisition conditions [16, 67, 68]. Different core levels acquired at the same incident photon energy exhibit different photoelectron kinetic energies and consequently different data acquisition depths. Furthermore, photon-energy-dependent variations in valence-band spectral intensities can reflect differences in the photoionization cross sections of Eu 4f, transition-metal d and S 3p states in addition to changes in surface sensitivity [3, 7, 8, 67, 73].

Reliable interpretation of depth-dependent chemical states additionally requires consistent binding-energy referencing, consideration of potential charging effects and physically constrained spectral decomposition. These considerations are particularly important for interpreting the Eu 4d multiplet structure, the Hf 4f and Re 4f spin–orbit doublets, the overlapping Mo 3d/S 2s emissions and chemically shifted S 2p and O 1s contributions. Background selection, peak-shape constraints, spin–orbit splitting and branching ratios influence the relative spectral fractions assigned to individual chemical environments, whereas energy referencing affects their reported binding energies [17, 57, 58, 74–77].

In the present investigation, complementary depth-dependent analysis of the Eu 4d, Hf 4f, Mo 3d, Re 4f, S 2p and O 1s core levels, together with photon-energy-dependent valence-band spectroscopy, provides a nondestructive framework for establishing relationships between cation valence, metal–sulfur coordination, surface oxidation, defect chemistry and electronic structure.

## 1.6 Chemical-state–electronic structure relationships: scientific motivation and objectives

The electronic properties of metal sulfides are governed by the interplay between local metal–sulfur coordination, cation electronic configurations, orbital hybridization and defect chemistry. Whereas core-level photoelectron spectroscopy provides information on oxidation states and local chemical environments, valence-band spectroscopy reveals the occupied electronic states associated with these environments. In EuS and $Eu_3S_4$, localized Eu 4f states constitute important contributions to the occupied electronic structure. In $HfS_2$, $MoS_2$ and $ReS_2$, hybridized transition-metal d and S 3p states reflect their distinct metal–sulfur coordination and formal $d^0$, $d^2$ and $d^3$ configurations, respectively. Comparative investigations of transition-metal dichalcogenides and tin sulfides provide valuable spectroscopic benchmarks for interpreting these electronic structures and their energy-level alignment [3, 6–8, 15, 78, 79].

The functional significance of surface chemical modifications has been demonstrated through their influence on electronic energy levels and interfacial charge transport. Lee and co-workers reported an increase in the work function of monolayer $MoS_2$ from 4.04 to 4.47 eV following oxygen exposure [80], while Kim and co-workers identified work-function variations of approximately 0.2 eV associated with the removal of adsorbed surface species [81]. McDonnell and co-workers demonstrated that defect-related chemical environments in $MoS_2$ could produce local Fermi-level variations approaching 1 eV, substantially influencing metal–semiconductor contact properties [82]. Park and co-workers experimentally determined a work function of approximately 4.80 eV for $ReS_2$ and highlighted the importance of electrode selection and Fermi-level pinning [83]. Furthermore, Chiu and co-workers determined valence-band and conduction-band offsets of 0.83 and 0.76 eV, respectively, in $MoS_2/WSe_2$ heterojunctions, demonstrating the technological importance of accurate electronic energy-level characterization [84].

In earlier studies of molybdates and tungstates, we related high-temperature responses to sulfur-containing gases to changes in surface chemistry and microstructure [11]. In our subsequent investigation of MgO-modified $SrMoO_4$, complementary XPS, UPS, optical absorption spectroscopy and electrical measurements were employed to establish relationships between local chemical coordination, work function, optical band gap and electronic transport. Magnesium incorporation was associated with a reduction in the estimated optical band gap from 3.7 to 3.2 eV, together with changes in the measured work function and improved hydrogen-sensing performance [85].

Contact materials also affect sensor response. Studies of Pt and Pt–Zr electrodes linked interfacial stability and microstructure to their electrical properties [86, 87]. Related work examined chemical stability and hydrogen sensing in pyrochlores and oxide nanocomposites [88–90] and the role of electrode interfaces in microsensor operation [13, 91]. More recently, our investigations of $WO_3$, $MoO_3$ and $SnO_2$ combined measurements of surface stoichiometry, work function and valence-band electronic structure under different environmental conditions [92], while collaborative work on $SnO_2$ thin-film transistors extended these investigations toward semiconductor device functionality [93]. The complementary determination of the valence-band maximum (VBM), work function ($\Phi$) and ionization energy (IE) places the upper occupied states and the Fermi level on a common vacuum scale. The work function and ionization energy are defined as $\Phi = E_{vac} - E_F$ and $IE = E_{vac} - E_{VBM}$, respectively [94]. It follows that

$$IE = \Phi + (E_F - E_{VBM})$$

In a metal, occupied states extend to the Fermi level. In a semiconductor with the Fermi level in the gap, removal of an electron from the valence-band edge requires the additional energy separating that edge from the Fermi level. Their complementary determination provides insight into variations in Fermi-level position and vacuum-referenced valence-band energies associated with surface stoichiometry, defect populations, molecular adsorption and interfacial dipoles [7, 79, 94, 95].

We relate the surface and subsurface chemical environments of $Eu_3S_4$, EuS, $HfS_2$, $MoS_2$ and $ReS_2$ to their occupied electronic structures and vacuum-referenced energy-level alignment. We address four objectives.

1. Compare the Eu 4d, Hf 4f, Mo 3d, Re 4f and S 2p binding energies, chemical shifts, spin–orbit splittings, multiplet contributions and fitted chemical-state fractions.
2. Track changes in metal–sulfur coordination with sampling depth and interpret the metal and sulfur spectra alongside O 1s measurements.
3. Identify occupied states near the valence edge, measure work functions and valence-band onsets, and derive ionization energies.
4. Compare the experimental core-level parameters, orbital assignments and vacuum-referenced energies with published measurements and calculations.

Together, these comparisons address how far the surface chemistry of each film can be inferred from a single core level and how it relates to the energies of occupied states.

# 2. Experimental

## 2.1 Specimens, deposition, and transfer

We investigated five metal sulfide thin films by X-ray photoelectron spectroscopy (XPS). Table 1 summarizes the deposition conditions, film thicknesses and handling of the specimens. The bulk reference structures were cubic $Th_3P_4$-type $Eu_3S_4$ [5], rock-salt EuS [3], 1T-$HfS_2$ [6], 2H-$MoS_2$ [7, 15] and distorted 1T-$ReS_2$ [8, 41]. $Eu_3S_4$ and EuS were deposited on Si(100) by metalorganic chemical vapor deposition (MOCVD) using the europium(III) amidinato precursor $Eu(dpamd)_3$ and elemental sulfur ($S_8$). Beer et al. reported related precursor-dependent growth of europium sulfides [96]. The substrate temperature was 500 °C for $Eu_3S_4$ and 600 °C for EuS. Both films were 50 nm thick. Matching the substrate, precursor chemistry and thickness facilitated comparison of the Eu 4d spectra. Stoichiometric $Eu_3S_4$ contains $Eu^{2+}$ and $Eu^{3+}$ in a 1:2 ratio [5], whereas Eu is formally divalent in EuS [3].

The 15 nm $HfS_2$ film was grown on Si at 400 °C by the $H_2S$-free MOCVD method described by Glauber et al. [30]. In this process, the nitrogen-coordinated hafnium precursor $[Hf(TMSAEDMA)(NMe_2)_3]$ reacts with elemental sulfur. The ligand is derived from N-trimethylsilylaminoethane-N′,N′-dimethylamine (TMSAEDMA).

The $MoS_2$ and $ReS_2$ films were supplied by the University of Helsinki, Finland. Both were grown by atomic layer deposition (ALD) using hydrogen sulfide ($H_2S$) as the sulfur source. The $MoS_2$ film was grown at 300 °C in 2000 ALD cycles (run L5507) using tris(2,2,6,6-tetramethylheptane-3,5-dionato)molybdenum(III), $Mo(thd)_3$, as the metal precursor [97, 98]. The nominal thickness of approximately 15 nm was estimated from energy-dispersive X-ray spectroscopy (EDS) data using the bulk density of $MoS_2$. For this rough film, the estimate corresponds to the thickness of a uniform layer with the same mass per unit area.

$ReS_2$ was deposited at 400 °C in 300 ALD cycles (run L5209) using rhenium pentachloride ($ReCl_5$) and $H_2S$ [45, 98]. X-ray reflectivity (XRR) gave a film thickness of approximately 15 nm. The atomic force microscopy (AFM) images in the preparation records [98] show $MoS_2$ on Si and $ReS_2$ on both Si and $Al_2O_3$. The $ReS_2$ surface was smoother on Si than on $Al_2O_3$.

In the published $MoS_2$ process, Mattinen et al. [97] used an F-120 reactor at approximately 5 mbar and maintained the $Mo(thd)_3$ source at 115 °C. Nitrogen served as the carrier and purge gas at 400 standard cubic centimeters per minute (sccm). The $H_2S$ flow setting was 7 sccm, calibrated under continuous flow. Each cycle consisted of a 0.5 s $Mo(thd)_3$ pulse, a 1 s $N_2$ purge, a 2 s $H_2S$ pulse and a second 1 s $N_2$ purge. For $ReS_2$ growth at 400 °C, Hämäläinen et al. [45] used an F-120 reactor at 10 mbar with $N_2$ as the carrier and purge gas. They sublimed $ReCl_5$ at 110 °C and set the $H_2S$ flow to 10 sccm under continuous-flow conditions. The $ReCl_5$ and $H_2S$ pulses each lasted 1 s, with a 1 s $N_2$ purge after each pulse.

Other growth routes include ALD of $HfS_2$ [29] and chemical vapor deposition of $MoS_2$ [99–101]. Mild annealing converted amorphous tungsten sulfide to crystalline $WS_2$ [102], and changes in plasma-enhanced ALD conditions produced either amorphous $MoS_x$ or crystalline $MoS_2$ [103]. All five films were exposed to ambient air before XPS analysis. We acquired the spectra without ion sputtering. For depth profiling, we varied the incident photon energy to change the kinetic energy of the emitted photoelectrons and hence the data acquisition depth. This approach allowed us to compare surface and subsurface chemical environments without removing material.

**Table 1.** Deposition conditions, film thicknesses, sample handling and reference crystal structures of the five sulfide films.

| Parameter | $Eu_3S_4$ | $EuS$ | $HfS_2$ | $MoS_2$ | $ReS_2$ |
|---|---|---|---|---|---|
| **Deposition method** | MOCVD | | MOCVD | ALD | ALD |
| **Metal precursor** | $Eu(dpamd)_3$ | | $[Hf(TMSAEDMA)(NMe_2)_3]$ | $Mo(thd)_3$ | $ReCl_5$ |
| **Sulfur source** | Elemental sulfur ($S_8$) | | Elemental sulfur | Hydrogen sulfide ($H_2S$) | |
| **Substrates in preparation records** | Si(100) | | Si | Si (AFM) | Si and $Al_2O_3$ (AFM) |
| **Substrate temperature (°C)** | 500 | 600 | 400 | 300 | 400 |
| **Film thickness (nm)** | 50 | 50 | 15 | ≈15 | ≈15 |
| **Air exposure before XPS** | Yes | Yes | Yes | Yes | Yes |
| **Surface preparation** | All five films were analyzed without ion sputtering. | | | | |
| **Reference bulk structures and formal cation oxidation states** | | | | | |
| **Crystal structure** | Cubic $Th_3P_4$ type | Rock salt | 1T | 2H | Distorted 1T |
| **Space group** | $I\bar{4}3d$ | $Fm\bar{3}m$ | $P\bar{3}m1$ | $P6_3/mmc$ | $P\bar{1}$ |
| **Formal valence** | $Eu^{2+}$, $Eu^{3+}$ (1:2) | $Eu^{2+}$ | $Hf^{4+}$ | $Mo^{4+}$ | $Re^{4+}$ |

## 2.2 Synchrotron measurements and energy referencing

Photoelectron spectra were acquired at the MATLine beamline of the ASTRID2 synchrotron radiation facility, Aarhus University, Denmark, using monochromatized synchrotron radiation and a SPECS PHOIBOS hemispherical electron-energy analyzer [104, 105]. The analyzer was operated in fixed analyzer transmission (FAT) mode with the LargeArea lens setting of 1.5 kV, a 3 × 20 mm entrance slit, a detector voltage of 1600 V and an analyzer work-function setting of 5.426 eV.

We acquired survey spectra of all five films at a photon energy of 650 eV. At 340 eV, we measured Eu 4d in $Eu_3S_4$ and EuS and the overlapping Mo 3d and S 2s signals in $MoS_2$. For these three films, we used 230 and 360 eV for S 2p, 610 eV for O 1s and 350 eV for C 1s. For $HfS_2$, we recorded Hf 4f spectra at 85 and 570 eV and S 2p spectra at 230, 360, 570 and 700 eV. For $ReS_2$, we recorded Re 4f spectra at 100, 200, 570 and 700 eV and S 2p spectra at 260, 320 and 700 eV. For both $HfS_2$ and $ReS_2$, the photon energies were 700 eV for O 1s and 485 eV for C 1s. The analyzer pass energy was 30 eV for high-resolution core-level spectra, 30 or 80 eV for surveys and 1 or 30 eV for secondary-electron cutoff (SECO) spectra, depending on the specimen.

A clean-metal Fermi edge established the instrumental energy scale. For core-level comparisons, we referenced the spectra to the hydrocarbon C 1s peak at 284.80 eV, except for the $HfS_2$ S 2p series [17, 74, 106–109]. The C 1s offsets were +0.10 eV for $Eu_3S_4$ and EuS, +0.50 eV for the other $HfS_2$ core levels, +0.40 eV for $MoS_2$ and +0.90 eV for $ReS_2$. For all four $HfS_2$ S 2p spectra, we retained the original energy scale referenced to the Fermi level of Au without applying an additional C 1s shift. No active charge neutralization was used. Repeated scans were averaged separately at each photon energy. Tests of up to 30 successive scans at a single position showed no detectable change in peak position, width or relative intensity under the conditions tested.

The experimental energy resolution depends on the monochromator bandwidth, analyzer pass energy and slit settings [16, 110].

Variable photon energy changes the photoelectron kinetic energy and, consequently, its attenuation length without material removal. The data acquisition depth, $d_{95}$, is defined as the distance below the surface from which 95% of the detected signal for a particular core level originates [67, 111]. We estimated the inelastic mean free path (IMFP) for each core level using the NIST framework [67, 111]. Spectra at different photon energies sample overlapping depths. Under a normal-emission exponential attenuation approximation using the inelastic mean free path $\lambda$, the intensity from depth z is proportional to $\exp(-z/\lambda)$. For a homogeneous, effectively semi-infinite specimen, this gives

$$d_{95} = -\lambda \ln(0.05) \approx 3\lambda$$

For a uniform film of thickness t, integration over the film alone gives

$$d_{95} = -\lambda \ln[0.05 + 0.95 \exp(-t/\lambda)]$$

The $ReS_2$ film thickness of approximately 15 nm, determined by X-ray reflectivity (XRR), was used to calculate the 95% data acquisition depths ($d_{95}$) at normal emission. The inelastic mean free paths were estimated using the TPP-2M model with 19 valence electrons per $ReS_2$ formula unit. For the Re 4f calculations, the input parameters were a mass density of 7.58 g $cm^{-3}$, a molar mass of 250.327 g $mol^{-1}$ and a band gap of 1.20 eV. The corresponding input parameters for the S 2p calculations were 7.6 g $cm^{-3}$, 250.33 g $mol^{-1}$ and 1.40 eV, respectively. The resulting estimated data acquisition depths ranged from 1.41 to 3.99 nm for Re 4f and from 1.45 to 3.46 nm for S 2p over the investigated photon-energy ranges.

## 2.3 Peak fitting and chemical-state fractions

High-resolution metal, sulfur and oxygen core-level spectra were decomposed into chemically assigned contributions using Voigt or pseudo-Voigt line shapes. The background was chosen for each spectral region, as specified below [58, 75, 76, 112]. Table 2 summarizes the fitting constraints. The allowed splittings, integrated area ratios and linewidth relationships depended on the core level. Film-specific fitting parameters accompany the results [77]. Hf 4f was represented by pseudo-Voigt doublets with equal spin–orbit partner widths, a $4f_{7/2}$:$4f_{5/2}$ area ratio of 4:3 and a separation of 1.66–1.67 eV. Re 4f was represented by two Voigt doublets, sharing the spin–orbit splitting and branching ratio within each spectrum. Mo 3d was fitted using $Mo^{4+}$ and $Mo^{6+}$ Voigt doublets together with an independent S 2s singlet because S 2s overlaps the Mo 3d spectral region. Each S 2p doublet was constrained to a 1.18 eV spin–orbit splitting, equal partner widths and a $2p_{3/2}$:$2p_{1/2}$ area ratio of 2:1. The O 1s spectra were represented by three pseudo-Voigt singlets, whose chemical assignments were evaluated alongside the metal and sulfur regions. The Eu 4d spectra of EuS and $Eu_3S_4$ were fitted over 125.10–150.10 eV. Each effective $Eu^{2+}$ and $Eu^{3+}$ doublet comprised two pseudo-Voigt components (70% Gaussian and 30% Lorentzian) with an integrated $4d_{5/2}$:$4d_{3/2}$ area ratio of 3:2. The allowed spin–orbit separation was 4.70–6.50 eV and the $4d_{3/2}$:$4d_{5/2}$ FWHM ratio was 0.80–1.25 [9, 25].

**Table 2. Core-level fitting constraints and fitted ranges. Ratios follow the spin–orbit partner order in parentheses. The two Re 4f doublets shared a fitted ratio at each photon energy. For Mo 3d, the optimum $3d_{3/2}$-to-$3d_{5/2}$ ratio was at the lower end of the tested range (0.60–0.70). NA indicates a singlet.**

| Core level | Model / components | Spin–orbit splitting (eV) | Integrated area ratio |
| --- | --- | --- | --- |
| Eu 4d | 2 effective pseudo-Voigt doublets: $Eu^{2+}$ and $Eu^{3+}$ | 4.70–6.50 | 3:2 (5/2:3/2) |
| Hf 4f | Pseudo-Voigt doublets | 1.66–1.67 | 4:3 (7/2:5/2) |
| Mo 3d + S 2s | 2 Voigt doublets + independent S 2s singlet | 3.14 | 1:0.60 (5/2:3/2) |
| Re 4f | 2 Voigt doublets | 2.41–2.43 | (1.37–1.94):1 (7/2:5/2) |
| S 2p | Spin–orbit doublets | 1.18 | 2:1 (3/2:1/2) |
| O 1s | 3 pseudo-Voigt singlets | NA | NA |

We calculated the relative chemical-state fraction $f_i$ from the integrated, background-subtracted area $A_i$ of component i. The denominator includes all contributions assigned to the same element and core level.

$$f_i\ (\%) = 100\, A_i / \Sigma A_j$$

Both spin–orbit partners contribute to $A_i$ for each doublet. Mo 3d fractions exclude the overlapping S 2s signal, while O 1s fractions refer only to the detected oxygen signal. The Eu 4d fractions quantify the relative spectral weight of the effective $Eu^{2+}$ and $Eu^{3+}$ envelopes. These fractions are depth-weighted chemical-state contributions, not independently measured bulk atomic concentrations. Cross-element atomic ratios require additional photoionization cross-section, analyzer-transmission and attenuation corrections [58, 73, 77, 113].

## 2.4 Valence-band and secondary-cutoff analysis

For the valence-band (VB) and secondary-electron cutoff measurements analyzed in Section 3.6, we used photon energies of 50, 150 and 250 eV for $HfS_2$, 150 and 250 eV for $ReS_2$, 50, 100 and 200 eV for $Eu_3S_4$, and 50 and 150 eV for $MoS_2$. For EuS, we paired the VB onsets measured at 150 and 250 eV with the work function determined from the 150 eV cutoff. The energy separation between the Fermi level ($E_F$) and the valence-band maximum ($E_{VBM}$) was determined by linear extrapolation of the leading valence-band edge to its background baseline. Photon-energy-dependent changes in the relative intensities of the occupied states were interpreted considering both the changing subshell photoionization cross sections and the changing data acquisition depth [73]. The effective surface work function ($\Phi$) was determined from the spectral width between the calibrated Fermi reference and the secondary-electron cutoff on a common bias-corrected kinetic-energy scale. A negative specimen bias separated the sample cutoff from the analyzer threshold. The recorded bias was −9.45 V for the europium sulfides and $MoS_2$ and −9.35 V for $ReS_2$. The measured width, rather than the analyzer work-function setting, determines the specimen work function [94].

$$\Phi = h\nu - (E_{k,F} - E_{k,SECO}) = E_{vac} - E_F$$

The vacuum-referenced ionization energy (IE) was calculated by combining the work function and the Fermi-to-valence-band separation.

$$IE = E_{vac} - E_{VBM} = \Phi + (E_F - E_{VBM})$$

The work function is measured from the Fermi level and the ionization energy from the occupied valence edge. For $HfS_2$, $Eu_3S_4$, EuS and $MoS_2$, the spreads across photon energies are sample standard deviations. We evaluated each ionization energy from the corresponding onset and work function before averaging. The two EuS estimates share the same cutoff. For $ReS_2$, the onset uncertainty (±0.03 eV) is half the difference between the two estimates. Combining it in quadrature with the adopted cutoff uncertainty (±0.05 eV) gives ±0.06 eV for the ionization energy. These measures of spread do not include a common systematic error in energy referencing. Rounding individual energies to 0.01 eV can affect the last digit of a displayed sum or mean. A sample bias of −9.00 V was applied during acquisition of the secondary-electron cutoff spectrum of $HfS_2$. This bias was accounted for in the determination of the work function.

# 3. Results and discussion

We first identify the elements and overlapping spectral regions in the survey scans. We then compare the fitted metal, sulfur and oxygen core levels to distinguish changes in chemical coordination from shifts in binding energy. The valence spectra and secondary-electron cutoffs place the occupied states on a common energy scale for the comparison in Section 4.

## 3.1 Survey spectra and elemental composition

Figure 1 compares surveys acquired at 650 eV. Each spectrum identifies the metal and sulfur emissions alongside surface oxygen and carbon. The relative peak heights depend on the photon energy, subshell cross sections, analyzer transmission and electron attenuation [58, 67, 68, 73, 75, 76, 114]. We use the surveys to identify the regions that require higher resolution. We aligned the surveys to C 1s at 284.80 eV. This convention permits comparison on a common nominal scale [74, 106–109]. For $Eu_3S_4$ and EuS, overlap with Eu $4p_{1/2}$ introduces an additional contribution to the reference envelope. Within-spectrum separations are invariant under the applied shift. A photon energy of 650 eV covers all five metal regions and O 1s [104, 105, 110]. We used separate high-resolution measurements to examine overlapping survey features. Changing photon energy shifts a normal Auger feature on a binding-energy axis while leaving a referenced photoelectron peak at the same binding energy. This distinction is particularly useful for identifying the O KLL contribution in the Eu 4d region [67, 73, 115].

### 3.1.1 Hafnium disulfide ($HfS_2$)

The survey spectrum of $HfS_2$ (Figure 1(a)) is dominated by the characteristic Hf 4f emission at approximately 17.3 eV, accompanied by Hf 5p, Hf 4d, Hf 4p, S 2p, and S 2s contributions. The sulfur-derived S 2p emission observed at approximately 161.8 eV is consistent with metal–sulfur coordination. The Hf 4d region partially overlaps the S 2s emission, whereas the Hf 4p region may contain contributions from the C KLL Auger envelope at the selected excitation energy. The O 1s and C 1s emissions observed at approximately 530.3 and 284.8 eV, respectively, demonstrate the presence of oxygen-containing and carbon-containing environments within the investigated near-surface region. The oxygen contribution is particularly relevant considering the high oxygen affinity of hafnium and the susceptibility of $HfS_2$ to atmospheric oxidation and oxygen incorporation. Previous investigations of $HfS_2$ thin films have demonstrated the development of oxygen-containing hafnium coordination environments during film preparation and subsequent atmospheric exposure [6, 29, 30, 116]. The formation of native hafnium oxide and mixed hafnium oxysulfide environments can modify the local chemical coordination, occupied electronic structure, surface potential, and electron-removal energies without necessarily eliminating the underlying sulfide phase. The coexistence of pronounced hafnium- and sulfur-related emissions with a detectable O 1s contribution therefore establishes the elemental basis for investigating the chemical heterogeneity of the $HfS_2$ surface. The relationship between oxygen incorporation, sulfur coordination, and the evolution of the hafnium chemical environment with increasing data acquisition depth is subsequently examined through the high-resolution Hf 4f, S 2p, and O 1s spectra in Sections 3.2–3.4.

### 3.1.2 Rhenium disulfide ($ReS_2$)

The survey spectrum of $ReS_2$ (Figure 1(b)) exhibits the characteristic Re 4f emission at approximately 42.3 eV, accompanied by Re 5p, Re 4d, Re 4p, S 2p, and S 2s contributions. The sulfur-derived S 2p envelope exhibits a maximum near 163.3 eV on the aligned survey-energy scale. The characteristic Re 4f and S 2p emissions constitute the principal spectroscopic fingerprints of rhenium–sulfur coordination, consistent with previously reported photoelectron spectroscopy investigations of $ReS_2$ [8, 41, 53]. The spectrum additionally exhibits O 1s and C 1s contributions at approximately 531.8 and 284.8 eV, respectively. The oxygen emission is less pronounced relative to the dominant metal core-level contribution than in $HfS_2$, indicating a difference in the relative spectral contributions of oxygen-containing environments within the investigated near-surface regions. Quantitative comparison of the oxygen concentrations requires consideration of orbital-specific photoionization cross sections and electron attenuation lengths [67, 73, 114]. The simultaneous detection of pronounced rhenium- and sulfur-related emissions and oxygen-related contributions demonstrates the coexistence of characteristic sulfide environments with oxygen-containing surface species following atmospheric exposure. Potential sulfur-deficient rhenium environments and mixed Re–O–S coordination, together with their distribution across the investigated data acquisition depths, are evaluated through the resolved Re 4f, S 2p, and O 1s spectra.

### 3.1.3 Europium(II,III) sulfide ($Eu_3S_4$)

Figure 1(c) shows the Eu 4d, Eu 4p, S 2p and S 2s emissions of $Eu_3S_4$. At the selected excitation energy of 650 eV, Eu 4d constitutes the principal accessible europium core-level region for chemical-state analysis, since the Eu $3d_{5/2}$ and Eu $3d_{3/2}$ emissions, located at approximately 1125–1135 and 1155–1165 eV, respectively, are energetically inaccessible. The Eu 4d spectral region exhibits a complex multiplet structure arising from interactions between the photoemission-induced 4d core hole and the partially occupied Eu 4f shell. These interactions produce characteristic spectral distributions associated with the $Eu^{2+}$ ($4f^7$) and $Eu^{3+}$ ($4f^6$) electronic configurations. Consequently, Eu 4d provides an important spectroscopic region for distinguishing the intrinsic mixed-valence configuration of $Eu_3S_4$, with a formal $Eu^{2+}$:$Eu^{3+}$ ratio of 1:2, from the formally divalent europium configuration of EuS [3, 5, 9, 20, 21, 25, 117]. At the survey excitation energy of 650 eV, particular consideration must be given to the energetic proximity and partial overlap between the Eu 4d photoelectron multiplet envelope and the O KLL Auger emission. The Eu 4d contributions extend approximately across the 125–145 eV binding-energy region, whereas the principal O KLL Auger transitions, characterized by kinetic energies of approximately 505–510 eV, appear near 140–145 eV on the nominal binding-energy scale at 650 eV excitation. Both processes may therefore contribute to the $Eu_3S_4$ survey feature near 136.3 eV.

### 3.1.4 Europium(II) sulfide (EuS)

Figure 1(d) shows the corresponding EuS survey, with a prominent feature near 136.8 eV in the Eu 4d region. At 650 eV, a normal O KLL electron with a kinetic energy near 510 eV appears near 140 eV on the binding-energy scale, inside the Eu 4d envelope [115]. For the high-resolution Eu 4d spectra we used 340 eV, below the O 1s threshold. This removes the normal O KLL contribution from the europium measurement. This experimental strategy provides favorable conditions for distinguishing the $Eu^{2+}$ and $Eu^{3+}$ electronic configurations, investigating potential oxygen-induced modifications of europium coordination, and comparing the two europium sulfides under identical acquisition conditions. Consequently, quantitative interpretation of the europium chemical-state contributions is based on the independently acquired high-resolution Eu 4d spectra discussed in Section 3.2 rather than the overlapping survey envelopes. The S 2p survey maxima occur near 160.8 eV in $Eu_3S_4$ and 161.8 eV in EuS. Both films also exhibit O 1s near 530.8 eV and N 1s at 398.3–398.8 eV. Eu $4p_{3/2}$ contributes near 260.3 eV in $Eu_3S_4$. The overlap of C 1s with Eu $4p_{1/2}$ limits carbon quantification from the feature at 284.80 eV [9, 115, 118]. Oxygen incorporation may additionally modify the local europium coordination through the formation of Eu–O or mixed Eu–O–S environments. However, oxygen incorporation does not necessarily imply oxidation of all affected $Eu^{2+}$ sites into $Eu^{3+}$, since divalent europium can also be stabilized in oxygen-containing coordination environments, as exemplified by EuO [3, 9]. The distinction between intrinsic europium mixed valence and oxygen-induced modifications of the local coordination environment is subsequently addressed through the complementary high-resolution Eu 4d, S 2p, and O 1s analyses.

### 3.1.5 Molybdenum disulfide ($MoS_2$)

The survey spectrum of the $MoS_2$ film on Si(100) (Figure 1(e)) exhibits Mo 3d emission at 229.3 eV, accompanied by S 2s, Mo 3p, Mo 4p, and S 2p. The S 2p emission at 162.3 eV and the Mo 3d spin–orbit doublet constitute the principal spectroscopic fingerprints of molybdenum sulfide coordination. Comparable core-level binding energies and spectral features have been extensively reported for single-crystalline, chemically synthesized, and thin-film $MoS_2$ [7, 15, 57, 119–122]. The O 1s and C 1s emissions occur at approximately 532.8 and 284.8 eV, respectively. Additional spectral features near 103.3 and 154.3 eV are consistent with Si 2p and Si 2s emissions, respectively, suggesting contributions from silicon-containing environments potentially associated with the underlying substrate or locally incomplete film coverage. The Mo $3p_{3/2}$ region, observed near 395.3 eV, may additionally overlap nitrogen-related emissions. Oxygen-related surface contributions are particularly relevant to $MoS_2$ because sulfur vacancies, undercoordinated molybdenum sites, and exposed crystallite edges can participate in oxygen adsorption and subsequent surface oxidation. Previous investigations have demonstrated that atmospheric exposure of nanostructured $MoS_2$ can lead to the development of oxygen-containing molybdenum environments and modifications of local sulfur coordination [123]. The simultaneous presence of characteristic molybdenum sulfide emissions and oxygen-related contributions motivates further investigation of the relative distribution of $Mo^{4+}$-like sulfide environments and higher-oxidation-state molybdenum species. These chemical-state contributions are subsequently evaluated through the high-resolution Mo 3d/S 2s and S 2p spectra.

### 3.1.6 Comparative interpretation of the survey spectra

All five surveys contain metal, sulfur and oxygen signals. The high-resolution spectra will be used to distinguish changes in metal coordination from oxidation of the sulfur sublattice [58, 115, 118]. An oxidized metal can retain sulfur neighbors. For that reason we will interpret the O 1s components alongside the S 2p line shape and the metal doublets. We therefore report the core-level corrections explicitly and compare the separations of spin–orbit partners and different environments within each spectrum individually [106–109]. The next sections compare the metal core levels, the common sulfur region and the oxygen environments [58, 75, 76, 112, 114].

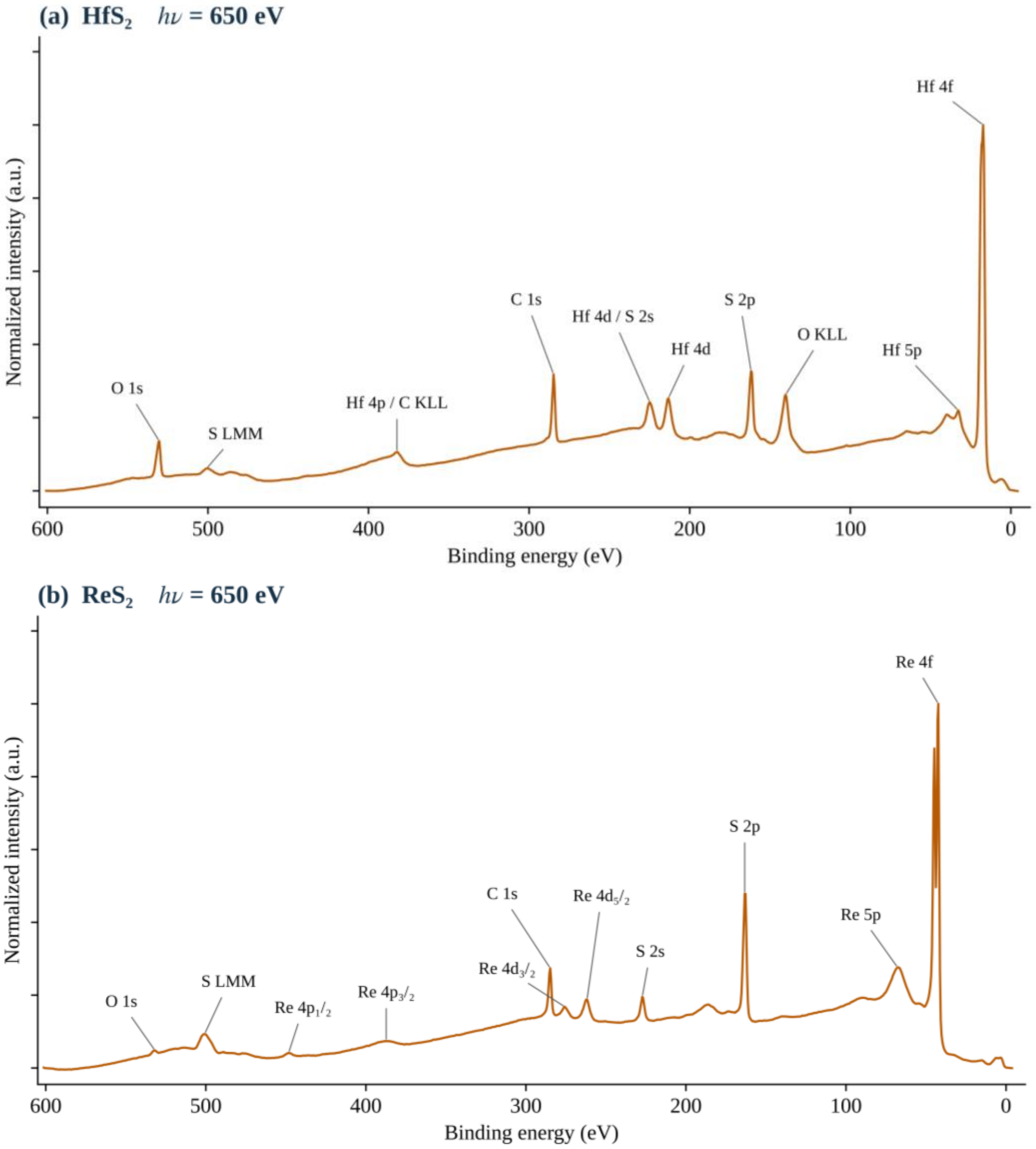

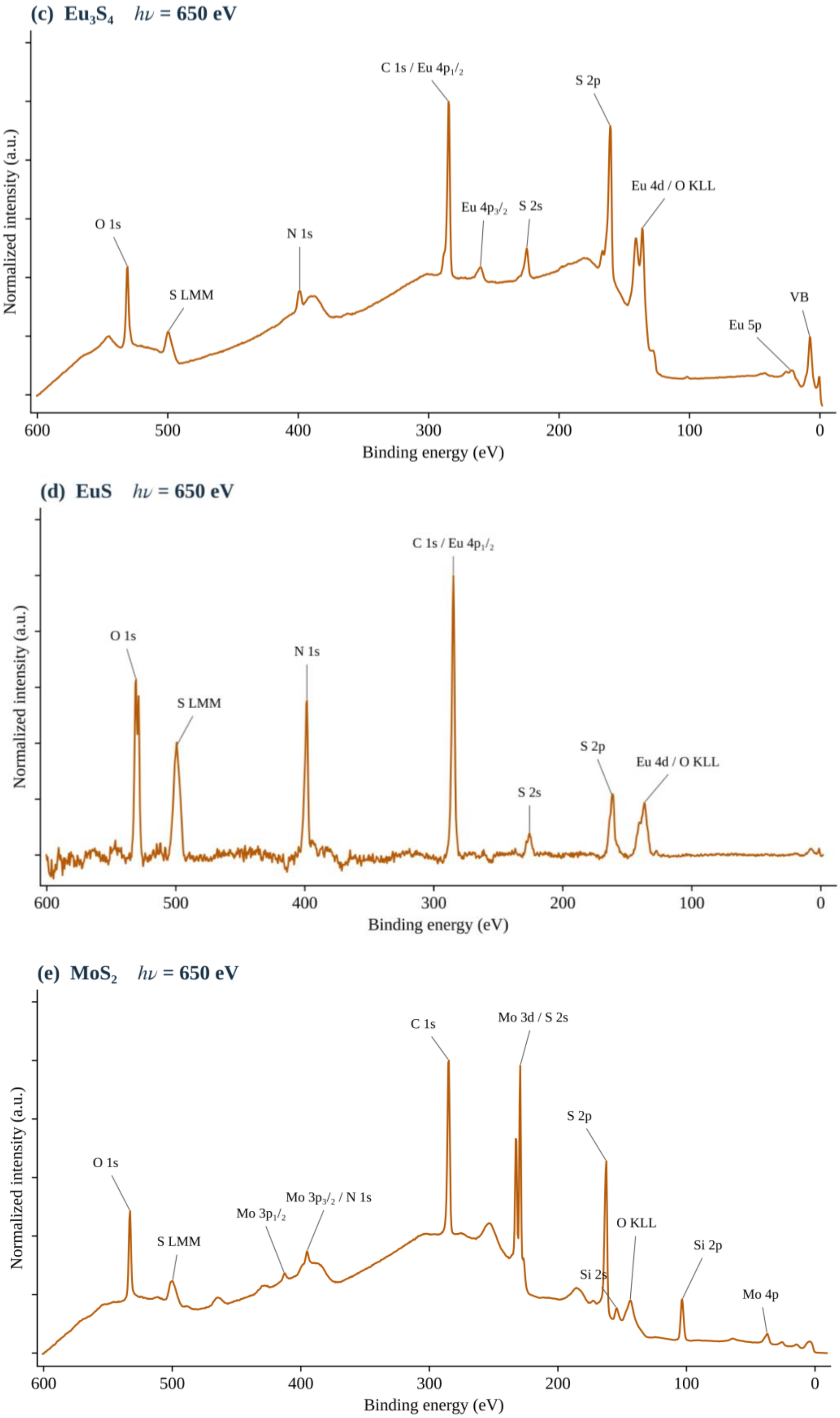

(c) $Eu_3S_4$ $h\nu$ = 650 eV
Normalized intensity (a.u.)
O 1s
S LMM
N 1s
C 1s / Eu $4p_{1/2}$
Eu $4p_{3/2}$
S 2s
S 2p
Eu 4d / O KLL
Eu 5p
VB
600 500 400 300 200 100 0
Binding energy (eV)
(d) EuS $h\nu$ = 650 eV
Normalized intensity (a.u.)
O 1s
S LMM
N 1s
C 1s / Eu $4p_{1/2}$
S 2s
S 2p
Eu 4d / O KLL
600 500 400 300 200 100 0
Binding energy (eV)
(e) $MoS_2$ $h\nu$ = 650 eV
Normalized intensity (a.u.)
O 1s
S LMM
Mo $3p_{1/2}$
Mo $3p_{3/2}$ / N 1s
C 1s
Mo 3d / S 2s
S 2p
Si 2s
O KLL
Si 2p
Mo 4p
600 500 400 300 200 100 0
Binding energy (eV)

**Figure 1.** Synchrotron surveys at 650 eV of (a) $HfS_2$, (b) $ReS_2$, (c) $Eu_3S_4$, (d) EuS and (e) $MoS_2$. Each spectrum is background-subtracted. C 1s, overlapping Eu $4p_{1/2}$ in (c) and (d), defines the nominal 284.80 eV reference. Labels identify photoelectron and Auger features.

## 3.2 Metal core levels and cation valence in the five sulfide films

The metal core-level spectra of the five sulfide thin films provide insight into the relationships between local chemical coordination, cation valence and surface oxidation. The Hf 4f and Re 4f spectra distinguish sulfide and oxygen-coordinated environments in which both metals remain formally tetravalent. In the europium sulfides, $Eu^{3+}$ contributes to the intrinsic mixed valence of $Eu_3S_4$, whereas its presence in formally divalent EuS is attributed primarily to surface oxidation. The Mo 3d spectrum resolves sulfide-associated $Mo^{4+}$ and oxide-associated $Mo^{6+}$. We systematically compare the experimental binding energies, spin–orbit splittings and relative chemical-state contributions with published data and examine their depth dependence where multiple excitation energies are available.

### 3.2.1 $HfS_2$ — surface oxidation and depth-dependent Hf coordination

In the air-exposed 15 nm $HfS_2$ film grown by MOCVD, the dominant Hf chemical environment changes markedly with data acquisition depth, as demonstrated by the photon-energy-dependent Hf 4f spectra in Figure 2(a,b) and the corresponding fitting parameters in Table 3. Each Hf environment was fitted using a pseudo-Voigt doublet on a Shirley background, with an integrated Hf $4f_{7/2}$ to Hf $4f_{5/2}$ area ratio of 4:3 and a common FWHM within each doublet [58, 75]. The Hf 4f depths are approximate sampling ranges. The two spectra integrate over overlapping regions extending from the exposed surface [17, 67, 74]. At a data acquisition depth of 4–6 nm ($h\nu = 570$ eV), Figure 2(a) reveals a dominant Hf–S doublet at 16.88 and 18.55 eV, accounting for 90.0% of the fitted Hf 4f area, with a spin–orbit separation of 1.67 eV and a FWHM of 1.43 eV (Table 3). The remaining 10.0% is associated with the Hf–O–S/$HfO_x$ doublet at 17.86 and 19.53 eV, exhibiting a positive chemical shift of 0.98 eV relative to the Hf–S components. The positive chemical shift is consistent with oxygen incorporation into the local Hf coordination environment, reflecting the greater electronegativity of oxygen relative to sulfur.

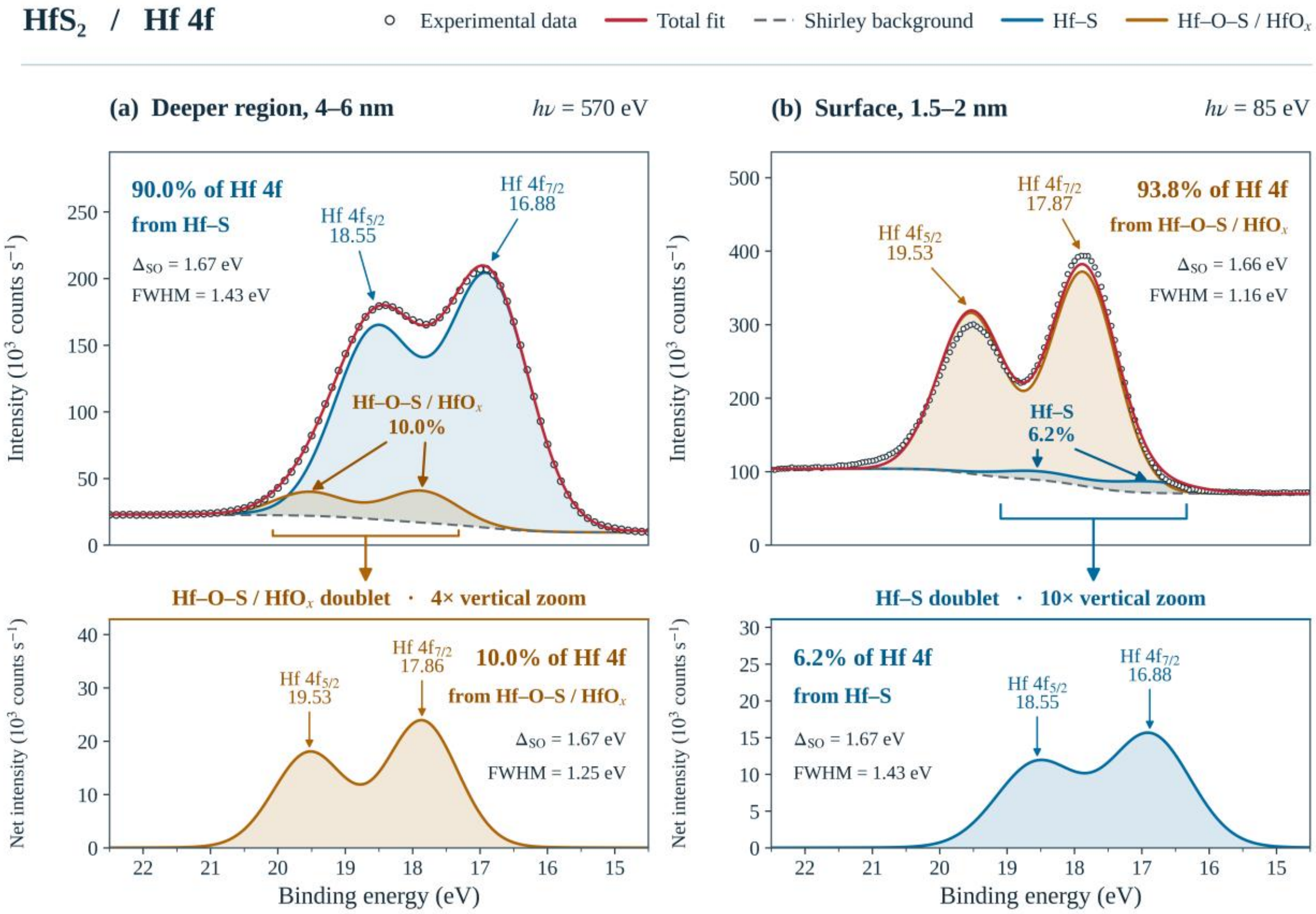

**Figure 2.** Synchrotron Hf 4f spectra of $HfS_2$ at (a) 570 eV and (b) 85 eV, with estimated sampling depths of 4–6 and 1.5–2 nm, respectively. The blue and gold curves represent the Hf–S and Hf–O–S/$HfO_x$ spin–orbit doublets, respectively, including the Shirley background. Color-matched brackets and arrows identify the weaker contributions, shown after background subtraction in the lower panels with vertical magnifications of 4× and 10×, respectively. Percentages represent the relative integrated areas of the fitted Hf 4f doublets.

At the shallower data acquisition depth of 1.5–2 nm ($h\nu$ = 85 eV), the relative contributions of the two chemical environments are almost completely reversed. The Hf–O–S/$HfO_x$ doublet at 17.87 and 19.53 eV accounts for 93.8% of the fitted Hf 4f area, whereas the Hf–S contribution decreases to 6.2%. The oxygen-associated contribution therefore increases by 83.8 percentage points toward the surface. Nevertheless, the Hf–S doublet remains detectable at identical binding energies of 16.88 and 18.55 eV, demonstrating the persistence of Hf–S bonding within the surface-sensitive acquisition region. The binding energies of the Hf–O–S/$HfO_x$ components agree within 0.01 eV between the two excitation energies, while their spin–orbit separations remain nearly identical at 1.66–1.67 eV. The corresponding FWHM values of 1.16 and 1.25 eV further support the assignment of these contributions to closely related oxygen-containing Hf environments. The pronounced redistribution of the fitted spectral areas, without appreciable changes in the individual binding energies, demonstrates that the photon-energy-dependent spectral evolution primarily reflects the changing relative contributions of sulfide and oxygen-modified Hf environments.

Overall, the results in Table 3 demonstrate that atmospheric exposure produces a strongly oxidized near-surface region in which oxygen-containing Hf environments dominate, while Hf–S bonding remains detectable. At greater data acquisition depths, the characteristic Hf–S coordination becomes dominant, demonstrating the preservation of the underlying $HfS_2$ structure. These findings reveal a pronounced depth-dependent chemical distribution, characterized by an oxygen-rich surface region containing residual Hf–S bonding and an underlying sulfide-dominated region. The photon-energy-dependent synchrotron measurements thus enable nondestructive differentiation of surface oxidation and the preserved sulfide environment without introducing ion-sputtering-induced chemical modifications.

**Table 3.** Hf 4f doublets of the 15 nm $HfS_2$ film grown by MOCVD. Binding energies, spin–orbit splittings ($\Delta$) and full widths at half maximum (FWHM) are in eV. Areas are normalized to the total Hf 4f signal at each photon energy.

| $h\nu$ (eV) | Data acquisition depth (nm) | Hf environment | $4f_{7/2}$ | $4f_{5/2}$ | $\Delta$ | FWHM | Hf 4f area (%) |
| --- | --- | --- | --- | --- | --- | --- | --- |
| 570 | 4–6 | Hf–S | 16.88 | 18.55 | 1.67 | 1.43 | 90.0 |
| 570 | 4–6 | Hf–O–S / $HfO_x$ | 17.86 | 19.53 | 1.67 | 1.25 | 10.0 |
| 85 | 1.5–2 | Hf–S | 16.88 | 18.55 | 1.67 | 1.43 | 6.2 |
| 85 | 1.5–2 | Hf–O–S / $HfO_x$ | 17.87 | 19.53 | 1.66 | 1.16 | 93.8 |

Table 4 compares the experimentally determined Hf 4f doublets and chemical binding-energy shifts with published values. The chemical shift ($\Delta E_{(chem)}$) is defined as the difference between the Hf $4f_{7/2}$ binding energies of oxygen-coordinated and sulfur-coordinated Hf within the same specimen. For $HfS_2$ grown on Au, Shivayogimath et al. [124] reported Hf 4f peaks at 16.9 and 18.6 eV and S 2p peaks at 161.7 and 162.9 eV. The Hf–S doublet measured here at 16.88 and 18.55 eV agrees within 0.05 eV. In contrast, the sulfide S 2p doublet at $h\nu = 230$ eV lies 0.40 and 0.42 eV lower, respectively, and shifts to lower binding energy as the sampling depth increases (Section 3.3.1). For ALD-grown $HfS_2$, Cao et al. [125] observed the Hf–S pair at 16.4 and 18.1 eV after thinning a protective ZnS cap. For air-exposed $HfS_2$ prepared by solution ALD, Cao, Zhu and Bachmann [126] assigned Hf 4f doublets at 17.0/18.6 and 17.8/19.3 eV to sulfide and oxide, respectively. Khan et al. [127] reported corresponding pairs at 16.7/18.4 and 17.7/19.4 eV for multilayer $HfS_2$ before oxygen plasma exposure. Their respective chemical shifts of 0.8 and 1.0 eV bracket the shifts of 0.98 and 0.99 eV measured here at the two data acquisition depths. Baji et al. [116] found a similar depth dependence in ALD-grown $HfS_2$. Their XPS depth profiles showed oxygen enrichment near the surface, where cross-sectional microscopy revealed an amorphous region a few nanometers thick. Changes in the surface morphology of exfoliated $HfS_2$ occur within hours of air exposure [27]. Humidity also affects the rate of degradation. Hwang et al. [48] observed a faster loss of the $HfS_2$ Raman signal at 70% relative humidity than at 35%. Mattinen et al. [29] limited air exposure by capping their films inside the ALD reactor.

**Table 4.** Comparison of experimental and literature Hf 4f binding energies and chemical shifts for Hf–S, Hf–O–S and Hf–O coordination environments. $\Delta E_{(chem)}$ denotes the difference between the Hf $4f_{7/2}$ binding energies of oxygen-coordinated and sulfur-coordinated Hf within the same specimen. All values are expressed in eV.

| Film or reference | Hf–S<br>$4f_{7/2}$ / $4f_{5/2}$ | Hf–O, Hf–O–S<br>$4f_{7/2}$ / $4f_{5/2}$ | $\Delta E_{(chem)}$ (eV) |
| --- | --- | --- | --- |
| **This work, 1.5–2 nm** | 16.88 / 18.55 | 17.87 / 19.53 | 0.99 |
| **This work, 4–6 nm** | 16.88 / 18.55 | 17.86 / 19.53 | 0.98 |
| $HfS_2$ on Au, Shivayogimath et al. [124] | 16.9 / 18.6 | — | — |
| ALD $HfS_2$ with thinned ZnS cap, Cao et al. [125] | 16.4 / 18.1 | — | — |
| Air-exposed solution ALD film, Cao et al. [126] | 17.0 / 18.6 | 17.8 / 19.3 | 0.8 |
| Multilayer $HfS_2$, Khan et al. [127] | 16.7 / 18.4 | 17.7 / 19.4 | 1.0 |
| $HfO_2$ on Hf, Suzer et al. [128] | — | 18.16 / — | — |

Hf is formally tetravalent in both $HfS_2$ and $HfO_2$. The positive chemical shifts of 0.98–0.99 eV therefore reflect changes in the local chemical coordination of Hf rather than a change in its formal oxidation state. First-principles calculations by Iordanidou et al. [129] showed that oxygen can replace sulfur and form strong Hf–O bonds. Foucher et al. [28] observed this substitution locally under ambient conditions. Partial substitution results in Hf coordination with both oxygen and sulfur, providing a microscopic basis for the Hf–O–S assignment. The surface-sensitive Hf 4f and S 2p measurements at photon energies of 85 and 230 eV probe comparable depths because their nominal photoelectron kinetic energies are similar. Oxygen-coordinated Hf accounts for 93.8% of the Hf 4f signal, whereas sulfide-like sulfur accounts for 90.3% of S 2p at a depth of 1.43 nm. The remaining 9.7% of S 2p is assigned to sulfur in mixed Hf–O–S environments. This contribution reaches 10.7% at 2.08 nm and falls to 7.4% at 3.23 nm and 5.1% at 3.91 nm (Section 3.3.1). The two core levels probe different populations. Oxygen substitution can modify the coordination of many Hf sites while most of the remaining sulfur retains Hf–S bonds.

In the O 1s spectrum acquired at $h\nu$ = 700 eV, the component at 529.91 eV accounts for 61.6% of the fitted area and provides complementary evidence for Hf–O bonding (Section 3.5.1). Suzer et al. [128] measured an Hf $4f_{7/2}$ binding energy of 18.16 eV for $HfO_2$ on Hf metal, 0.29 eV above the surface component measured here. In our earlier near-ambient-pressure XPS study, directly deposited $HfO_2$ remained stable under $H_2$, $O_2$ and $H_2O$ exposure [31]. Oxidation of $HfS_2$, however, can also result in sulfur retention within the oxygen-rich region. Glauber et al. [30] identified $HfO_2$ and $HfO_xS_\gamma$ at the surface of $HfS_2$ grown by metal–organic chemical vapor deposition, while Xhameni et al. [130] detected sulfur within the oxide by electron energy-loss mapping following dry oxidation. The combined Hf 4f, S 2p and O 1s results therefore support the assignment of the 17.87/19.53 eV surface doublet to a combined Hf–O–S/$HfO_x$ environment. The depth-dependent evolution of these core levels reveals an oxygen-rich near-surface region containing residual Hf–S bonding, transitioning toward a predominantly sulfide-coordinated $HfS_2$ environment at greater data acquisition depths.

### 3.2.2 $ReS_2$ — depth dependence of the Re 4f envelope

The dominant Re 4f doublet changes markedly with increasing data acquisition depth in the $ReS_2$ film (Figure 3a–d). At $h\nu$ = 100 and 200 eV, the $ReO_2$-associated contribution accounts for 92.5% and 93.0% of the fitted Re 4f area, respectively, whereas at 570 and 700 eV, the $ReS_2$-associated contribution dominates, accounting for 71.0% and 74.6%, respectively. The most pronounced redistribution occurs between 200 and 570 eV, where the $ReS_2$ contribution increases by 64.0 percentage points as the estimated depth increases from 1.69 to 3.42 nm for the 15 nm film.

Each unsmoothed spectrum was fitted by least squares using two Voigt doublets on a Shirley background with a linear term [58, 112]. The fitting window was 37.90–49.90 eV, extended to 36.90–51.90 eV at 200 eV to accommodate an additional broad Gaussian describing the high-binding-energy background curvature. Within each spectrum, the two chemical-state doublets shared a common spin–orbit separation and $4f_{7/2}$-to-$4f_{5/2}$ intensity ratio [115], with equal widths imposed on the spin–orbit partners. At 100, 200 and 570 eV, both chemical environments had FWHM values of 0.64, 0.66 and 1.02 eV, respectively. At 700 eV, the $ReO_2$ and $ReS_2$ components had FWHM values of 1.16 and 1.22 eV, respectively.

The nominal Re 4f photoelectron kinetic energy increases from approximately 57 to 658 eV across the investigated photon-energy range. The inelastic mean free path ($\lambda$) in $ReS_2$ was estimated using the TPP-2M model [67, 111, 131], and the corresponding 95% data acquisition depths were calculated by integrating the attenuated photoelectron intensity at normal emission through the 15 nm film. At nominal kinetic energies of 57, 157, 528 and 658 eV, the estimated mean free paths are 0.471, 0.563, 1.141 and 1.332 nm, respectively. As the acquisition depth increases from 1.41 to 3.99 nm, the $ReO_2$ contribution decreases from 92.5% to 25.4%, accompanied by an increase in the $ReS_2$ contribution from 7.5% to 74.6%. This pronounced redistribution provides evidence of preferential oxygen enrichment within the near-surface region and the progressive predominance of sulfide coordination at greater acquisition depths. The four photon energies provide complementary, overlapping sampling depths, enabling nondestructive chemical-state depth profiling without ion sputtering.

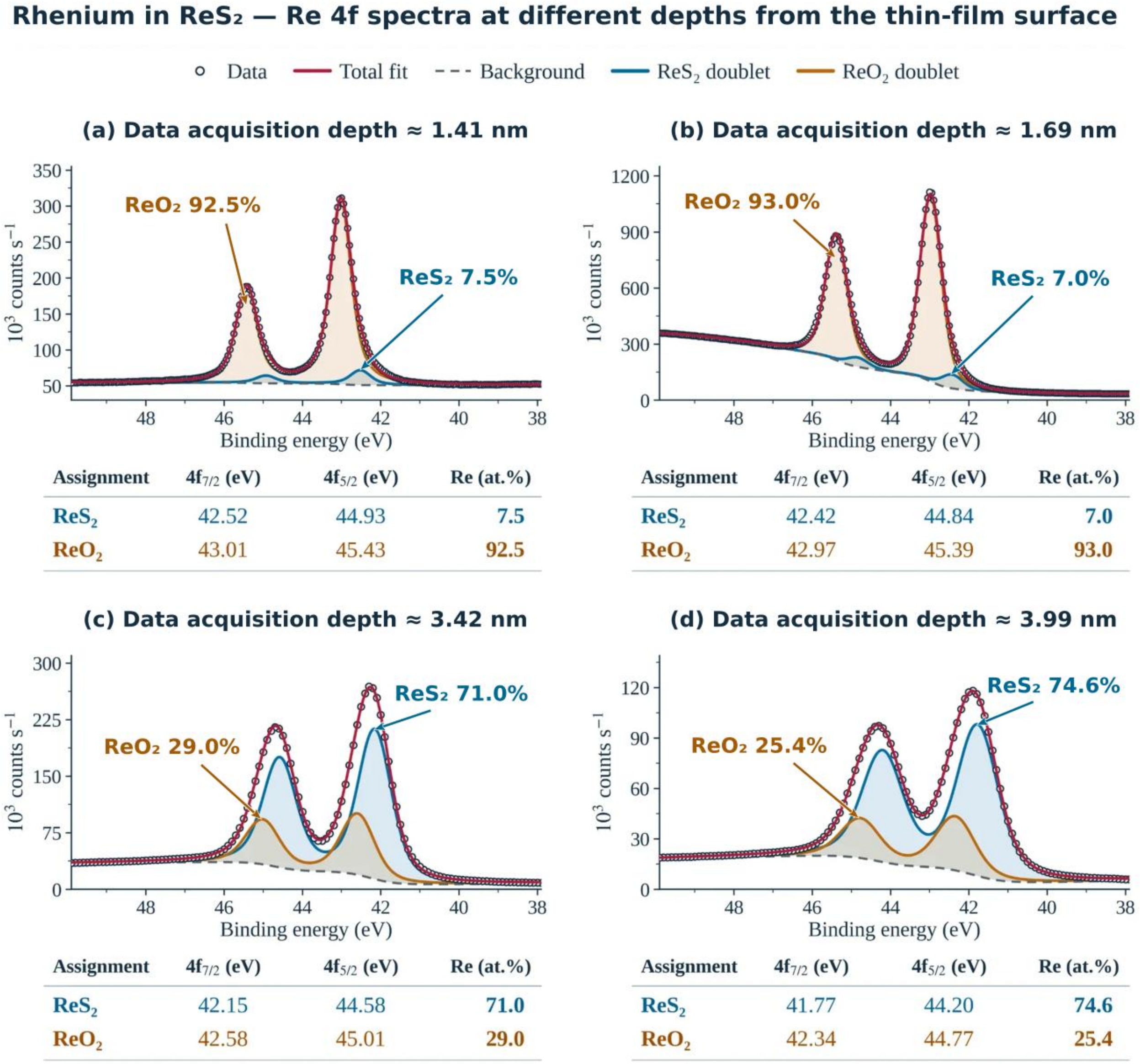

| Assignment | $4f_{7/2}$ (eV) | $4f_{5/2}$ (eV) | Re (at.%) |
| --- | --- | --- | --- |
| $ReS_2$ | 42.52 | 44.93 | **7.5** |
| $ReO_2$ | 43.01 | 45.43 | **92.5** |

| Assignment | $4f_{7/2}$ (eV) | $4f_{5/2}$ (eV) | Re (at.%) |
| --- | --- | --- | --- |
| $ReS_2$ | 42.42 | 44.84 | **7.0** |
| $ReO_2$ | 42.97 | 45.39 | **93.0** |

| Assignment | $4f_{7/2}$ (eV) | $4f_{5/2}$ (eV) | Re (at.%) |
| --- | --- | --- | --- |
| $ReS_2$ | 42.15 | 44.58 | **71.0** |
| $ReO_2$ | 42.58 | 45.01 | **29.0** |

| Assignment | $4f_{7/2}$ (eV) | $4f_{5/2}$ (eV) | Re (at.%) |
| --- | --- | --- | --- |
| $ReS_2$ | 41.77 | 44.20 | **74.6** |
| $ReO_2$ | 42.34 | 44.77 | **25.4** |

**Figure 3.** Photon-energy-dependent Re 4f spectra of the $ReS_2$ film acquired at (a) 100, (b) 200, (c) 570 and (d) 700 eV, with data acquisition depths of 1.41, 1.69, 3.42 and 3.99 nm for the 15 nm film. Open circles represent experimental intensities, red lines represent the total fits, and blue and orange curves represent the $ReS_2$- and $ReO_2$-associated doublets, respectively, plotted with the common background (dashed lines). The corresponding binding energies and percentages below each spectrum refer to the two Re 4f doublets. The percentages are normalized to the total Re 4f area.

#### 3.2.2.1 Chemical assignment of the two Re 4f doublets

Re is formally tetravalent in both $ReS_2$ and $ReO_2$. Within each spectrum, the $ReO_2$-associated $4f_{7/2}$ component lies 0.43–0.57 eV above its $ReS_2$ counterpart (Figure 3 and Table 5). The higher electronegativity of oxygen relative to sulfur modifies the local electronic environment of Re. Differences in charge redistribution, metal–ligand bonding and final-state core-hole screening can therefore produce measurable chemical shifts without changing the formal oxidation state of Re [132–135]. This behavior is analogous to the oxygen-induced chemical shifts observed for $Hf^{4+}$ in $HfS_2$ (Section 3.2.1), but differs from the oxidation of $Mo^{4+}$ to $Mo^{6+}$ observed in $MoS_2$ (Section 3.2.5). At $h\nu$ = 700 eV, the $ReS_2$-associated doublet appears at 41.77 and 44.20 eV, with a spin–orbit separation of 2.43 eV. The Re $4f_{7/2}$ binding energy is only 0.07 eV above the NIST reference value of 41.70 eV for $ReS_2$ [118, 132]. Shim et al. [53] reported binding energies of 41.68 and 44.08 eV for exfoliated $ReS_2$, while Lv and Liu [136] obtained 41.85 and 44.25 eV for as-grown ALD films. The latter authors referenced their spectra to C 1s at 284.60 eV and observed a binding-energy shift of approximately 0.20 eV following $H_2S$ annealing. Aliaga et al. [137] reported a Re $4f_{7/2}$ binding energy of 41.9 ± 0.1 eV for $ReS_2$/C. These values agree closely with the sulfide-associated doublet obtained at the greatest acquisition depth in the present investigation.

The literature compilation in Table 5 reveals a relatively broad distribution of $ReS_2$ $4f_{7/2}$ binding energies, extending from 41.40 to 42.60 eV. Aliaga et al. [138] reported the lowest value of 41.40 eV for sulfur-deficient $ReS_{2-x}$/C, whereas Qin et al. [139] and Plumadore et al. [140] reported values of 42.60 eV for monolayer and crystalline $ReS_2$, respectively. Fujita et al. [141] observed an increase from 42.01 eV in bulk powder to 42.48 eV following exfoliation, demonstrating that specimen morphology and preparation can substantially influence the measured binding energies. Borowiec et al. [142], He et al. [143] and Arya et al. [144] reported intermediate values of 42.38, 41.80 and 42.18 eV for composite, nanosheet and steel-supported specimens, respectively. Chen et al. [145] reported 42.20 eV for $ReS_2$/Ce–$ReS_2$, while Jung et al. [146] observed a small increase from 41.80 to 41.90 eV following Au functionalization. These results illustrate the sensitivity of Re 4f binding energies to sulfur stoichiometry, morphology, substrate interactions, surface functionalization, electronic structure and energy-referencing procedures. Despite 1.20 eV variation in published $ReS_2$ $4f_{7/2}$ binding energies, the corresponding spin–orbit separations remain comparatively consistent, mostly within 2.40–2.50 eV, with a value of 2.30 eV reported by Chen et al. [145]. The separations of approximately 2.41–2.43 eV obtained in the present investigation agree closely with these literature values [53, 115, 136–146]. The relative consistency of the spin–orbit separation, compared with the broader distribution of absolute binding energies, provides an additional constraint for fitting and identifying the Re 4f doublets. The $ReO_2$-associated doublet at $h\nu$ = 700 eV appears at 42.34 and 44.77 eV, closely matching the values of 42.30 and 44.70 eV assigned to $ReO_2$ by Wei et al. [147]. The respective differences are only 0.04 and 0.07 eV. Published $ReO_2$ $4f_{7/2}$ binding energies extend from 42.30 to 43.60 eV [133–135, 137, 147], encompassing all four oxygen-associated Re $4f_{7/2}$ binding energies obtained here (42.34–43.01 eV). For comparison, Cimino et al. [133] reported a substantially lower binding energy of 40.50 eV for metallic Re.

Most literature measurements compiled in Table 5 employ conventional Mg Kα or Al Kα excitation, for which the estimated 95% acquisition depths can reach approximately 6.27 and 7.18 nm in $ReS_2$, respectively [113, 118, 132–147]. The tunable synchrotron excitation employed here provides acquisition depths ranging from 1.41 to 3.99 nm, allowing the preferential contributions of oxygen- and sulfur-coordinated Re to be systematically distinguished without destructive ion sputtering. With increasing acquisition depth, the $ReS_2$-associated $4f_{7/2}$ binding energy decreases from 42.52 to 41.77 eV, corresponding to a shift of −0.75 eV, while the $ReO_2$-associated component decreases from 43.01 to 42.34 eV, corresponding to −0.67 eV. The separation between the two $4f_{7/2}$ components ranges from 0.43 to 0.57 eV. The concurrent shifts of both doublets suggest that depth-dependent electrostatic and electronic effects may contribute alongside changes in local chemical coordination. The combined evolution of binding energies and chemical-state fractions provides evidence of pronounced near-surface oxygen enrichment and the progressive predominance of sulfide coordination at greater acquisition depths.

**Table 5.** Re 4f binding energies and spin–orbit splittings in this work (shaded rows) and published spectra [53, 113, 115, 118, 132–147]. For this work, the depths are calculated for the measured film thickness of approximately 15 nm. Literature peak positions retain the original energy references. Splittings are fit parameters. Differences between separately rounded peak positions can differ from the fitted splitting by 0.01 eV.

| Source and specimen | $h\nu$ (eV) | Data acquisition depth (nm) | Re species | $4f_{7/2}$ (eV) | $4f_{5/2}$ (eV) | ΔSO (eV) |
|---|---|---|---|---|---|---|
| **This work** | 100 | 1.41 | $ReS_2$ | 42.52 | 44.93 | 2.41 |
| **This work** | 200 | 1.69 | $ReS_2$ | 42.42 | 44.84 | 2.41 |
| **This work** | 570 | 3.42 | $ReS_2$ | 42.15 | 44.58 | 2.43 |
| **This work** | 700 | 3.99 | $ReS_2$ | 41.77 | 44.20 | 2.43 |
| Davis [132] | 1486.6 | 7.18 | $ReS_2$ | 41.70 | — | — |
| Lv and Liu [136], ALD film | 1486.6 | 2.63 | $ReS_2$ | 41.85 | 44.25 | 2.40 |
| Shim et al. [53], exfoliated film | 1253.6 | 6.27 | $ReS_2$ | 41.68 | 44.08 | 2.40 |
| Aliaga et al. [137], $ReS_2$/C | 1486.6 | 7.18 | $ReS_2$ | 41.9 ± 0.1 | 44.33 (calc.) | 2.43 |
| Fujita et al. [141], bulk powder | 1486.6 | 7.18 | $ReS_2$ | 42.01 | 44.41 | 2.40 |
| Fujita et al. [141], exfoliated | 1486.6 | 2.11 | $ReS_2$ | 42.48 | 44.88 | 2.40 |
| Aliaga et al. [138], $ReS_{2-x}$/C | NV | 6.27 / 7.18 | $ReS_2$ | 41.4 | 43.8 | 2.4 |
| Qin et al. [139], monolayer | NV | 0.75 / 0.75 | $ReS_2$ | 42.6 | 45.1 | 2.5 |
| Plumadore et al. [140], crystal | 1486.69 | 7.18 | $ReS_2$ | 42.6 | 45.0 | 2.4 |
| Borowiec et al. [142], composite | NV | 6.27 / 7.18 | $ReS_2$ | 42.38 | — | — |
| He et al. [143], nanosheets | NV | 4.16 / 4.28 | $ReS_2$ | 41.8 | 44.2 | 2.4 |
| Arya et al. [144], steel support | NV | 6.27 / 7.18 | $ReS_2$ | 42.18 | 44.58 | 2.40 |
| Chen et al. [145], $ReS_2$ / Ce–$ReS_2$ | 1486.6 | 7.18 | $ReS_2$ | 42.2 | 44.5 | 2.3 |
| Jung et al. [146], unmodified | 1486.6 | 7.18 | $ReS_2$ | 41.8 | 44.2 | 2.4 |
| Jung et al. [146], Au-functionalized | 1486.6 | 7.18 | $ReS_2$ | 41.9 | 44.3 | 2.4 |
| **This work** | 100 | 1.41 | $ReO_2$ | 43.01 | 45.43 | 2.41 |
| **This work** | 200 | 1.69 | $ReO_2$ | 42.97 | 45.39 | 2.41 |
| **This work** | 570 | 3.42 | $ReO_2$ | 42.58 | 45.01 | 2.43 |
| **This work** | 700 | 3.99 | $ReO_2$ | 42.34 | 44.77 | 2.43 |
| Cimino et al. [133] | NV | 5.19 / 5.93 | $ReO_2$ | 42.30 | — | — |
| Komiyama et al. [134] | NV | 5.19 / 5.93 | $ReO_2$ | 43.20 | — | — |
| Brocławik et al. [115, 135] | NV | 5.19 / 5.93 | $ReO_2$ | 43.60 | — | — |
| Wei et al. [147], $ReO_3$ film | 1486.6 | 6.77 | $ReO_2$ | 42.3 | 44.7 | 2.4 |
| Aliaga et al. [137], $ReS_2$/C | 1486.6 | 7.18 | $ReO_2$ | 43.5 ± 0.1 | 45.93 (calc.) | 2.43 |
| Cimino et al. [133], metallic Re | NV | 4.66 / 5.30 | $Re^0$ | 40.50 | — | — |

NV indicates that the excitation energy was unavailable. For those rows the two depth estimates assume Mg Kα (1253.6 eV) and Al Kα (1486.6 eV), respectively. NIST XPS records [113, 118] include $ReS_2$, 41288 [132], $ReO_2$, 31307 [133], 31308 [134] and 31309 [135], and metallic Re, 31487 [133].

##### 3.2.2.2 Near-surface oxygen enrichment and electronic structure modifications

The surface-sensitive $ReS_2$ $4f_{7/2}$ binding energies at $h\nu$ = 100 and 200 eV lie 0.82 and 0.72 eV above the NIST reference value, respectively. The S 2p envelope similarly shifts toward lower binding energies with increasing data acquisition depth (Section 3.3.2). These concurrent shifts suggest depth-dependent electrostatic modifications, potentially associated with surface electron accumulation in $ReS_2$ [44]. The O 1s spectrum further supports the preferential oxygen enrichment of the near-surface region. At an estimated data acquisition depth of 1.7 nm, the Re–O component at 531.50 eV accounts for 72.0% of the integrated O 1s intensity (Section 3.5.1). Both S 2p doublets retain Re–S character, consistent with oxygen incorporation at undercoordinated Re sites without the formation of a spectroscopically resolved S–O contribution [43, 132]. The combined Re 4f, S 2p and O 1s results reveal pronounced depth-dependent chemical and electronic modifications, characterized by predominant $ReO_2$ coordination near the surface and increasing $ReS_2$ contributions at greater acquisition depths, while preserving the formal $Re^{4+}$ oxidation state in both chemical environments.

### 3.2.3 $Eu_3S_4$ — intrinsic mixed valence

$Eu_3S_4$ is an intrinsically mixed-valence rare-earth sulfide in which europium occupies both divalent ($Eu^{2+}$, $4f^7$) and trivalent ($Eu^{3+}$, $4f^6$) electronic configurations. Assuming sulfur is present in its formal $S^{2-}$ oxidation state, charge neutrality requires the coexistence of one $Eu^{2+}$ and two $Eu^{3+}$ cations per formula unit, expressed as $Eu^{2+}(Eu^{3+})_2(S^{2-})_4$. The corresponding theoretical $Eu^{2+}$:$Eu^{3+}$ population ratio is 1:2, equivalent to divalent and trivalent europium fractions of 33.33% and 66.67%, respectively, and an average europium oxidation state of +2.67. This stoichiometric distribution provides a theoretical reference for interpreting the experimentally measured surface-sensitive photoelectron spectra. However, deviations from the theoretical values may arise from surface oxidation, sulfur nonstoichiometry, surface reconstruction, and near-surface electronic structures. Reliable identification of the trivalent europium contribution therefore requires consideration of the complete Eu multiplet envelope, supported by complementary sulfur and oxygen core-level measurements acquired from the same specimen [5, 9, 21, 25]. Independent Eu 3d XPS measurements on $Eu_3S_4$ nanoparticles also support the coexistence of the two valence states [21]. The available europium sulfide studies address different aspects of that comparison. Vercaemst et al. examined the effect of X-ray dose, vacuum exposure and sputtering on EuS and $EuF_3$ and discussed final states in Eu 3d, 4d and 4f photoemission [9]. Felser considered the electronic structure of mixed-valent europium compounds [148]. Li et al. studied the formation of $Eu_3S_4$ and EuS during sulfurization and heat treatment [149], and Goschew et al. examined epitaxial EuS growth on InAs(100) and InP(100) [150]. Glaser et al. compared EuS, $Eu_3S_4$ and $EuSm_2S_4$ nanoparticles and identified mixed valence in $Eu_3S_4$ by Eu 3d XPS [21]. De Siena et al. reported four Eu 4d features for EuS nanocrystals [47]. Figure 4 shows the Eu 4d spectrum of the $Eu_3S_4$ thin film measured at a photon energy of 340 eV. The $Eu^{2+}$ components at 128.16 and 133.76 eV are separated by 5.60 eV and account for 9.73% of the fitted Eu 4d area. The $Eu^{3+}$ components at 136.27 and 141.68 eV are separated by 5.41 eV and account for the remaining 90.27% (Table 6). These surface-sensitive fractions differ from the formal bulk $Eu^{2+}$ and $Eu^{3+}$ populations of 33.33% and 66.67%, respectively [21].

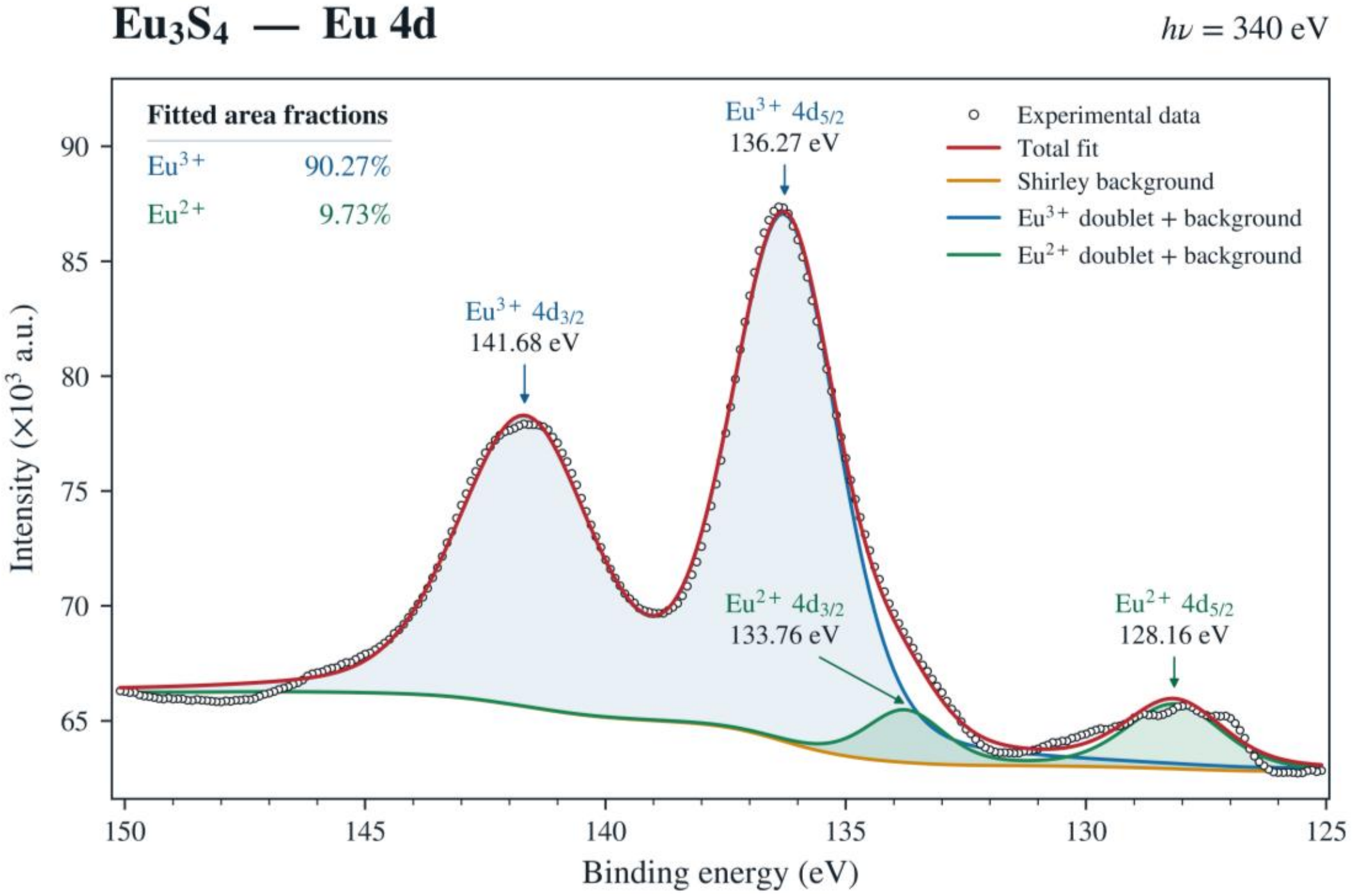

**Figure 4.** Eu 4d spectrum of $Eu_3S_4$ at hν = 340 eV. Open circles show the experimental data. Red denotes the total fit and orange the Shirley background. Green and blue show the $Eu^{2+}$ and $Eu^{3+}$ doublets, respectively. Arrows locate the fitted centers.

The $Eu^{2+}$ fraction of 9.73% lies 23.60 percentage points below the formal bulk $Eu^{2+}$ fraction of 33.33%. At $h\nu = 340$ eV, the Eu 4d photoelectrons have kinetic energies near 200 eV. An oxygen-modified surface layer could contribute $Eu^{3+}$ intensity while attenuating the underlying sulfide signal. Li et al. detected a small amount of $Eu_2O_2S$ on heating $Eu_3S_4$ in the presence of residual oxygen [149]. That observation establishes a possible reaction pathway under their conditions. The 4d core hole couples to the partially filled 4f shell. Exchange splitting, final-state screening and unresolved satellites redistribute intensity between overlapping features [9, 117]. The linked doublets in Figure 4 and Table 6 provide the common basis for comparing $Eu_3S_4$ and EuS. Table 7 compares the Eu 4d binding energies measured for $Eu_3S_4$ and EuS with published peak positions and satellite features for europium compounds and elemental Eu. $Eu_3O_4$ offers a useful comparison because it shares the formal 1:2 $Eu^{2+}$ to $Eu^{3+}$ ratio. Aboljadayel et al. obtained approximately 28% $Eu^{2+}$ and 72% $Eu^{3+}$ by depth-resolved Eu 3d XPS [151]. Differences in the core level, sampling depth and fitting model limit the transfer of those fractions to $Eu_3S_4$. The 128.16 eV $Eu^{2+}$ feature of $Eu_3S_4$ falls between the values reported for $EuTi(O,N)_3 \pm \delta$ (127.90 eV) and $EuTiO_3$ (128.40 eV) [152]. Partially oxidized $EuCl_2$ has peaks at 128.40 and 134.20 eV [153]. The 133.76 eV partner in $Eu_3S_4$ also lies close to the higher-energy multiplet features of EuTe and $EuTe_4$ at 134.10 and 133.98 eV [154]. The telluride spectra resolve several lines at lower binding energy, illustrating why the 5.60 eV separation in $Eu_3S_4$ describes two effective centers [117, 154]. The low-energy $Eu_3S_4$ center coincides with the elemental Eu 4d energy of $128.16 \pm 0.06$ eV tabulated by Powell [118, 155, 156].

**Table 6.** Eu 4d doublets of $Eu_3S_4$ at $h\nu = 340$ eV. The last two rows distinguish fitted areas from formal cation fractions.

| Parameter | $Eu^{2+}$ | $Eu^{3+}$ |
| --- | --- | --- |
| $4d_{5/2}$ binding energy (eV) | 128.16 | 136.27 |
| $4d_{3/2}$ binding energy (eV) | 133.76 | 141.68 |
| $4d_{5/2}$ FWHM (eV) | 2.38 | 2.66 |
| $4d_{3/2}$ FWHM (eV) | 1.90 | 3.30 |
| Effective energy separation (eV) | 5.60 | 5.41 |
| $4d_{5/2}$ to $4d_{3/2}$ area ratio | 1.50 | 1.50 |
| Fraction of fitted $Eu_3S_4$ Eu 4d area (%) | 9.73 | 90.27 |
| Theoretical bulk cation fraction (%) | 33.33 | 66.67 |

The 136.27 eV $Eu^{3+}$ center falls within the compiled $Eu_2O_3$ interval of 134.90–136.50 eV. Other close values include $Eu_2(MoO_4)_3$ at 136.30 eV, $Eu_2(CO_3)_3$ at 136.50 eV and $Eu(acac)_3$ at 136.10 eV [25, 118, 157, 158]. The higher-energy center at 141.68 eV lies between reported features of Eu-containing silica (141.00 eV) and partially oxidized $EuCl_2$ (142.30 eV). Similar features occur in Eu-doped $TiO_x$ and $Ba_{0.5}Eu_{0.5}TiO_3$ [153, 159–161]. Individual $Eu_2O_3$ records illustrate the effect of the reference scale. NIST lists Eu $4d_{5/2}$ values of 135.60, 135.80 and 135.90 eV [118, 162, 163]. The fitted $Eu_3S_4$ value is 0.37–0.67 eV above these entries. Uwamino et al. reported 137.50 eV for $Eu_2(SO_4)_3$ and 135.10 eV for $Eu_2(C_2O_4)_3$ with a gold reference [164]. The $Eu_3S_4$ feature lies 1.23 eV below the sulfate and 1.17 eV above the oxalate on the reported scales. The NIST entries for $Eu(OH)_3$ at 135.11, 136.89 and 141.22 eV lack individual angular momentum assignments [118, 165]. The line at $136.89 \pm 0.20$ eV has a FWHM of 2.78 eV. Its center lies 0.62 eV above the fitted $Eu_3S_4$ $4d_{5/2}$ center, while 141.22 eV lies 0.46 eV below the $4d_{3/2}$ center. Matussin et al. assigned the two lines in $Eu(OH)_3$ nanorods at 136.20 and 141.90 eV explicitly [166].

Although Eu 4d binding energies have been extensively documented for europium oxides, hydroxides, halides and coordination compounds, corresponding experimental data for europium sulfides remain comparatively scarce, particularly for mixed-valent $Eu_3S_4$. Vercaemst et al. **[9]** investigated the electronic structure and valence stability of EuS and $EuF_3$ through XPS, examining the influence of X-ray irradiation, ultrahigh-vacuum exposure and ion sputtering on the europium oxidation state. Their investigation highlighted the importance of final-state interactions in interpreting Eu 3d, 4d and 4f photoemission spectra. More recently, Glaser et al. **[21]** investigated the synthesis and electronic properties of mixed-valent lanthanide sulfide nanoparticles, including $Eu_3S_4$, EuS and $EuSm_2S_4$, establishing the relationship between phase formation, europium valence and magnetic properties. A chemically relevant comparison is provided by Gong et al. **[167]**, who investigated EuS–CdS and EuS–ZnS heterostructured nanocrystals. In both systems, the authors identified a $Eu^{2+}$ 4d feature at 128.10 eV, in close agreement with the 128.16 eV component measured for $Eu_3S_4$ in the present investigation. The corresponding $Eu^{3+}$ $4d_{5/2}$ and $4d_{3/2}$ contributions were located at 136.10 and 141.10 eV for EuS–CdS and at 135.70 and 140.90 eV for EuS–ZnS, respectively. The authors attributed the presence of trivalent europium to partial oxidation of surface $Eu^{2+}$ during atmospheric exposure. The $Eu^{3+}$ components measured here at 136.27 and 141.68 eV differ from those reported for EuS–CdS by only 0.17 and 0.58 eV, respectively. The close correspondence of the lower-binding-energy $Eu^{2+}$ contribution, with a difference of only 0.06 eV, further supports its assignment to divalent europium in a sulfur-coordinated environment.

Additional insight emerges from the internal energy separations of the Eu 4d envelopes. De Siena et al. **[47]** reported $Eu^{2+}$ contributions at 127.20 and 132.70 eV and $Eu^{3+}$ contributions at 135.50 and 141.00 eV in colloidal EuS nanocrystals. Their effective separation of 5.50 eV for both europium oxidation states agrees closely with the corresponding values of 5.60 and 5.41 eV obtained for $Eu_3S_4$, with differences of 0.10 and 0.09 eV, respectively. Furthermore, the separation between the lower-binding-energy $Eu^{2+}$ and $Eu^{3+}$ components amounts to 8.11 eV in $Eu_3S_4$, compared with 8.30 eV in the EuS nanocrystals. The corresponding separation between the higher-binding-energy components is 7.92 eV in $Eu_3S_4$ and 8.30 eV in the EuS nanocrystals. These internal energy differences provide an additional basis for comparing europium chemical states across independent investigations because they are insensitive to uniform shifts of the binding-energy scale associated with charge referencing. De Siena et al. **[47]** additionally demonstrated that the relative contributions of $Eu^{2+}$ and $Eu^{3+}$ depend on the photoelectron kinetic energy and the associated data acquisition depth. Their Eu 4d analysis yielded $Eu^{2+}$ and $Eu^{3+}$ spectral contributions of 44% and 56%, respectively, whereas the more surface-sensitive Eu $3d_{5/2}$ measurement yielded corresponding contributions of 24% and 76%. The enhanced trivalent contribution at shallower acquisition depths was associated with preferential oxidation of the nanocrystal surfaces. These observations are particularly relevant to the present synchrotron measurements, where the excitation energy of 340 eV produces Eu 4d photoelectrons with kinetic energies of approximately 200 eV, thereby emphasizing the chemical composition of the near-surface region.

Further experimental evidence for the influence of atmospheric exposure on europium sulfide surfaces was provided by Dobrotvorska et al. **[168]**, who investigated approximately 20 nm thick EuS protective coatings deposited on bismuth films following nine years of atmospheric exposure at room temperature. Their published Eu 4d spectrum of the exposed coating exhibits prominent features near 136 and 142 eV, closely resembling the dominant spectral features observed in the present investigation. The persistence of the accompanying sulfide-related S 2p emission demonstrates the coexistence of sulfur-containing environments with pronounced higher-binding-energy Eu 4d contributions following prolonged atmospheric exposure. Similarly, Nakashima et al. **[169]** investigated the chemical composition of PbS/EuS core–shell nanocrystals using Eu 3d, Eu 4d, O 1s and S 2p photoemission spectroscopy. The as-prepared surfaces exhibited weak $Eu^{2+}$ contributions accompanied by pronounced $Eu^{3+}$ and O 1s intensities. Successive $Ar^+$ ion etching increased the $Eu^{2+}$ contributions in both the Eu 3d and Eu 4d regions while substantially decreasing the O 1s intensity. The authors interpreted these observations in terms of an oxygen-rich outer region surrounding the crystalline EuS shell. Together with the findings of De Siena et al., these results establish the importance of surface oxidation in determining the experimentally observed europium valence distribution in sulfide systems.

The interpretation of $Eu_3S_4$ requires additional consideration of its intrinsically mixed-valent electronic structure. Charge neutrality in stoichiometric $Eu_3S_4$ requires one $Eu^{2+}$ and two $Eu^{3+}$ ions per formula unit, corresponding to formal cation fractions of 33.33% and 66.67%, respectively. The experimentally determined $Eu^{3+}$ spectral contribution of 90.27% exceeds the formal bulk fraction by 23.60 percentage points. The intrinsic presence of trivalent europium, together with the preferential contribution of oxygen-modified surface environments at low photoelectron kinetic energies, provides a physical basis for the enhanced higher-binding-energy spectral weight observed in the present investigation. The formation of oxygen-coordinated europium environments and mixed Eu–O–S coordination during atmospheric exposure can contribute additional $Eu^{3+}$ intensity while attenuating photoemission from the underlying sulfide lattice. Screened $Eu^{3+}$ final states also complicate assignment of the weaker pair. Eu(III) compounds exhibit shake-down satellites at 127.25–129.10 eV [25, 158]. The simultaneous consideration of absolute binding energies, internal energy separations, multiplet interactions and complementary sulfur, oxygen and valence-band spectra therefore provides a more comprehensive interpretation of the europium electronic structure.

The comparatively limited availability of experimentally resolved Eu 4d photoemission data for mixed-valent $Eu_3S_4$ gives particular significance to the present investigation. The acquisition of $Eu_3S_4$ and EuS spectra under identical synchrotron excitation energies, analyzer settings, binding-energy referencing procedures and spectral decomposition conditions enables a systematic comparison of europium electronic configurations in two chemically related sulfides with fundamentally different formal valence distributions. Combined with photon-energy-dependent S 2p measurements, O 1s analysis and valence-band spectroscopy, the present results provide a comparatively rare quantitative Eu 4d reference dataset for mixed-valent $Eu_3S_4$ thin films and establish a basis for distinguishing intrinsic mixed valence from surface-induced modifications of europium coordination in rare-earth sulfides.

### 3.2.4 EuS — Eu 4d signatures of surface oxidation in a divalent sulfide

Charge neutrality in stoichiometric EuS places Eu in the divalent $4f^7$ configuration [3]. Figure 5 shows two prominent Eu 4d maxima at 136.0 and 141.5 eV and a weaker feature near 128 eV in the EuS film. The two maxima lie close to those of mixed-valent $Eu_3S_4$. For EuS, this raises the possibility that surface chemistry contributes to the high-binding-energy signal [9]. We averaged 50 Eu 4d scans at $h\nu = 340$ eV under the same conditions as for $Eu_3S_4$. The fit used a Shirley background and two effective doublets, each with a 3:2 integrated $4d_{5/2}$ to $4d_{3/2}$ area ratio.

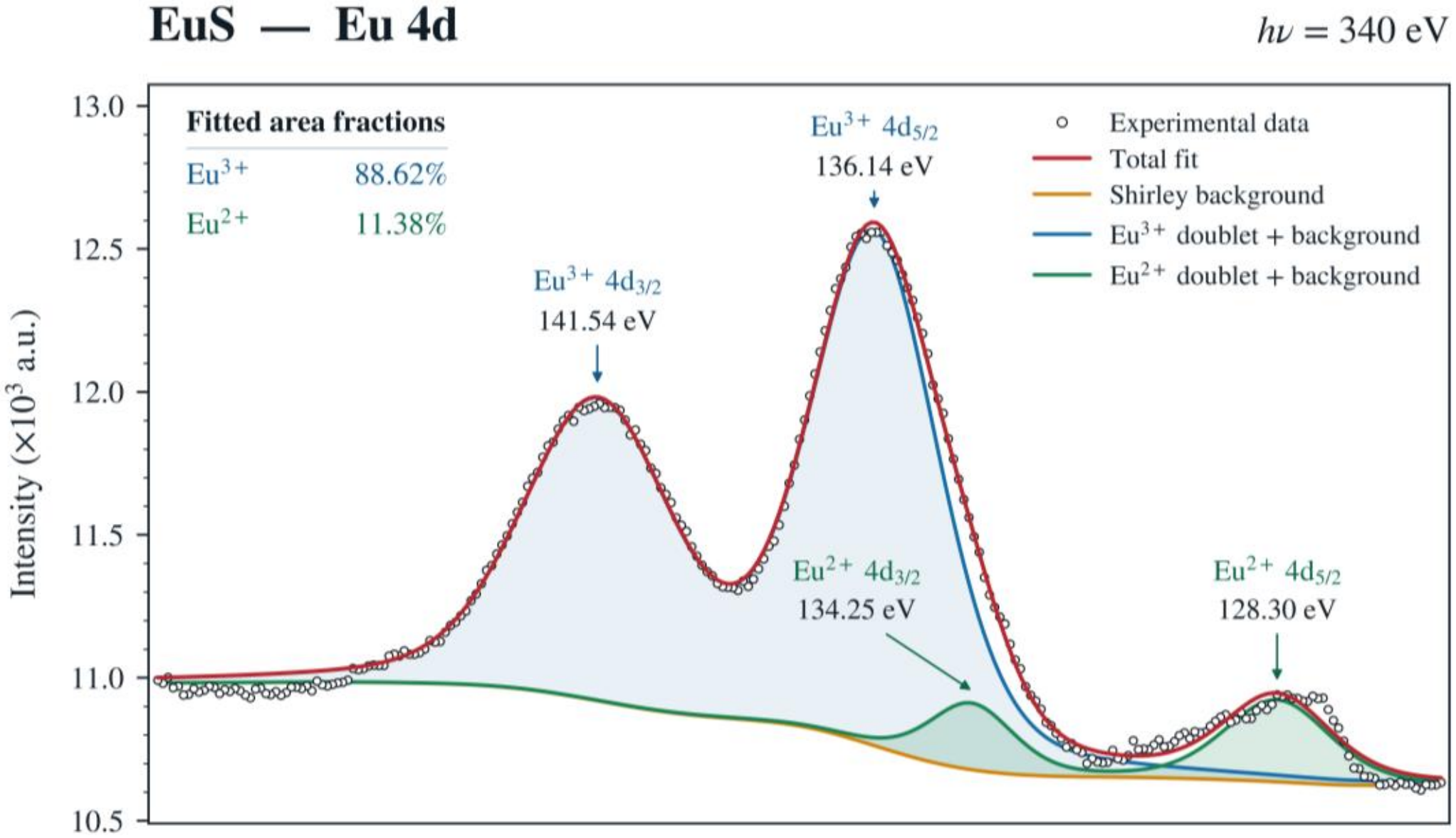

**Figure 5.** Eu 4d spectrum of EuS at $h\nu = 340$ eV. Open circles show the 50-scan mean. Red denotes the total fit and orange the Shirley background. Green and blue show the $Eu^{2+}$ and $Eu^{3+}$ doublets, respectively, each with the background added. Arrows mark fitted centers.

The $Eu^{2+}$ pair at 128.30 and 134.25 eV accounts for 11.38% of the fitted area, with FWHM values of 2.42 and 1.94 eV, respectively. The $Eu^{3+}$ pair at 136.14 and 141.54 eV accounts for 88.62%, with corresponding FWHM values of 2.97 and 3.46 eV. The effective energy separations are 5.96 and 5.39 eV for $Eu^{2+}$ and $Eu^{3+}$, respectively. The fitted centers represent groups of unresolved multiplet lines [9, 117]. Table 7 provides a direct comparison with the EuS nanocrystals investigated by De Siena et al. [47], who assigned components at 127.20 and 132.70 eV to $Eu^{2+}$ (44%) and 135.50 and 141.00 eV to $Eu^{3+}$ (56%). The present $Eu^{2+}$ centers are higher by 1.10 and 1.55 eV, while the $Eu^{3+}$ centers differ by only 0.64 and 0.54 eV. The reported effective separation of 5.50 eV for both oxidation states is comparable to the present values. Differences in morphology, data acquisition depth, energy referencing and multiplet treatment limit direct quantitative comparison of the fitted spectral areas and their interpretation as oxidation-state populations.

The 128.30 eV feature also lies close to the 128.23 eV $Eu^{2+}$ line in air-exposed $EuCl_2$ nanoprisms [170] and the 128.45 eV $Eu^{3+}$ shake-down satellite of $Eu_2O_3$ [25, 158]. Likewise, the higher-energy pair overlaps the 136.20 and 141.90 eV lines of $Eu(OH)_3$ nanorods [166], highlighting the energetic similarities between europium in different chemical coordination environments. The occupied Eu 4f feature at 1.5–1.6 eV persists (Section 3.6.3.2), with its relative spectral weight increasing from 3.46% at 150 eV to 6.42% at 250 eV, reflecting the combined influence of data acquisition depth and photon-energy-dependent photoionization cross sections. Together, the Eu 4d and valence-band results support the coexistence of EuS-like electronic states and oxygen-modified europium environments within the near-surface region. The pronounced $Eu^{3+}$ contribution highlights the susceptibility of EuS surfaces to chemical modification, while the persistence of occupied Eu 4f states provides complementary evidence for the retention of divalent europium.

**Table 7.** Comparison of Eu 4d binding energies and satellite features measured for $Eu_3S_4$ and EuS with literature values for europium-containing compounds and elemental europium. All binding energies are expressed in eV.

| Material | $Eu^{2+}$ $4d_{5/2}$ | $Eu^{2+}$ $4d_{3/2}$ | $Eu^{3+}$ $4d_{5/2}$ | $Eu^{3+}$ $4d_{3/2}$ | $Eu^{3+}$ satellite | $Eu^0$ 4d | Reference |
|---|---|---|---|---|---|---|---|
| **$Eu_3S_4$ film** | **128.16** | **133.76** | **136.27** | **141.68** | **—** | **—** | **This work** |
| **EuS film** | **128.30** | **134.25** | **136.14** | **141.54** | **—** | **—** | **This work** |
| EuS nanocrystals | 127.2 | 132.7 | 135.5 | 141.0 | — | — | [47] |
| EuS–CdS nanocrystals | 128.10 | — | 136.10 | 141.10 | — | — | [167] |
| EuS–ZnS nanocrystals | 128.10 | — | 135.70 | 140.90 | — | — | [167] |
| EuS coating on Bi (air-exposed) | — | — | 136 | 142 | — | — | [168] |
| $Eu^0$ (metal) | — | — | — | — | — | 128.16 ± 0.06 (4d) | [118, 155] |
| $Eu^0$ (metal) | — | — | — | — | — | 128.40 ($4d_{5/2}$) | [118] |
| $Eu^0$ (metal) | — | — | — | — | — | 129.20 ($4d_{5/2}$) | [118, 156] |
| EuTe | 127.87–131.52 | 134.10 | — | — | — | — | [154] |
| $EuTe_4$ | 127.81–131.49 | 133.98 | — | — | — | — | [154] |
| EuO/Si | 129.19 | — | — | — | — | — | [171] |
| $EuTiO_3$ | 128.40 | — | — | — | — | — | [152] |
| $EuTi(O,N)_{3±δ}$ | 127.90 | 133.50 | — | 140.90 | — | — | [152] |
| $EuTiO_{3-δ}F_δ$ | 128.80 | 134.70 | — | — | — | — | [172] |
| $EuCl_2$ (partially oxidized) | 128.40 | 134.20 | 136.70 | 142.30 | — | — | [153] |
| $EuCl_2$ nanoprisms (partially oxidized) | 128.23 | 134.00 | 136.00 | 142.23 | — | — | [170] |
| $EuCl_3$ | — | — | 137.30 | 142.90 | — | — | [153] |
| $Ba_{0.5}Eu_{0.5}TiO_3$ (Ar-treated) | 126.80, 128.60 | 132.80 | 135.40 | 138.50, 141.20 | — | — | [159] |
| $Ba_{0.5}Eu_{0.5}TiO_3$ (air-treated) | 127.50, 130.70 | — | 134.60, 136.20 | 140.80, 141.70 | — | — | [159] |

| Material | $Eu^{2+}$ $4d_{5/2}$ | $Eu^{2+}$ $4d_{3/2}$ | $Eu^{3+}$ $4d_{5/2}$ | $Eu^{3+}$ $4d_{3/2}$ | $Eu^{3+}$ satellite | $Eu^{0}$ 4d | Reference |
| --- | --- | --- | --- | --- | --- | --- | --- |
| Eu-containing functionalized silica | — | — | 136.00 | 141.00 | — | — | [160] |
| Eu-doped $TiO_x$ | — | — | 137.70 | 142.80 | — | — | [161] |
| Eu-doped $ZrO_2$ | 131.10 | 136.90 | 135.70 | 141.30 | — | — | [173] |
| Eu-doped $TeO_2$ | 130.90 | 136.40 | 136.76 | 142.36 | — | — | [174] |
| $Eu_2O_3$ | — | — | 134.90–136.50 | — | — | — | [157] |
| $Eu_2O_3$ | — | — | 135.60 | — | — | — | [118] |
| $Eu_2O_3$ (NIST) | — | — | 135.80 | — | — | — | [118]. See also [163]. |
| $Eu_2O_3$ | — | — | 135.90 | — | — | — | [118, 162] |
| $Eu_2O_3$ | — | — | 135.05 | — | 128.45 | — | [25, 158] |
| $Eu_2(MoO_4)_3$ | — | — | 136.30 | — | — | — | [157] |
| $EuNbO_4$ | — | — | 135.80 | — | — | — | [157] |
| $EuCrO_3$ | — | — | 135.60 | — | — | — | [118] |
| $EuAlO_3$ | — | — | 135.60 | — | — | — | [157] |
| $EuMnO_3$ | — | — | 134.30 | — | — | — | [157] |
| $Eu(OH)_3$ | — | — | 135.11<br>136.89 ± 0.20 | 141.22 | — | — | [118, 165] |
| $Eu(OH)_3$ (nanorods) | — | — | 136.20 | 141.90 | — | — | [166] |
| $Eu_2(C_2O_4)_3$ | — | — | 134.40 | — | — | — | [157] |
| $Eu_2(C_2O_4)_3$ | — | — | 135.10 | — | — | — | [118, 164] |
| $Eu_2(C_2O_4)_3$ | — | — | 134.20 | — | 127.25 | — | [25, 158] |
| $Eu(acac)_3$ | — | — | 136.10 | — | 129.00 | — | [25, 158] |
| $Eu_2(CO_3)_3$ | — | — | 136.50 | — | 129.10 | — | [25, 157, 158] |
| $Eu_2(SO_4)_3$ | — | — | 136.90 | — | — | — | [157] |
| $Eu_2(SO_4)_3$ | — | — | 137.50 | — | — | — | [118, 164] |
| $Eu_2(SO_4)_3$ | — | — | 136.85 | — | 127.85 | — | [25, 158] |
| $Eu(NO_3)_3$ | — | — | 137.70 | — | — | — | [157] |
| $Eu(NO_3)_3$ | — | — | 137.65 | — | 127.45 | — | [25, 158] |

### 3.2.5 $MoS_2$ — Mo 3d chemical states and overlap with S 2s

Figure 6 shows the Mo 3d and S 2s spectrum of the ALD-grown $MoS_2$ film (run L5507) at $h\nu = 340$ eV. Deposition at 300 °C used $Mo(thd)_3$ and $H_2S$ [97, 98]. At this excitation energy, the nominal kinetic energies of the photoelectrons span approximately 104–113 eV. The fivefold vertical enlargement in Figure 6(b) reveals the weaker oxide and S 2s contributions. Table 8 gives the binding energies, peak widths, spin–orbit splittings and relative Mo 3d areas.

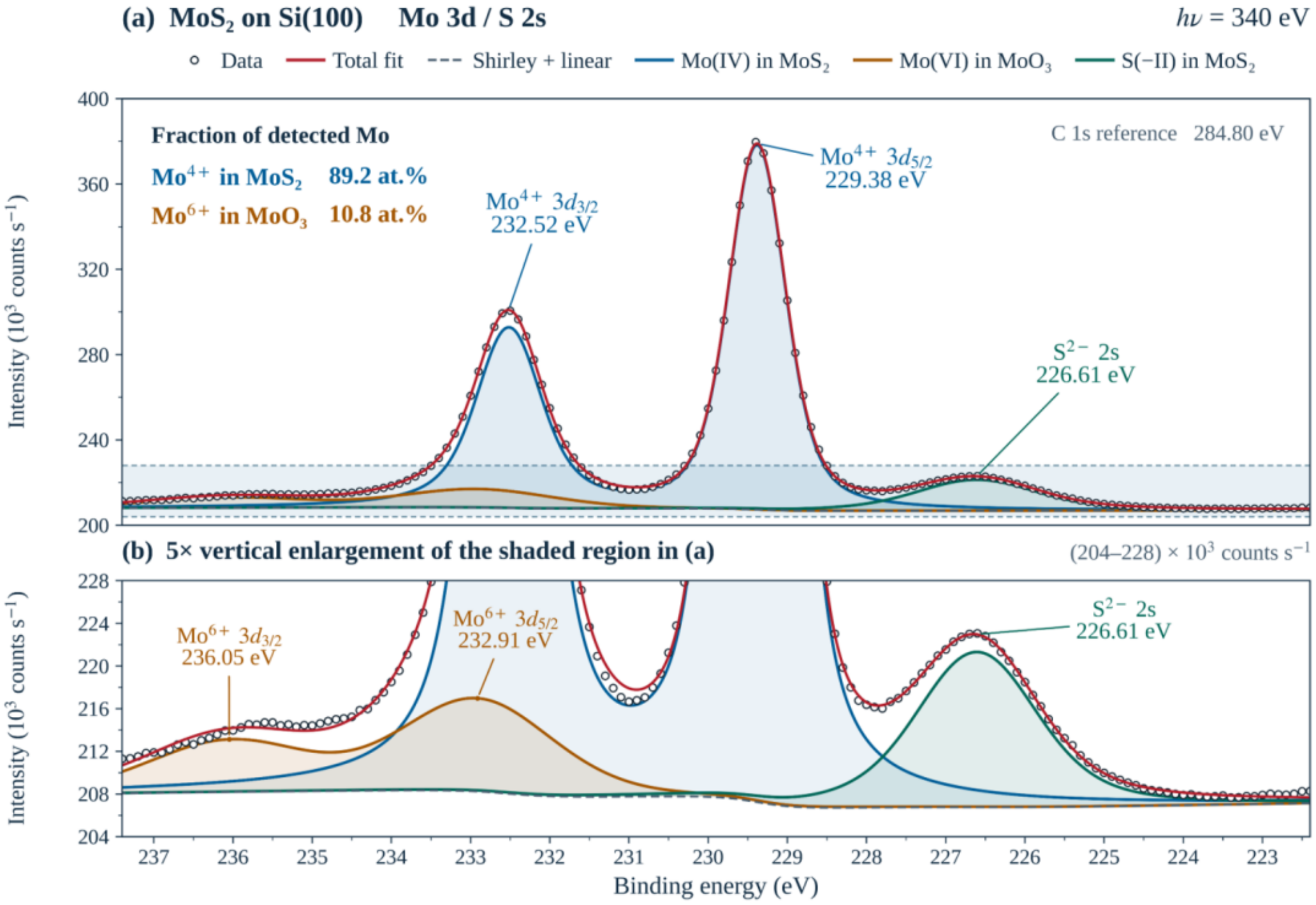

**Figure 6.** Mo 3d and S 2s in $MoS_2$. Mo 3d data acquisition depth is approximately 1.6 nm at 340 eV. Panel (a) shows the full spectrum. Panel (b) enlarges the shaded intensity interval in (a) fivefold to show the $MoO_3$ doublet and $S^{2-}$ 2s singlet in the same fit. Percentages are normalized to the summed Mo 3d doublet areas, excluding S 2s.

At $h\nu$ = 340 eV, the nominal kinetic energy of $Mo^{4+}$ $3d_{5/2}$ photoelectrons is 110.62 eV, yielding a TPP-2M inelastic mean free path of 0.52 nm in bulk $MoS_2$ and an estimated 95% data acquisition depth of 1.6 nm at normal emission [67, 111]. The binding-energy scale was corrected by +0.40 eV using the C 1s reference at 284.80 eV [74]. The unsmoothed spectrum (222.40–237.40 eV) was fitted using two Voigt doublets representing sulfide-coordinated $Mo^{4+}$ ($MoS_2$) and oxide-coordinated $Mo^{6+}$ ($MoO_3$), together with an independent $S^{2-}$ 2s singlet on a Shirley background with a linear term [58, 75, 112]. A common spin–orbit separation of 3.14 eV, consistent with Jones et al. [7], and additional $3d_{3/2}$ broadening associated with Coster–Kronig decay were employed.

As summarized in Table 8, the sulfide-associated $Mo^{4+}$ doublet appears at 229.38 and 232.52 eV, with FWHM values of 0.86 and 0.99 eV, respectively, accounting for 89.2% of the fitted Mo 3d area. The oxide-associated $Mo^{6+}$ doublet appears at 232.91 and 236.05 eV, with broader FWHM values of 2.27 and 2.38 eV, accounting for the remaining 10.8%. The positive chemical shift of 3.53 eV reflects the higher formal oxidation state and oxygen coordination of Mo in $MoO_3$. The broader oxide components are consistent with a greater distribution of local chemical environments. The separation of only 0.39 eV between the $Mo^{4+}$ $3d_{3/2}$ and $Mo^{6+}$ $3d_{5/2}$ components results in substantial spectral overlap. Varying the common $3d_{3/2}$-to-$3d_{5/2}$ branching ratio between 0.60 and 0.70 yielded an optimum value of 0.60 (Figure 6 and Table 8). The $S^{2-}$ 2s singlet at 226.61 eV (FWHM = 1.82 eV), located 2.77 eV below the $Mo^{4+}$ $3d_{5/2}$ component, provides complementary evidence for retained sulfide bonding. The vertically enlarged spectrum in Figure 6(b) facilitates visualization of the weaker oxide contributions.

The 340 eV measurement combines surface sensitivity with a strong Mo 3d signal. A separate fit to the Mo 3d region of the 650 eV survey yielded a sulfide-associated fraction of approximately 92–100%, depending on background and line shape. The direction of the change is consistent with preferential surface oxidation, but the lower resolution of the survey limits quantitative comparison. We therefore use the 340 eV spectrum for chemical-state quantification.

**Table 8.** Mo 3d and S 2s binding energies, full widths at half maximum (FWHM) and Mo chemical-state fractions.

| Parameter | $Mo^{4+}$ in $MoS_2$ | $Mo^{6+}$ in $MoO_3$ | $S^{2-}$ 2s |
| --- | --- | --- | --- |
| $3d_{5/2}$ or 2s (eV) | 229.38 | 232.91 | 226.61 |
| $3d_{3/2}$ (eV) | 232.52 | 236.05 | — |
| $3d_{5/2}$ or 2s FWHM (eV) | 0.86 | 2.27 | 1.82 |
| $3d_{3/2}$ FWHM (eV) | 0.99 | 2.38 | — |
| Spin-orbit separation (eV) | 3.14 | 3.14 | — |
| Fraction of Mo 3d area (%) | 89.2 | 10.8 | — |

#### 3.2.5.1 Mo chemical states and peak overlap

The binding energies of sulfide-associated $Mo^{4+}$ and oxide-associated $Mo^{6+}$ obtained in the present investigation are compared with published values in Table 9. The $Mo^{4+}$ doublet at 229.38 and 232.52 eV agrees closely with the characteristic $MoS_2$ binding energies reported for films prepared by different deposition techniques. Jiménez-Arévalo et al. [175] reported corresponding binding energies of 229.4 and 232.5 eV for their salt-assisted CVD sample MS-2.1, differing from the present results by only 0.02 eV for each component. Ganta et al. [57] reported 229.1 and 232.3 eV, while Wree et al. [35] obtained 229.70 and 232.91 eV for MOCVD-grown $MoS_2$. The correspondence across these independently investigated specimens supports the assignment of the dominant doublet to $Mo^{4+}$ in $MoS_2$.

**Table 9.** Comparison of experimental and published Mo 3d, S 2s and S 2p binding energies (eV) for $MoS_2$ and $MoO_3$.

| Specimen or reference | $Mo^{4+}$ in $MoS_2$<br>$3d_{5/2}$ / $3d_{3/2}$ | $Mo^{6+}$ in $MoO_3$<br>$3d_{5/2}$ / $3d_{3/2}$ | $S^{2-}$ 2s | S 2p<br>$2p_{3/2}$ / $2p_{1/2}$ |
| --- | --- | --- | --- | --- |
| **$MoS_2$, this work** | **229.38 / 232.52** | **232.91 / 236.05** | **226.61** | **See Section 3.3.5** |
| MOCVD $MoS_2$ [175] | 229.4 / 232.5 | 232.6 / 235.7 | 226.5 | — |
| MOCVD $MoS_2$ [35] | 229.70 / 232.91 | 232.64 / 235.84 | 227.5 | — |
| Air-oxidized $MoS_2$ [123] | 229.0 / 232.2 | 232.8 / 236.0 | — | — |
| Crystalline α-$MoO_3$ [176] | — | 232.8 / 236.0 | — | — |
| ALD $MoS_2$ [177] | — | 232.9 / — | — | — |
| Ganta et al. [57] | 229.1 / 232.3 | 232.2 / 235.4 | 226.3 | 162.0 / 163.2 |
| $MoS_2$ and $MoO_3$ [119] | 229.3 / — | 232.7 / — | — | — |
| $MoS_2$ [120] | 228.9–229.1 / 232.0–232.3 | — | 226.1–226.7 | 161.9, 161.8 / 163.1 |
| $MoS_2$ [121] | 229.1–229.2 / 232.25–232.35 | — | — | 162 / — |
| $MoS_2$ and $MoO_3$ [122] | 228.5 / — | 232.2 / — | — | 160.6–161.1 / 161.8–162.3 |
| $MoS_2$ [114] | 229.76–230.11 / 232.82–233.25 | — | 227.04–227.31 | — |

The internal separation between the $Mo^{4+}$ $3d_{5/2}$ and $S^{2-}$ 2s components provides an additional criterion for identifying sulfide coordination that is insensitive to uniform binding-energy referencing corrections. The value of 2.77 eV obtained here agrees closely with the 2.80 eV derived from the measurements of Ganta et al. [57] and the 2.90 eV derived from Jiménez-Arévalo et al. [175]. The S 2s binding energy of 226.61 eV also falls within the interval of 226.1–226.7 eV reported in [120]. These observations provide complementary evidence for the preservation of Mo–S coordination within the investigated near-surface region. The oxide-associated $Mo^{6+}$ doublet at 232.91 and 236.05 eV exhibits a chemical shift of +3.53 eV relative to the corresponding $Mo^{4+}$ sulfide components. This value falls within the range of 2.94–3.80 eV derived from the respective lower-binding-energy $MoS_2$ and $MoO_3$ components reported in [35, 57, 123, 175]. Szoszkiewicz et al. [123] reported $MoO_3$ components at 232.8 and 236.0 eV following atmospheric oxidation of $MoS_2$ crystals. Elkaffas et al. [176] obtained identical binding energies for crystalline $\alpha$-$MoO_3$. The respective differences of only 0.11 and 0.05 eV from the present measurements support the assignment to $Mo^{6+}$ in $MoO_3$. Similarly, Mattinen et al. [177] reported a $Mo^{6+}$ $3d_{5/2}$ binding energy of 232.9 eV for ALD-grown $MoS_2$.

The $Mo^{6+}$ $3d_{5/2}$ component at 232.91 eV lies only 0.39 eV above the $Mo^{4+}$ $3d_{3/2}$ component at 232.52 eV, producing substantial spectral overlap in Figure 6(a). The less-overlapped $Mo^{6+}$ $3d_{3/2}$ contribution at 236.05 eV, highlighted in the vertically enlarged spectrum in Figure 6(b), provides an important constraint for determining the oxide contribution. A similar overlap occurs in the MOCVD-grown $MoS_2$ spectrum reported by Wree et al. [35], where the $Mo^{6+}$ $3d_{5/2}$ component lies 0.27 eV below the $Mo^{4+}$ $3d_{3/2}$ component. In both investigations, the higher-binding-energy $Mo^{6+}$ partner near 236 eV provides the clearest spectroscopic distinction between the sulfide and oxide environments. The fitted FWHM values also exhibit systematic differences between the two chemical states. The $Mo^{4+}$ components have widths of 0.86 and 0.99 eV, while those of $Mo^{6+}$ are 2.27 and 2.38 eV, respectively. These broader oxide features are comparable to the widths of 2.5 eV reported by Ganta et al. [57] and 2.18 eV reported in [122]. The broader distribution of $Mo^{6+}$ intensity makes integrated doublet intensities particularly important for chemical-state quantification. The relative atomic fractions were determined by integrating both members of each doublet and normalizing their contributions to the combined Mo 3d intensity [58, 75]. Differences in deposition conditions, microstructure and atmospheric exposure may also influence their susceptibility to surface oxidation. The comparison in Table 9 reveals consistent binding-energy positions, chemical shifts and characteristic differences in peak widths for sulfide-associated $Mo^{4+}$ and oxide-associated $Mo^{6+}$ across independently investigated molybdenum sulfide and oxide specimens. The dominant $MoS_2$ contribution, together with the characteristic $S^{2-}$ 2s emission and minority $MoO_3$ contribution, supports substantial preservation of sulfide coordination despite partial oxidation of the air-exposed surface. The complementary S 2p binding-energy data compiled in Table 9 are discussed further in Section 3.3.5.

#### 3.2.5.2 Oxygen substitution and $MoO_3$ formation

Oxygen incorporation into $MoS_2$ can modify the local coordination of Mo without necessarily changing its formal oxidation state. Pető et al. [37] observed individual oxygen atoms substituting sulfur within the basal plane of monolayer $MoS_2$ exposed to ambient air. Such isovalent substitution of $O^{2-}$ for $S^{2-}$ preserves formal $Mo^{4+}$, analogous to the retention of $Hf^{4+}$ during oxygen incorporation into $HfS_2$ (Section 3.2.1). Grünleitner et al. [38] further demonstrated that oxygen passivates sulfur vacancies, reducing the spectroscopic contribution associated with undercoordinated Mo. In contrast, the $Mo^{6+}$ doublet identified in the present investigation provides direct evidence of oxidative chemical modification beyond isovalent oxygen substitution.

The extent of $MoS_2$ oxidation depends on growth conditions, initial surface chemistry and subsequent environmental exposure. Rajput et al. [178] observed amorphous $MoO_3$ nanorods on CVD-grown $MoS_2$ nanosheets following approximately 36 months of ambient exposure. Using operando measurements, Park et al. [179] detected oxidation of as-grown $MoS_2$ monolayers at 100 °C under 3 vol.% $O_2$ in He, whereas removing pre-existing oxide particles increased the oxidation onset temperature to 300 °C. These findings demonstrate the influence of existing surface oxide species on subsequent oxidation. Lee et al. [180] monitored work-function evolution using ambient-pressure XPS during the conversion of $MoS_2$ into a mixed $MoO_3/MoS_2$ layer and subsequently into $MoO_3$, establishing a relationship between oxidation-induced chemical modifications and surface electronic properties.

In the present film, the coexistence of sulfide-associated $Mo^{4+}$ (89.2%) and oxide-associated $Mo^{6+}$ (10.8%) demonstrates partial oxidation while retaining the dominant $MoS_2$ chemical environment.

Unlike $HfS_2$, where oxygen incorporation can preserve the formal $Hf^{4+}$ oxidation state, the Mo 3d spectrum contains a higher-valence component consistent with $MoO_3$. This assignment complements the O 1s analysis, which may additionally contain contributions from silicon oxide, hydroxyl groups and adsorbed oxygen-containing species.

## 3.3 Sulfur 2p as a common probe of metal–sulfur coordination

The S 2p core level provides a common spectroscopic probe for comparing local sulfur coordination, chemical bonding and near-surface modifications across $HfS_2$, $ReS_2$, $Eu_3S_4$, EuS and $MoS_2$. Complementing the metal core-level analysis presented in Section 3.2, the S 2p spectra reveal variations in metal–sulfur bonding, sulfur-deficient environments, S–S bond formation and oxygen-induced modifications of sulfur coordination. Photon-energy-dependent measurements enable nondestructive depth profiling, allowing the preferential enrichment of different sulfur chemical environments near the surface to be distinguished from their contributions at greater data acquisition depths [67]. The following subsections examine these material-specific sulfur environments through their characteristic binding energies, relative chemical shifts and depth-dependent spectral contributions, establishing a comparative understanding of the surface and subsurface chemistry of the five metal sulfides.

### 3.3.1 $HfS_2$ — depth-dependent sulfur coordination and near-surface oxidation

Figure 7 shows the $HfS_2$ S 2p spectra at 230, 360, 570 and 700 eV. Varying the photon energy changed the sampling depth without ion sputtering. The estimated data acquisition depths ($d_{95}$) are 1.43, 2.08, 3.23 and 3.91 nm, respectively. These estimates use TPP-2M inelastic mean free paths and exponential attenuation at normal emission through the 15 nm film. Each spectrum was fitted over 157.0–166.5 eV with two pseudo-Voigt doublets on a linear baseline with a Shirley-type background contribution. Each doublet had a spin–orbit separation of 1.18 eV, an integrated S $2p_{3/2}$-to-S $2p_{1/2}$ area ratio of 2:1 and a common full width at half maximum (FWHM) for its two peaks. Sulfide-like sulfur (A) accounts for 89.3–94.9% of the fitted S 2p area. The higher-binding-energy doublet (B) is assigned to oxygen-modified sulfur in mixed Hf–O–S environments (Table 10).

At 230 eV ($d_{95}$ = 1.43 nm, Figure 7a), the sulfide-like doublet at 161.30 and 162.48 eV accounts for 90.3% of the fitted S 2p area. Doublet B at 162.44 and 163.62 eV contributes 9.7%. Its S $2p_{3/2}$ peak lies 1.14 eV above that of A. At 360 eV ($d_{95}$ = 2.08 nm, Figure 7b), doublet A at 161.14 and 162.32 eV contributes 89.3%. Doublet B at 162.25 and 163.43 eV reaches its largest fitted fraction, 10.7%. The B–A separation changes by only 0.02 eV between the two most surface-sensitive spectra (1.14 and 1.12 eV). We calculated these separations from the unrounded peak positions.

At 570 eV ($d_{95}$ = 3.23 nm, Figure 7c), the sulfide-like fraction rises to 92.6% at 160.71 and 161.89 eV. Doublet B at 161.91 and 163.09 eV contributes 7.4% and lies 1.20 eV above A. At 700 eV ($d_{95}$ = 3.91 nm, Figure 7d), doublet A at 160.45 and 161.63 eV accounts for 94.9% of the area. Doublet B at 161.76 and 162.94 eV contributes 5.1%, with a separation of 1.32 eV from A calculated before rounding the peak positions.

Between 230 and 700 eV, the S $2p_{3/2}$ binding energy decreases by 0.85 eV for A and 0.68 eV for B. The separation between the two components therefore increases by 0.17 eV. A uniform shift of the energy scale would leave these differences unchanged. Each measurement integrates emission from the surface and underlying material, so the peak positions cannot be assigned to individual layers at the nominal depths. The FWHM of each peak in A increases from 1.18 to 1.20, 1.46 and 1.68 eV with increasing photon energy. The FWHM of each peak in B was held at 0.90 eV. In every spectrum, the S $2p_{3/2}$ peak of B lies within 0.14 eV of the S $2p_{1/2}$ peak of A. Their overlap makes the fitted areas sensitive to peak widths and line shapes. Given this sensitivity and the overlapping sampling depths, the increase in B from 9.7% to 10.7% does not establish a subsurface maximum. Its subsequent decrease by 3.3 and then 2.3 percentage points is consistent with preferential oxygen coordination near the surface (Figure 2 and Section 3.2.1).

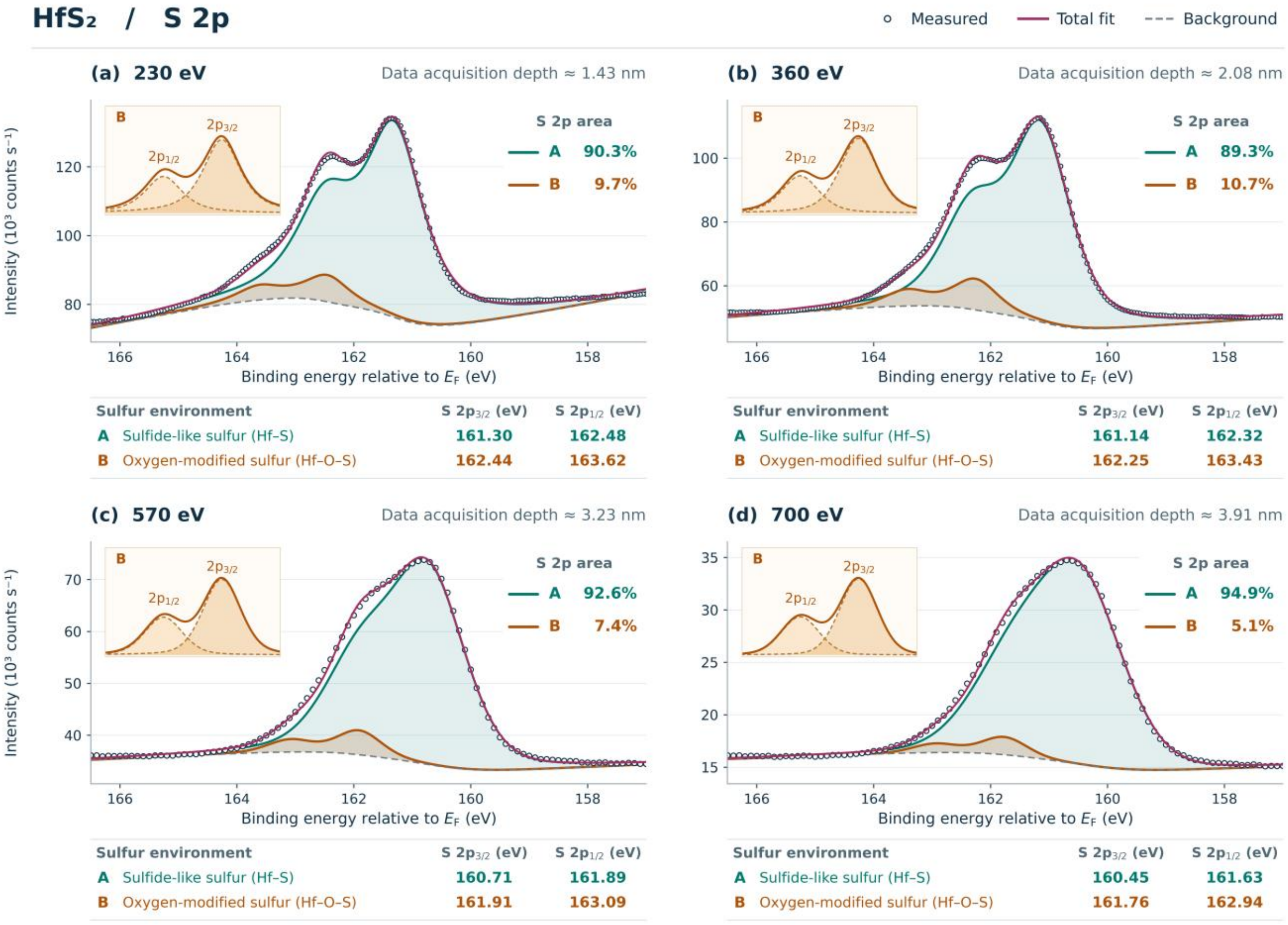

**Figure 7.** S 2p spectra of $HfS_2$ at (a) 230 eV, (b) 360 eV, (c) 570 eV and (d) 700 eV, with estimated $d_{95}$ values of 1.43, 2.08, 3.23 and 3.91 nm, respectively. Green denotes sulfide-like sulfur (A, Hf–S) and orange the proposed oxygen-modified environment (B, Hf–O–S). Percentages refer to the total fitted S 2p area. Each inset shows the normalized, background-subtracted B doublet and its spin–orbit components.

Hafnium is formally tetravalent in both $HfS_2$ and $HfO_2$. Partial substitution of sulfur by oxygen can change the local coordination of Hf without changing its formal oxidation state, allowing both Hf–S and Hf–O bonds to coexist in mixed Hf–O–S environments [129, 130]. Hf–O–S and $HfO_x$ environments account for 93.8% of the most surface-sensitive Hf 4f signal (Figure 2b), whereas sulfide-like sulfur contributes 90.3% and 89.3% of the two most surface-sensitive S 2p spectra. The Hf 4f and S 2p areas are normalized independently and describe different atomic populations. The substitution of oxygen for a sulfur atom can alter the electronic environment of adjacent Hf atoms while the remaining sulfur retains sulfide-like binding energies. Sulfur depletion in $HfO_x$-rich regions could further increase the relative weight of residual Hf–S bonds in S 2p. At greater sampling depths, sulfide accounts for 90.0% of Hf 4f (Figure 2a and Table 3) and 92.6–94.9% of S 2p (Figures 7c and 7d). The predominance of sulfide in both spectra at greater depths supports an oxygen-enriched region containing Hf–O–S and $HfO_x$ over sulfide-rich $HfS_2$. The area of B measures the fraction of the fitted sulfur signal assigned to this environment and cannot be converted directly into an oxygen concentration.

Table 10 compares the $HfS_2$ doublets with published S 2p spectra. At 230 eV, the S $2p_{3/2}$ energy of 161.30 eV coincides with the value reported by Cao et al. [126] for $HfS_2$ grown by solution atomic layer deposition (ALD). The S $2p_{1/2}$ positions differ by 0.22 eV (162.48 versus 162.70 eV) because the reported pair spans 1.40 eV, compared with the 1.18 eV separation used here. In a separate study, Cao et al. [125] exposed an ALD film by briefly sputtering its ZnS cap. They distinguished $HfS_2$ at 161.10/162.30 eV from ZnS at 161.50/162.70 eV. The $HfS_2$ pair agrees within 0.04 eV with our 360 eV spectrum, acquired without sputtering.

Shivayogimath et al. [124] reported 161.70/162.90 eV for $HfS_2$ on Au, and Chatterjee et al. [181] obtained 161.66/162.91 eV for $HfS_2$ flakes. Their S $2p_{3/2}$ energies exceed our 230 eV value by 0.40 and 0.36 eV, respectively. Chang et al. [182] measured 160.90/162.10 eV after removing 5 nm by Ar-ion etching from a plasma-enhanced ALD film grown at 150 °C. Wang et al. [183] reported 160.90/162.00 eV for $HfS_2$ grown on sapphire by chemical vapor deposition, as compiled by Wang et al. [184]. Both S $2p_{3/2}$ values lie between our 360 and 570 eV results. The 1.18 eV splitting used here falls within the published range of 1.10–1.40 eV and differs by 0.02 eV from the separations reported in [124, 182].

Zheng et al. [185] measured 160.80/162.00 eV for vertically oriented $HfS_2$ nanosheets on $SiO_2$/Si. At 570 eV, the two peaks of A lie 0.09 and 0.11 eV below these values, respectively. At 700 eV, the S $2p_{3/2}$ peak of A (160.45 eV) lies 0.35 eV below the lowest literature value in Table 10. In a vertical $HfS_2$/$MoS_2$ heterojunction, Son et al. [186] resolved $HfS_2$ at 161.50/162.60 eV and $MoS_2$ at 161.90/163.10 eV. Only the $HfS_2$ pair is included in Table 10. Its S $2p_{3/2}$ peak is 0.20 eV above our most surface-sensitive value. The proximity of the two sulfide doublets in that heterostructure illustrates the importance of identifying the constituent phases before interpreting the S 2p envelope.

The 0.85 eV displacement of A approaches the entire 0.90 eV spread of published $HfS_2$ S $2p_{3/2}$ energies (160.80–161.70 eV). Growth conditions, stoichiometry, substrate interactions, oxygen coordination and energy referencing may all contribute to this spread. Sputtering a protective cap [125] or removing surface material [182] also changes the region sampled relative to an intact film. None of these comparisons isolates the origin of the low binding energy at 700 eV. At this photon energy, the S $2p_{3/2}$ peak of B (161.76 eV) lies only 0.06 eV above the Hf–S peak reported for $HfS_2$ on Au [124].

Cao et al. [126] resolved sulfide and oxide contributions in Hf 4f but fitted S 2p with a single sulfide doublet. Chang et al. [182] likewise identified sulfide sulfur alongside $HfO_2$. Chatterjee et al. [181] reported an S–O feature at 169.24 eV after oxygen-plasma treatment, well above the S $2p_{3/2}$ range of B (161.76–162.44 eV) and outside our fitting window. This window therefore cannot establish whether a comparable S–O feature is present in our film. The 1.12–1.32 eV shift of B relative to A, its larger relative area in the surface-sensitive spectra and the independent Hf 4f evidence support the assignment of B to mixed Hf–O–S coordination. The absolute sulfur binding energy alone cannot establish this assignment.

**Table 10.** Experimental and published $HfS_2$ S 2p binding energies, spin–orbit separations (ΔSO), peak widths (FWHM) and relative areas. Energies are in eV. For the literature rows, $d_{95} \approx 7.6$ nm is a bulk $HfS_2$ estimate for Al Kα excitation (1486.6 eV) at normal emission. The actual sampling depth depends on the specimen and measurement geometry.

| Source and specimen | $d_{95}$ (nm) | Sulfur environment | S $2p_{3/2}$ | S $2p_{1/2}$ | ΔSO | FWHM | Relative area (%) |
| --- | ---: | --- | ---: | ---: | ---: | ---: | ---: |
| **This work,** 230 eV | 1.43 | Sulfide-like sulfur (Hf–S) | 161.30 | 162.48 | 1.18 | 1.18 | **90.3** |
| **This work,** 230 eV | 1.43 | Oxygen-modified sulfur (Hf–O–S) | 162.44 | 163.62 | 1.18 | 0.90 | **9.7** |
| **This work,** 360 eV | 2.08 | Sulfide-like sulfur (Hf–S) | 161.14 | 162.32 | 1.18 | 1.20 | **89.3** |
| **This work,** 360 eV | 2.08 | Oxygen-modified sulfur (Hf–O–S) | 162.25 | 163.43 | 1.18 | 0.90 | **10.7** |
| **This work,** 570 eV | 3.23 | Sulfide-like sulfur (Hf–S) | 160.71 | 161.89 | 1.18 | 1.46 | **92.6** |
| **This work,** 570 eV | 3.23 | Oxygen-modified sulfur (Hf–O–S) | 161.91 | 163.09 | 1.18 | 0.90 | **7.4** |
| **This work,** 700 eV | 3.91 | Sulfide-like sulfur (Hf–S) | 160.45 | 161.63 | 1.18 | 1.68 | **94.9** |
| **This work,** 700 eV | 3.91 | Oxygen-modified sulfur (Hf–O–S) | 161.76 | 162.94 | 1.18 | 0.90 | **5.1** |
| Shivayogimath et al. [124], $HfS_2$/Au | 7.6 | Hf–S | 161.70 | 162.90 | 1.20 | — | — |
| Cao et al. [125], ZnS cap, sputtered | 7.6 | Hf–S | 161.10 | 162.30 | 1.20 | — | — |
| Cao et al. [126], solution ALD | 7.6 | Hf–S | 161.30 | 162.70 | 1.40 | — | — |
| Chang et al. [182], plasma ALD, etched | 7.6 | Hf–S | 160.90 | 162.10 | 1.20 | — | — |
| Wang et al. [183], CVD, compiled by Wang et al. [184] | 7.6 | Hf–S | 160.90 | 162.00 | 1.10 | — | — |
| Chatterjee et al. [181], $HfS_2$ devices | 7.6 | Hf–S | 161.66 | 162.91 | 1.25 | — | — |
| Zheng et al. [185], vertical nanosheets | 7.6 | Hf–S | 160.80 | 162.00 | 1.20 | — | — |
| Son et al. [186], $HfS_2$/$MoS_2$ junction | 7.6 | Hf–S | 161.50 | 162.60 | 1.10 | — | — |

### 3.3.2 $ReS_2$ — sulfur coordination and depth-dependent binding-energy shifts

Figure 8 shows the S 2p spectra of the $ReS_2$ film acquired at 260, 320 and 700 eV. As the estimated data acquisition depth increases from 1.45 through 1.69 to 3.46 nm, the intensity maximum shifts from 163.45 through 163.35 to 162.50 eV. We fitted the 157–168 eV region with two spin–orbit doublets on a Shirley background with a linear term. Both doublets have a spin–orbit separation of 1.18 eV and are assigned to lattice sulfide ($ReS_2$ shown as A) and sulfide associated with sulfur vacancies ($ReS_{2-x}$, B), respectively. At data acquisition depths of 1.45 and 1.69 nm, the lattice sulfide ($ReS_2$) accounts for 54.3% and 57.0% of the fitted S 2p intensity, while the corresponding vacancy-associated sulfide ($ReS_{2-x}$) contributions are 45.7% and 43.0%. The two sulfur doublets both represent Re-bound sulfur, so their area ratio need not equal the sulfide-to-oxide ratio in Re 4f. The fitted FWHM values for A/B are 0.90/0.71, 0.90/0.70 and 1.50/1.32 eV in order of increasing data acquisition depth.

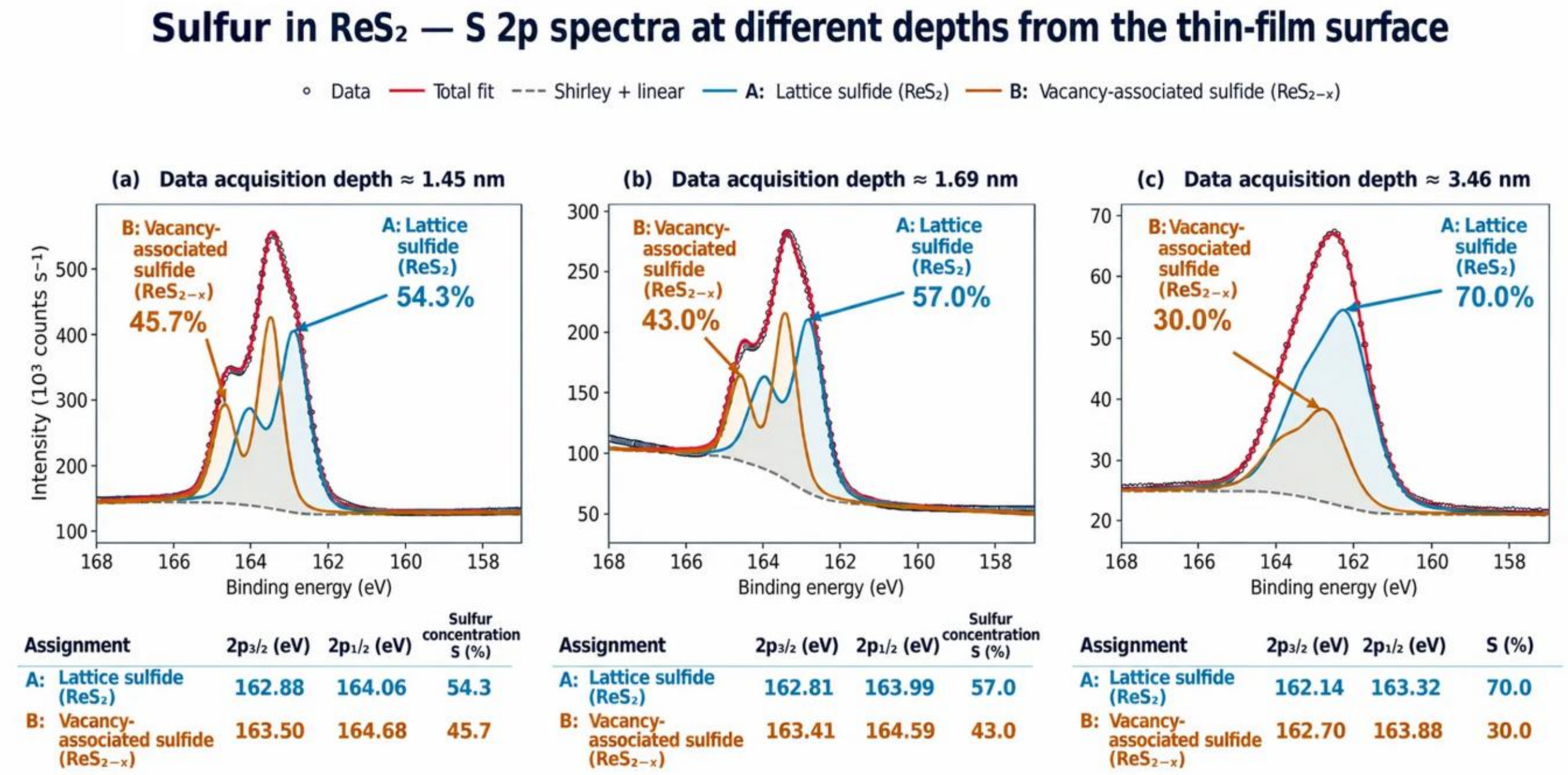

| Assignment | $2p_{3/2}$ (eV) | $2p_{1/2}$ (eV) | Sulfur concentration S (%) |
| --- | --- | --- | --- |
| A: Lattice sulfide ($ReS_2$) | 162.88 | 164.06 | 54.3 |
| B: Vacancy-associated sulfide ($ReS_{2-x}$) | 163.50 | 164.68 | 45.7 |

| Assignment | $2p_{3/2}$ (eV) | $2p_{1/2}$ (eV) | Sulfur concentration S (%) |
| --- | --- | --- | --- |
| A: Lattice sulfide ($ReS_2$) | 162.81 | 163.99 | 57.0 |
| B: Vacancy-associated sulfide ($ReS_{2-x}$) | 163.41 | 164.59 | 43.0 |

| Assignment | $2p_{3/2}$ (eV) | $2p_{1/2}$ (eV) | S (%) |
| --- | --- | --- | --- |
| A: Lattice sulfide ($ReS_2$) | 162.14 | 163.32 | 70.0 |
| B: Vacancy-associated sulfide ($ReS_{2-x}$) | 162.70 | 163.88 | 30.0 |

**Figure 8.** Photon-energy-dependent S 2p spectra of $ReS_2$ acquired at (a) 260, (b) 320 and (c) 700 eV, with estimated acquisition depths of 1.45, 1.69 and 3.46 nm for the 15 nm film. Open circles represent experimental intensities, red lines the total fits and dashed gray lines the Shirley background with a linear term. The blue (A) and orange (B) curves represent lattice sulfide ($ReS_2$) and vacancy-associated sulfide ($ReS_{2-x}$), respectively.

**A — Lattice sulfide ($ReS_2$).** The S $2p_{3/2}$ line of A shifts from 162.88 to 162.81 and 162.14 eV. In the 3.46 nm measurement, the 162.14/163.32 eV pair agrees within 0.04 eV with the 162.1/163.3 eV pair reported by Shim et al. [53]. Qin et al. [139] reported 161.37/162.63 eV for $ReS_2$ on mica, while Arya et al. [144] obtained 162.58/163.88 eV for multilayer $ReS_2$ on stainless steel. The two shallow A peaks lie 0.23–0.30 eV above the latter S $2p_{3/2}$ value. Kim [187] reported 162.9/164.2 eV for a CVD-grown $ReS_2$ monolayer on $SiO_2$ with minimal oxidation. The S $2p_{3/2}$ center closely matches our shallow A value of 162.88 eV. Yan et al. [188] measured 162.5/163.9 eV for ultrathin $ReS_2$ nanosheets supported on carbon black, providing an additional comparison for lattice sulfide.

**B — Vacancy-associated sulfide ($ReS_{2-x}$).** Zhang et al. [189] reported 162.05/163.18 eV for pristine $ReS_2$ nanosheets and an additional pair at 162.70/163.85 eV after light-induced vacancy formation. Their 0.65 eV S $2p_{3/2}$ separation is close to the 0.56–0.62 eV range calculated from the displayed centers in Table 11. At 3.46 nm, the B doublet agrees with their additional pair within 0.03 eV. We therefore assign B to sulfur bonded to Re atoms adjacent to sulfur vacancies. Its area reflects occupied sulfur sites in altered environments and cannot directly determine the sulfur deficiency x.

The S $2p_{3/2}$ line of B at 3.46 nm lies only 0.11 eV below that of A at 1.69 nm. This overlap across depths and the four inequivalent sulfur sites in $ReS_2$ [190] limit assignments based on absolute binding energy alone. From 1.45 to 3.46 nm, A and B shift by −0.74 and −0.80 eV. Over the corresponding Re 4f depths of 1.41 and 3.42 nm, the $ReS_2$ and $ReO_2$ $4f_{7/2}$ lines shift by −0.37 and −0.43 eV (Figure 3a,c). A depth-dependent electrostatic potential could contribute to the common direction of these shifts [44]. The unequal shifts and slightly different sampling depths limit the extent to which a single rigid energy shift can describe both core levels. Garg et al. [191] found that high-energy electron irradiation of CVD-grown $ReS_2$ can create sulfur vacancies and enrich the surface with released elemental sulfur, as indicated by depth-profile XPS and ToF-SIMS. They also associated the vacancies with n-type doping. These results provide a relevant precedent for defect-related changes in sulfur coordination and electronic structure.

Table 11 compares the experimentally determined binding energies of both doublets with published S 2p values. The chemical separation between A and B within each spectrum provides an additional criterion for distinguishing the two sulfur coordination environments, given the depth-dependent binding-energy shifts of both doublets. The S $2p_{3/2}$ separation, calculated as the binding energy of B minus that of A, decreases from 0.62 to 0.60 and 0.56 eV at 1.45, 1.69 and 3.46 nm, respectively. The separation changes by only 0.06 eV across the three measurements. A common shift of the energy reference cancels in this difference. The spin–orbit separation within each doublet is 1.18 eV. At 1.45 nm, the lattice S $2p_{3/2}$ peak at 162.88 eV lies within 0.02 eV of the 162.9 eV reported by Kim [187] for a CVD monolayer on $SiO_2$. Qin et al. [139] reported 161.37 eV for $ReS_2$ on mica, 1.53 eV below Kim’s value. The 1.53 eV difference between the monolayers is about twice the 0.74 eV shift of A across our depth series. Film thickness alone therefore provides little guidance in comparing these two measurements. Substrate interactions, growth conditions and energy referencing could all contribute to the difference.

Arya et al. [144] obtained 162.58 eV for $ReS_2$ grown on steel, close to the 162.5 eV reported by Yan et al. [188] for ultrathin sheets on carbon black. Both values fall between the shallowest and deepest positions of A. The lattice doublet at 3.46 nm agrees most closely with that of exfoliated $ReS_2$. Its peaks at 162.14 and 163.32 eV lie only 0.04 and 0.02 eV above the respective values reported by Shim et al. [53]. Yan et al. [188] also observed oxidized sulfur at 168.5 eV, at least 5.0 eV above every S $2p_{3/2}$ position of B in our film. The published spin–orbit separations for lattice sulfur span 1.13–1.40 eV. This variation matters when only one member of a doublet agrees across studies. At 3.46 nm, the S $2p_{1/2}$ line of B coincides at 163.88 eV with the lattice S $2p_{1/2}$ line reported by Arya et al. [144]. The S $2p_{3/2}$ lines differ by 0.12 eV because Arya et al. reported a splitting of 1.30 eV compared with 1.18 eV here.

Zhang et al. [189] reported a lattice doublet at 162.05/163.18 eV in pristine $ReS_2$ nanosheets and an additional doublet at 162.70/163.85 eV after illumination. The S $2p_{3/2}$ positions differ by 0.65 eV across those two conditions. Within our 3.46 nm spectrum, the corresponding separation is 0.56 eV. The 162.70/163.88 eV doublet of B agrees with the additional pair reported by Zhang et al. to within 0.03 eV for both spin–orbit partners. This agreement supports the assignment of B to sulfur atoms adjacent to vacancies. The spectra alone cannot establish how the defects formed or quantify the number of missing sulfur atoms.

**Table 11.** S 2p binding energies, spin–orbit separations ($\Delta SO$) and estimated 95% data acquisition depths ($d_{95}$) for $ReS_2$ and related specimens. Energies are in eV. Shaded rows show results for the 15 nm $ReS_2$ film studied here. A denotes lattice sulfide and B denotes sulfur associated with vacancies.

| Source and specimen | $d_{95}$ (nm) | S environment | S $2p_{3/2}$ | S $2p_{1/2}$ | $\Delta SO$ |
| --- | --- | --- | --- | --- | --- |
| **This work, 260 eV** | 1.45 | A, lattice sulfide | 162.88 | 164.06 | 1.18 |
| **This work, 260 eV** | 1.45 | B, vacancy-associated sulfide | 163.50 | 164.68 | 1.18 |
| **This work, 320 eV** | 1.69 | A, lattice sulfide | 162.81 | 163.99 | 1.18 |
| **This work, 320 eV** | 1.69 | B, vacancy-associated sulfide | 163.41 | 164.59 | 1.18 |
| **This work, 700 eV** | 3.46 | A, lattice sulfide | 162.14 | 163.32 | 1.18 |
| **This work, 700 eV** | 3.46 | B, vacancy-associated sulfide | 162.70 | 163.88 | 1.18 |
| Shim et al. [53], exfoliated $ReS_2$ | 5.79 | Re–S | 162.1 | 163.3 | 1.20 |
| Qin et al. [139], $ReS_2$ monolayer on mica | 0.75 | Lattice sulfide | 161.37 | 162.63 | 1.26 |
| Arya et al. [144], $ReS_2$ on steel | 6.71 | Lattice sulfide | 162.58 | 163.88 | 1.30 |

| Source and specimen | $d_{95}$ (nm) | S environment | S $2p_{3/2}$ | S $2p_{1/2}$ | ΔSO |
| --- | --- | --- | --- | --- | --- |
| Kim [187], CVD $ReS_2$ monolayer on $SiO_2$ | 0.75 | Lattice sulfide | 162.9 | 164.2 | 1.30 |
| Yan et al. [188], ultrathin $ReS_2$ on carbon black | 2.2 | Lattice sulfide | 162.5 | 163.9 | 1.40 |
| Yan et al. [188], ultrathin $ReS_2$ on carbon black | 2.2 | Oxidized sulfur ($S^{6+}$) | 168.5 | | — |
| Zhang et al. [189], pristine $ReS_2$ nanosheets | 5.11 | Lattice sulfide | 162.05 | 163.18 | 1.13 |
| Zhang et al. [189], illuminated $ReS_2$ nanosheets | 5.11 | Vacancy-associated sulfide | 162.70 | 163.85 | 1.15 |

The Re 4f spectra (Section 3.2.2, Figure 3) show that the $ReO_2$ contribution accounts for 92.5% and 93.0% of the fitted Re 4f area at data acquisition depths of 1.41 and 1.69 nm, respectively, and falls to 29.0% at 3.42 nm. The complementary $ReS_2$ fractions are 7.5%, 7.0% and 71.0%. Although oxygen coordination dominates the near-surface Re environment, the S 2p spectra reveal that the remaining sulfur predominantly retains Re–S bonding in lattice ($ReS_2$) and vacancy-associated ($ReS_{2-x}$) environments. No distinct sulfite ($SO_3^{2-}$) or sulfate ($SO_4^{2-}$) peak is resolved in the measured window. The clearest evidence for near-surface oxidation is therefore the change in the Re 4f envelope. Oxygen incorporation at sulfur-deficient sites could account for the coexistence of Re–O and Re–S bonds within the oxygen-enriched near-surface region, while Re retains its formal +4 oxidation state in both $ReS_2$ and $ReO_2$. Plumadore et al. [140] identified oxygen at defects in $ReS_2$. Shim et al. [53] likewise observed a decrease in S 2p intensity with little change in peak position as the oxide signal increased during oxygen-plasma treatment. Their oxide assignment differed from ours, but both studies show that Re–S bonding persists as Re–O coordination increases. The highest fitted S $2p_{3/2}$ energy is 163.50 eV. The feature at 164.68 eV is its $2p_{1/2}$ partner. Reference S $2p_{3/2}$ energies span 165.4–167.8 eV for sulfite and 168.5–171.0 eV for sulfate [115]. Yan et al. [188] also reported an oxidized sulfur contribution at 168.5 eV, assigned to $S^{6+}$, in their $ReS_2$/carbon black composite. This feature is 5.0 eV above the highest fitted S $2p_{3/2}$ energy in the present film, further distinguishing the B doublet from strongly oxidized sulfur. The scans extend to 169.90, 169.90 and 168.90 eV, respectively, covering only part of the sulfate range. Taken together, the Re 4f and S 2p spectra indicate an oxygen-enriched surface region in which the detected sulfur remains predominantly bonded to Re.

### 3.3.3 $Eu_3S_4$ — sulfur coordination in the mixed-valent film

Figure 9 presents the photon-energy-dependent S 2p spectra of $Eu_3S_4$ and EuS acquired at $h\nu$ = 230 and 360 eV. Increasing the photon energy increases the estimated data acquisition depth from 1.41 to 1.97 nm in $Eu_3S_4$ and from 1.41 to 2.04 nm in EuS [67]. All four spectra were resolved into three spin–orbit doublets, designated A (lattice Eu–S coordination), B (intermediate sulfur coordination) and C (high-binding-energy sulfur environments), with S $2p_{3/2}$ binding energies spanning 160.70–160.79, 161.85–161.91 and 163.62–163.78 eV, respectively. For $Eu_3S_4$ (Figure 9a, b), increasing the data acquisition depth results in an increase in the lattice Eu–S contribution (A) from 43.4% to 56.1%, accompanied by decreases in B from 26.9% to 23.5% and C from 29.8% to 20.3%. The corresponding S $2p_{3/2}$ binding energies shift from 160.79 to 160.73 eV, 161.91 to 161.86 eV and 163.71 to 163.62 eV, respectively.

### 3.3.4 EuS — sulfur coordination and comparison with $Eu_3S_4$

For EuS (Figure 9c, d), the contributions of A and B increase from 16.4% to 28.9% and from 27.3% to 31.5%, respectively, whereas C decreases substantially from 56.3% to 39.6%. The corresponding S $2p_{3/2}$ binding energies change from 160.70 to 160.73 eV, 161.85 to 161.88 eV and 163.78 to 163.75 eV, respectively. Both films exhibit increasing lattice Eu–S contributions and decreasing high-binding-energy sulfur contributions with increasing data acquisition depth. However, the substantially greater contribution of C in EuS, accounting for 56.3% of the sulfur signal at an acquisition depth of 1.41 nm compared with 29.8% in $Eu_3S_4$, indicates more pronounced near-surface modification of sulfur coordination in EuS. The comparatively small binding-energy variations within each chemical environment suggest that the principal depth-dependent changes concern the relative contributions of the three sulfur coordination environments. The chemical assignments of the three S 2p doublets (A, B and C) in Figure 9 are based on their characteristic binding energies, relative chemical shifts and depth-dependent contributions. Table 12 summarizes the experimentally determined S $2p_{3/2}$ binding energies alongside literature values for lattice sulfides, polysulfides, elemental sulfur and oxygen-containing sulfur species. These comparisons provide the basis for interpreting the three principal sulfur bonding environments, as discussed below.

**A — Lattice sulfide (Eu–S coordination).** The S $2p_{3/2}$ binding energy of A spans only 160.70–160.79 eV. Its fractional contribution increases with data acquisition depth in both films, while the binding-energy variation within each film does not exceed 0.06 eV. Together, these observations support its assignment to $S^{2-}$ in the Eu–S lattice. Gong et al. [167] reported S 2p binding energies of 161.4 and 162.6 eV for EuS–CdS heterostructured nanocrystals. The corresponding doublet in this work lies approximately 0.6–0.7 eV lower. The heterostructured specimen contains two metal sulfides and therefore provides a comparative reference for sulfide coordination rather than a pure EuS standard.

**B — Intermediate sulfur coordination and terminal polysulfide environments.** Doublet B lies 1.12–1.15 eV above A. Its S $2p_{3/2}$ component at 161.85–161.91 eV overlaps the S $2p_{1/2}$ component of A, while its higher-binding-energy partner at 163.03–163.09 eV helps constrain its fitted contribution. The binding-energy range is consistent with intermediate sulfur coordination and possible terminal polysulfide environments [115, 192]. The contribution of B decreases from 26.9% to 23.5% in $Eu_3S_4$ but increases from 27.3% to 31.5% in EuS. These different depth-dependent trends favor its interpretation in terms of local sulfur bonding rather than assignment to a common surface-confined chemical layer.

**C — Surface-enriched sulfur, S–S bonding and sulfur oxidation.** Doublet C spans 163.62–163.78 eV (S $2p_{3/2}$) and 164.80–164.96 eV (S $2p_{1/2}$). Its separation of 1.76–1.93 eV from B agrees with the approximately 1.8 eV separation reported for central and terminal polysulfide sulfur [192]. Elemental sulfur also exhibits characteristic binding energies within this region [115, 193]. The elemental sulfur reference gives an S $2p_{3/2}$ binding energy of 164.0 eV [115], corresponding to an S $2p_{1/2}$ binding energy of 165.18 eV when applying the 1.18 eV spin–orbit separation used here. Consequently, S–S bonding alone contributes intensity within the 164–165 eV spectral region, where oxygen-containing sulfur environments may also contribute.

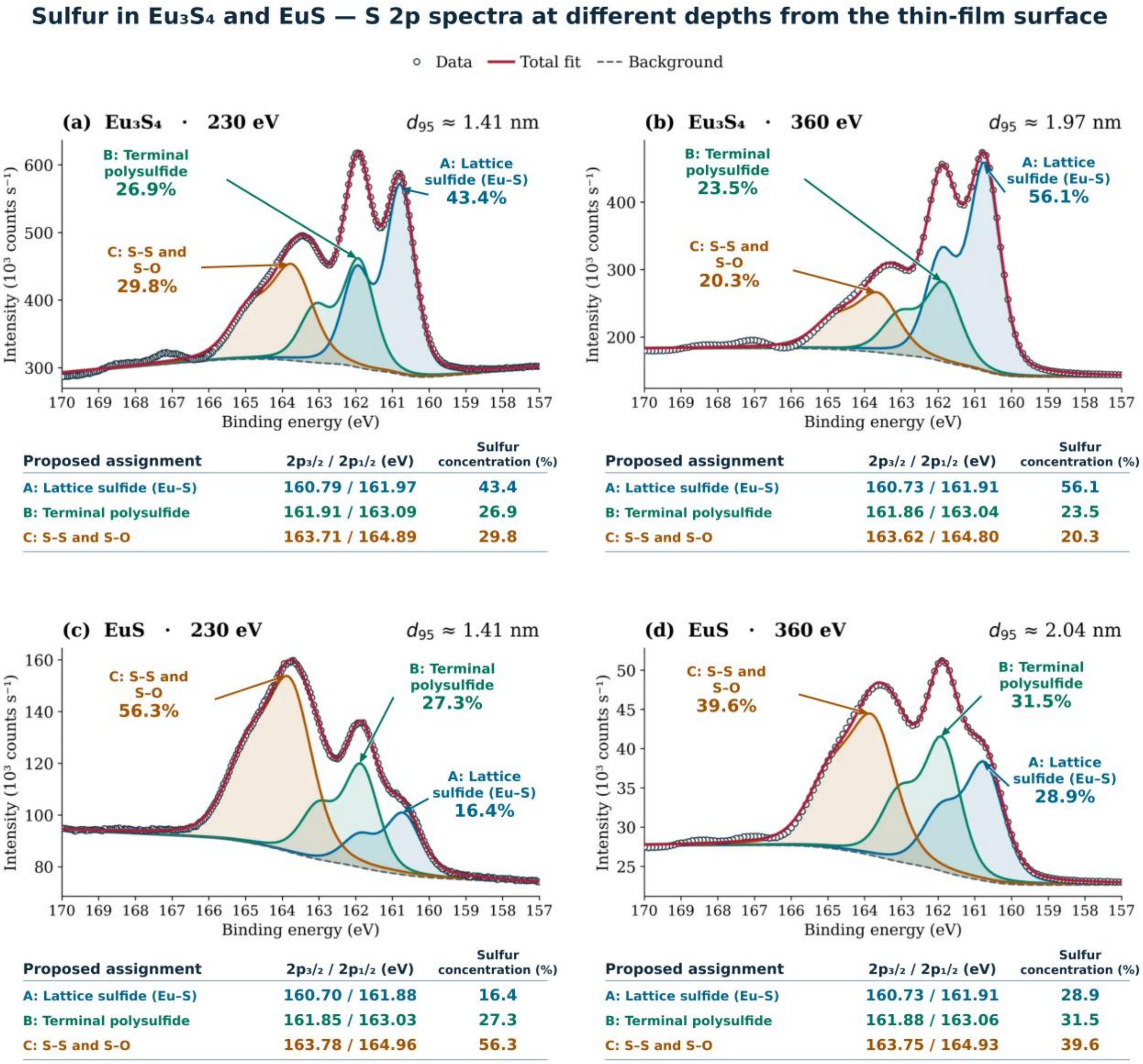

| Proposed assignment | $2p_{3/2}$ / $2p_{1/2}$ (eV) | Sulfur concentration (%) |
| --- | --- | --- |
| A: Lattice sulfide (Eu–S) | 160.79 / 161.97 | 43.4 |
| B: Terminal polysulfide | 161.91 / 163.09 | 26.9 |
| C: S–S and S–O | 163.71 / 164.89 | 29.8 |

| Proposed assignment | $2p_{3/2}$ / $2p_{1/2}$ (eV) | Sulfur concentration (%) |
| --- | --- | --- |
| A: Lattice sulfide (Eu–S) | 160.73 / 161.91 | 56.1 |
| B: Terminal polysulfide | 161.86 / 163.04 | 23.5 |
| C: S–S and S–O | 163.62 / 164.80 | 20.3 |

| Proposed assignment | $2p_{3/2}$ / $2p_{1/2}$ (eV) | Sulfur concentration (%) |
| --- | --- | --- |
| A: Lattice sulfide (Eu–S) | 160.70 / 161.88 | 16.4 |
| B: Terminal polysulfide | 161.85 / 163.03 | 27.3 |
| C: S–S and S–O | 163.78 / 164.96 | 56.3 |

| Proposed assignment | $2p_{3/2}$ / $2p_{1/2}$ (eV) | Sulfur concentration (%) |
| --- | --- | --- |
| A: Lattice sulfide (Eu–S) | 160.73 / 161.91 | 28.9 |
| B: Terminal polysulfide | 161.88 / 163.06 | 31.5 |
| C: S–S and S–O | 163.75 / 164.93 | 39.6 |

**Figure 9.** Photon-energy-dependent S 2p spectra of $Eu_3S_4$ (a, b) and EuS (c, d) acquired at photon energies of 230 and 360 eV for each film. Open circles represent experimental intensities, red lines the total fits and dashed gray lines the common background. The blue (A), green (B) and orange (C) doublets are assigned to lattice sulfide (Eu–S), terminal polysulfide and a surface-enriched band in which S–S and S–O contributions can overlap, respectively. Color-coded arrows identify the corresponding doublets. Binding energies, relative sulfur chemical-state fractions and estimated 95% data acquisition depths ($d_{95}$) are indicated in each panel. The weak feature near 167 eV is consistent with sulfite ($SO_3^{2-}$).

Romanchenko et al. [194] resolved S $2p_{3/2}$ components at 162.6 and 163.3 eV in a Pt–S reaction product, associating them with disulfide and polysulfide environments and separately identifying minor contributions from sulfite ($SO_3^{2-}$) and sulfate ($SO_4^{2-}$) (Fig. S1 of Ref. [194]). This coexistence illustrates that S–S bond formation and sulfur oxidation can occur simultaneously. Furthermore, adsorbed $SO_2$ on Pd(100) at 110 K exhibits S $2p_{3/2}$ binding energies of 164.5 and 165.3 eV for different adsorption geometries [195, 196], illustrating how local bonding can bring oxygen-containing sulfur contributions into the vicinity of the S $2p_{1/2}$ component of C. In $Eu_3S_4$ and EuS, oxygen uptake may therefore promote both S–S bond formation and the development of intermediate S–O coordination environments. The pronounced surface enrichment of C, particularly in EuS, is consistent with these processes. The additional weak feature near 167 eV falls within the characteristic binding-energy range of sulfite ($SO_3^{2-}$) [115, 194, 197, 198].

**Table 12.** Comparison of experimental $Eu_3S_4$ and EuS S $2p_{3/2}$ binding energies with literature sulfur chemical-state assignments.

| Assignment | This work (eV) | Published binding energies (eV) and assignments |
| --- | --- | --- |
| A · Eu–S | 160.70–160.79 | Low end of the sulfide band (≈160–164) [115]. EuS–CdS nanocrystals give 161.4 [167]. |
| B · Terminal S | 161.85–161.91 | Within the sulfide band, 2.09–2.15 below elemental S [115]. Terminal polysulfide S lies 2.4 below $S_8$ [192]. |
| C · S–S and S–O overlap | 163.62–163.78 | Elemental sulfur, 163.6–164.0 [193]. Adsorbed $SO_2$ on Pd(100) gives 164.5 and 165.3 for two adsorption geometries [195, 196]. |
| Sulfite ($SO_3^{2-}$) | Weak feature near 167 | Sulfite ($SO_3^{2-}$) spans ≈165.5–167.5 [115], including 166.5 [198] and 167.4 [197]. Sulfate ($SO_4^{2-}$) lies near 169 [197, 198]. |

### 3.3.5 $MoS_2$ — depth dependence of sulfur coordination

Figure 10 presents the S 2p spectra of the $MoS_2$ film on Si(100) acquired at photon energies of 230 and 360 eV, corresponding to estimated data acquisition depths of 1.41 and 1.99 nm, respectively. The 157–168 eV interval of both spectra was resolved into three pseudo-Voigt spin–orbit doublets on a Shirley background with a linear term (70% Gaussian and 30% Lorentzian). Each doublet was fitted with a common linewidth, a spin–orbit separation of 1.18 eV and an integrated S $2p_{3/2}$-to-S $2p_{1/2}$ area ratio of 2:1. The binding energies and relative sulfur chemical-state concentrations are indicated in Figure 10 and compared with literature values in Table 13. With increasing data acquisition depth, the lattice sulfide contribution (A) rises from 64.6% to 78.5%, accompanied by decreases in the low-binding-energy (B) and high-binding-energy (C) contributions from 9.6% to 3.2% and from 25.9% to 18.3%, respectively. These changes indicate that sulfur coordination is more heterogeneous near the surface, whereas lattice-like Mo–S bonding becomes increasingly dominant at greater depth.

**A — Lattice sulfide ($S^{2-}$).** The 162.30/163.48 eV and 162.27/163.45 eV doublets closely match the 162.3/163.5 eV pair of layered $MoS_2$ reported by Fominski et al. [199]. Ganta et al. [57] reported 162.0/163.2 eV for $MoS_2$. In comparing $MoS_2$ on Si with the epitaxial $MoS_2/FeS_2$ system studied by Liu et al. [200], one must also consider the possible S 2p contribution from the $FeS_2$ substrate. In the lattice, each sulfur atom coordinates to three Mo atoms. The small binding-energy variation of 0.03 eV, together with the increase in A from 64.6% to 78.5%, supports the preservation of lattice Mo–S coordination.

**B — Undercoordinated sulfide ($S^{2-}$).** The doublet appears at 161.43/162.61 eV at 230 eV and 161.23/162.41 eV at 360 eV, with negative chemical shifts of 0.87 and 1.04 eV, respectively, relative to A. D’Olimpio et al. [201] reported a comparable separation of 1.0 eV between pristine and defective $MoS_2$ at 162.5 and 161.5 eV, respectively. Okotrub et al. [202] assigned a lower-binding-energy feature at 160.5 eV to sulfur at exposed edges of vertically aligned $MoS_2$. The decrease in B from 9.6% to 3.2% is consistent with preferential near-surface enrichment of defect-associated or undercoordinated sulfur.

**C — Disulfide and polysulfide environments.** The 163.21/164.39 eV and 163.25/164.43 eV doublets are shifted by 0.91 and 0.97 eV above A. Disulfide ($S_2^{2-}$) and polysulfide ($S_n^{2-}$) coordination can reduce the formal negative charge per sulfur relative to lattice $S^{2-}$. Fominski et al. [199] reported 163.4/164.6 eV for bridging/shared disulfides and apical sulfide in Mo–S clusters, while Okotrub et al. [202] assigned the 163.4 eV feature to S–S species. Daeneke et al. [203] reported 163.7/164.9 eV for bridging/shared disulfides in sulfur-rich $MoS_x$. Hu et al. [204] assigned a closely matching 163.1/164.3 eV doublet to apical sulfide in edge-rich $MoS_2$. These comparisons support S–S environments with a possible contribution from apical $S^{2-}$. The $2p_{3/2}$ component of C overlaps the $2p_{1/2}$ component of A, whereas the higher-energy partner at 164.39–164.43 eV helps resolve its contribution. The 1.40 eV FWHM of each C component exceeds the spin–orbit splitting, yielding the broad asymmetric envelopes in Figure 10(c,d). The FWHM values of A and B are 0.72 and 1.14 eV at 230 eV and 0.87 and 0.76 eV at 360 eV, respectively.

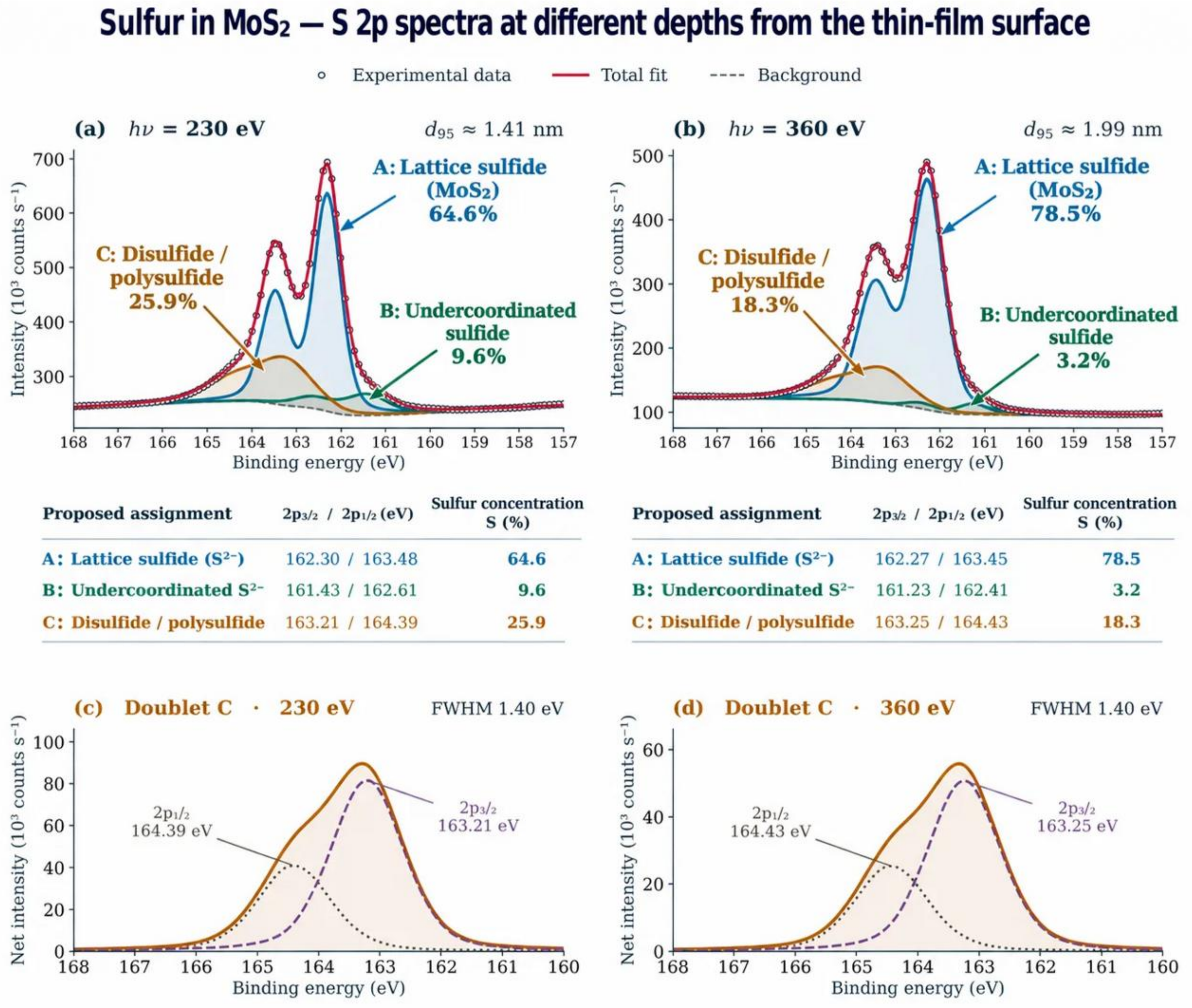

| Proposed assignment | $2p_{3/2}$ / $2p_{1/2}$ (eV) | Sulfur concentration S (%) |
| --- | --- | --- |
| A: Lattice sulfide ($S^{2-}$) | 162.30 / 163.48 | 64.6 |
| B: Undercoordinated $S^{2-}$ | 161.43 / 162.61 | 9.6 |
| C: Disulfide / polysulfide | 163.21 / 164.39 | 25.9 |

| Proposed assignment | $2p_{3/2}$ / $2p_{1/2}$ (eV) | Sulfur concentration S (%) |
| --- | --- | --- |
| A: Lattice sulfide ($S^{2-}$) | 162.27 / 163.45 | 78.5 |
| B: Undercoordinated $S^{2-}$ | 161.23 / 162.41 | 3.2 |
| C: Disulfide / polysulfide | 163.25 / 164.43 | 18.3 |

**Figure 10.** Photon-energy-dependent S 2p spectra of $MoS_2$ acquired at (a) 230 and (b) 360 eV, corresponding to estimated data acquisition depths of 1.41 and 1.99 nm, respectively. Open circles represent experimental intensities, red lines the total fits and colored curves the individual spin–orbit doublets plotted with the common background (dashed). A, B and C represent lattice sulfide ($MoS_2$), undercoordinated sulfide and disulfide/polysulfide environments, respectively. Percentages indicate the relative contributions to the total fitted S 2p intensity. Panels (c) and (d) show the background-subtracted doublet C on expanded intensity scales at 230 and 360 eV, respectively. The purple dashed and gray dotted curves represent the individual S $2p_{3/2}$ and S $2p_{1/2}$ components, respectively, and the solid orange curve represents their sum.

The combined B and C contributions decrease from about 35.5% to 21.5% with increasing acquisition depth. The Mo 3d analysis (Section 3.2.5, Figure 6 and Table 8) identifies 10.8% $Mo^{6+}$ associated with $MoO_3$ within the near-surface region. Oxygen incorporation and local sulfur rearrangement can therefore coexist with predominantly sulfide-coordinated $Mo^{4+}$. Component C lies more than 3 eV below the sulfite reference at 166.5 eV [205], supporting a distinction between S–S-related coordination and sulfite formation. The independently normalized Mo 3d and S 2p intensities describe the detected Mo and S environments, respectively. Collectively, the spectra indicate enrichment of defect-associated sulfur and S–S-related environments near the $MoS_2$ surface, with increasingly dominant lattice sulfide at greater data acquisition depth.

**Table 13.** Comparison of experimental and literature S 2p binding energies, spin–orbit separations (ΔSO) and relative fitted S 2p areas for $MoS_2$ and related molybdenum sulfides. All energies are in eV. Rounding accounts for the 100.1% total at 230 eV.

| Source and specimen | Data acquisition depth (nm) | S environment | S $2p_{3/2}$ | S $2p_{1/2}$ | ΔSO | S 2p area (%) |
| --- | --- | --- | --- | --- | --- | --- |
| **This work** | 1.41 | A: Lattice sulfide | 162.30 | 163.48 | 1.18 | 64.6 |
| **This work** | 1.41 | B: Undercoordinated $S^{2-}$ | 161.43 | 162.61 | 1.18 | 9.6 |
| **This work** | 1.41 | C: Disulfide/polysulfide | 163.21 | 164.39 | 1.18 | 25.9 |
| **This work** | 1.99 | A: Lattice sulfide | 162.27 | 163.45 | 1.18 | 78.5 |
| **This work** | 1.99 | B: Undercoordinated $S^{2-}$ | 161.23 | 162.41 | 1.18 | 3.2 |
| **This work** | 1.99 | C: Disulfide/polysulfide | 163.25 | 164.43 | 1.18 | 18.3 |
| Ganta et al. [57], $MoS_2$ | 7.3 | Lattice sulfide | 162.0 | 163.2 | 1.2 | — |
| Fominski et al. [199], $MoS_x$ | 5.6 | Layered $MoS_2$ | 162.3 | 163.5 | 1.2 | — |
| Fominski et al. [199], $MoS_x$ | 5.6 | Bridging/shared $S_2^{2-}$ or apical $S^{2-}$ | 163.4 | 164.6 | 1.2 | — |
| D’Olimpio et al. [201], $MoS_2$ | 7.3 | Pristine $MoS_2$ | 162.5 | 163.7 (calc.) | 1.2 | — |
| D’Olimpio et al. [201], $MoS_2$ | 7.3 | Defective $MoS_2$ | 161.5 | 162.7 | 1.2 | — |
| Okotrub et al. [202], $MoS_2$ | 4.4 | Lattice sulfide | 161.7–161.8 | — | — | — |
| Okotrub et al. [202], $MoS_2$ | 4.4 | Undercoordinated sulfur | 160.5 | — | — | — |
| Okotrub et al. [202], $MoS_2$ | 4.4 | Disulfide/polysulfide | 163.4 | — | — | — |
| Daeneke et al. [203], sulfur-rich $MoS_x$ | 7.3 | Terminal disulfide | 162.3 | 163.5 | 1.2 | — |
| Daeneke et al. [203], sulfur-rich $MoS_x$ | 7.3 | Bridging/shared disulfide | 163.7 | 164.9 | 1.2 | — |
| Hu et al. [204], edge-rich $MoS_2$ | 7.3 | Terminal $S_2^{2-}$ or $S^{2-}$ | 162.3 ± 0.2 | 163.5 ± 0.2 | 1.2 | — |
| Hu et al. [204], edge-rich $MoS_2$ | 7.3 | Apical sulfide | 163.1 ± 0.2 | 164.3 ± 0.2 | 1.2 | — |

## 3.4 Lattice sulfur binding energies across the five sulfides

Tables 10–13 summarize the S 2p assignments for the five films. At the smallest estimated acquisition depths (1.41–1.45 nm), the lattice S $2p_{3/2}$ binding energy increases from 160.70 eV in EuS and 160.79 eV in $Eu_3S_4$ to 161.30 eV in $HfS_2$, 162.30 eV in $MoS_2$ and 162.88 eV in $ReS_2$. The five values span 2.18 eV despite the common formal $S^{2-}$ oxidation state. The $HfS_2$ S 2p series retains the Au Fermi reference, whereas the other four series use the C 1s reference (Section 2.2). This difference matters for comparisons between films. A constant offset within a series cancels from the shift between its endpoints. The two europium sulfides differ by only 0.09 eV, whereas $HfS_2$ and $ReS_2$ differ by 1.58 eV. Local coordination, the electrostatic potential at sulfur sites and screening of the core hole can all influence the measured binding energy [3, 6–8, 15].

The lattice S $2p_{3/2}$ peak shifts by −0.06 eV in $Eu_3S_4$, +0.03 eV in EuS and −0.03 eV in $MoS_2$ over the measured intervals. The two europium sulfides reach the same binding energy of 160.73 eV at 1.97 and 2.04 nm, respectively, although the fitted lattice fractions differ (56.1% and 28.9%). In $HfS_2$ (Table 10), the corresponding energies are 161.30, 161.14, 160.71 and 160.45 eV at 1.43, 2.08, 3.23 and 3.91 nm, respectively. The peak shifts by −0.16 eV between the two shallowest measurements and by −0.85 eV across the full series. Over the same depth range, the Hf–S doublet retains 89.3–94.9% of the S 2p area. The shift thus occurs while sulfide-like sulfur remains the dominant environment.

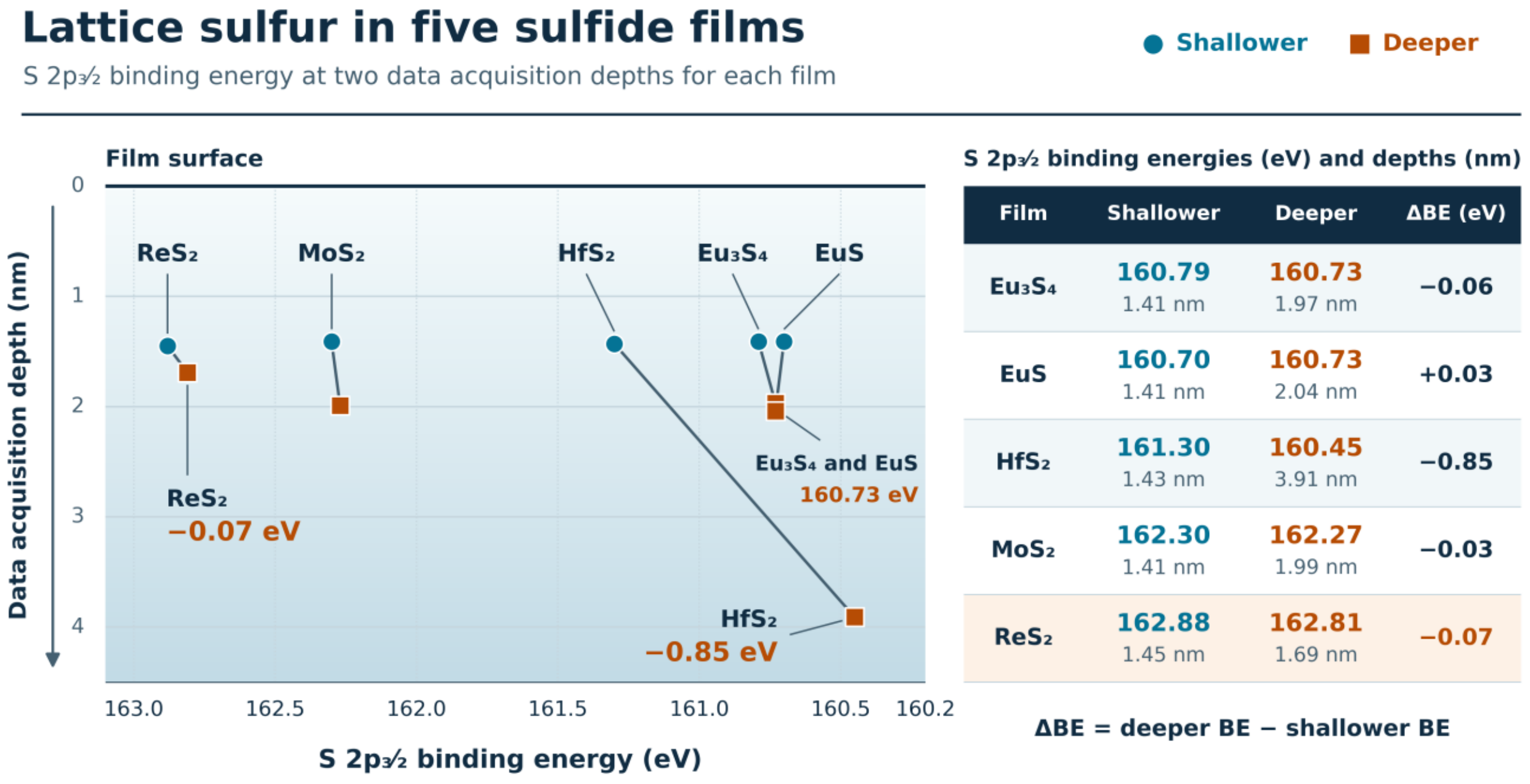

S $2p_{3/2}$ binding energies (eV) and depths (nm)

| Film | Shallower | Deeper | ΔBE (eV) |
| --- | --- | --- | --- |
| $Eu_3S_4$ | 160.79<br>1.41 nm | 160.73<br>1.97 nm | −0.06 |
| EuS | 160.70<br>1.41 nm | 160.73<br>2.04 nm | +0.03 |
| $HfS_2$ | 161.30<br>1.43 nm | 160.45<br>3.91 nm | −0.85 |
| $MoS_2$ | 162.30<br>1.41 nm | 162.27<br>1.99 nm | −0.03 |
| $ReS_2$ | 162.88<br>1.45 nm | 162.81<br>1.69 nm | −0.07 |

ΔBE = deeper BE − shallower BE

**Figure 11.** Comparison of lattice sulfide S $2p_{3/2}$ binding energies in $Eu_3S_4$, EuS, $HfS_2$, $MoS_2$ and $ReS_2$ at two selected data acquisition depths from the thin-film surface. Blue circles and orange squares represent shallower and deeper measurements, respectively. Progressively darker shading illustrates increasing data acquisition depth. Connecting lines guide the eye between measurements of the same film. The $HfS_2$ pair spans 230–700 eV. For $ReS_2$ the pair spans 260–320 eV. For the other films the pair spans 230–360 eV. ΔBE denotes the binding energy at the greater data acquisition depth minus that at the shallower depth.

The $MoS_2$ binding energies of 162.30 and 162.27 eV agree closely with the 162.4 eV reported for pristine $MoS_2$ powder by Wilson et al. [206], who observed a decrease to approximately 161.9 eV following electrochemical exfoliation. These differences highlight the influence of specimen preparation, local electronic structure and energy referencing on sulfur binding energies [7, 17].

For $ReS_2$, the lattice peak in Figure 11 shifts by −0.07 eV as the acquisition depth increases from 1.45 to 1.69 nm. Extending the comparison to 3.46 nm reveals a larger shift (Section 3.3.2, Figure 8). Between 1.45 and 3.46 nm, the lattice and vacancy-associated S $2p_{3/2}$ components decrease by 0.74 and 0.80 eV, respectively, while their separation changes by only 0.06 eV.

Comparable separations of 0.60–0.65 eV have been reported for $ReS_2$ [189, 207], although its four inequivalent sulfur sites complicate vacancy identification from binding energies alone [190]. The nearly parallel shifts suggest a common electrostatic or screening contribution. Donarelli et al. [208] similarly associated concerted core-level shifts in exfoliated $MoS_2$ with band bending following sulfur desorption. Differential charging and fitting constraints warrant consideration, although the measured S 2p intensity maximum shifts independently of the area constraint. At 3.46 nm depth measurement, the $ReS_2$ lattice binding energy (162.14 eV) falls 0.13 eV below that of $MoS_2$ at 1.99 nm, reversing their shallow-measurement ordering. Addou et al. [209] reported work functions of 4.4–5.3 eV for natural $MoS_2$ surfaces with varying stoichiometry and defect densities. The $HfS_2$ and $ReS_2$ series show why the sampling interval matters. The spectra integrate emission over overlapping depths. Neither shift uniquely identifies the local electrostatic potential or the contribution of chemical bonding at a particular depth.

## 3.5 Oxygen coordination at the surfaces of the five sulfide films ($HfS_2$ and $ReS_2$. In $Eu_3S_4$, EuS and MoS)

Metal-bound oxygen dominates the O 1s spectra of $HfS_2$ and $ReS_2$. In $Eu_3S_4$, EuS and $MoS_2$, the largest contribution comes from the band containing surface hydroxyls (Figure 12). All five films were exposed to air before analysis and examined without ion sputtering. The O 1s spectra therefore include contributions from oxygen incorporated into the near-surface region and from hydroxyl groups, water and other species adsorbed on the film surfaces. We acquired the O 1s spectra at photon energies of 700 eV for $HfS_2$ and $ReS_2$ and 610 eV for $Eu_3S_4$, EuS and $MoS_2$. The estimated 95% data acquisition depths ($d_{95}$) were 1.9 nm for $HfS_2$, 1.7 nm for $ReS_2$, 1.5 nm for $Eu_3S_4$, 1.6 nm for EuS and 1.4 nm for $MoS_2$ [67, 211]. We fitted each O 1s spectrum with three pseudo-Voigt singlets [58, 77], labeled A, B and C in order of increasing binding energy. For $HfS_2$, $ReS_2$, $Eu_3S_4$ and EuS, we used a Shirley background with a linear term. For $MoS_2$, we used a linear background. Component A represents oxygen in metal oxide environments and, for $HfS_2$, also includes mixed O–Hf–S coordination sites. Component B contains contributions from surface hydroxyls and, depending on the film, chemisorbed oxygen and overlapping S–O or C–O species. Component C includes higher-binding-energy hydroxyls, adsorbed water and other surface adsorbates. Hydroxyls and adsorbed species can overlap in O 1s [59, 60, 210]. We therefore interpreted each component alongside the metal and S 2p spectra acquired at comparable depths and the published binding energies and chemical assignments compiled in Table 14. Figure 12f compares the relative contributions of components A–C, normalized to the total fitted O 1s area of each film.

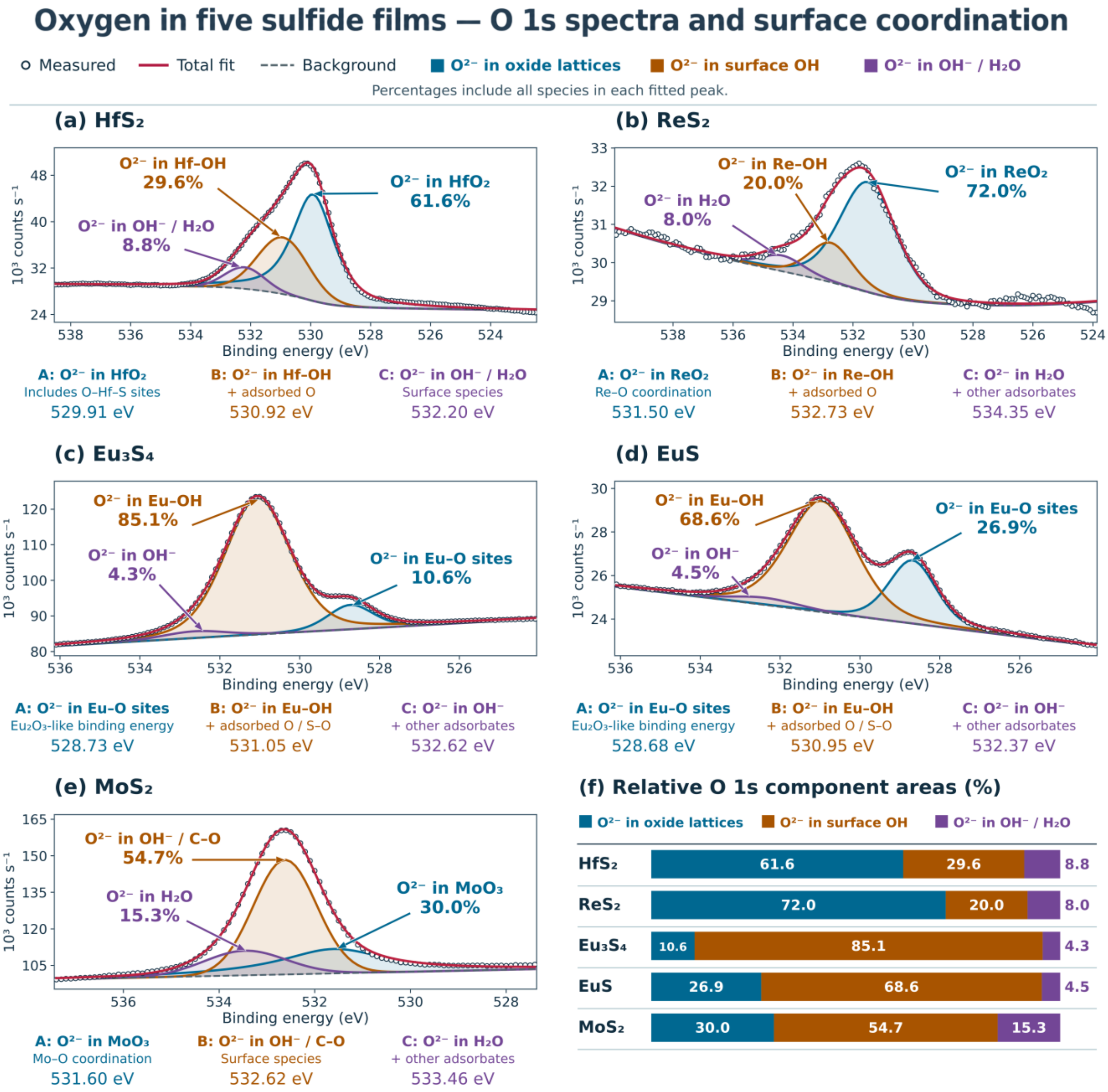

**Figure 12.** O 1s spectra of (a) $HfS_2$ and (b) $ReS_2$ acquired at 700 eV and (c) $Eu_3S_4$, (d) EuS and (e) $MoS_2$ acquired at 610 eV. The analyzer pass energy was 30 eV. Binding energies are referenced to C 1s at 284.80 eV. Open circles show the measured intensities, red curves the total fits and dashed lines the backgrounds. Each colored curve includes the fitted background. Arrows identify oxide and mixed metal–oxygen sites (A, blue), hydroxyls and overlapping surface species (B, orange), and higher-binding-energy hydroxyls or adsorbates (C, purple). Panel (f) compares the areas of A–C as percentages of the fitted O 1s signal for each surface.

A comparison of the five sulfide surfaces in Table 14 reveals a systematic difference in the binding-energy separation between components A and B. The corresponding separations are 2.32 and 2.27 eV for $Eu_3S_4$ and EuS, respectively, compared with 1.01, 1.23 and 1.02 eV for $HfS_2$, $ReS_2$ and $MoS_2$. The larger separation in the europium sulfides originates primarily from the lower binding energies of oxygen associated with Eu–O coordination. The positions of component B in $HfS_2$, $Eu_3S_4$ and EuS span only 0.13 eV, whereas the Eu–O components lie 1.18–1.23 eV below the corresponding Hf–O component. Similar separations of 2.2 and 2.4 eV have been reported for Fe-doped $Eu_2O_3$ and $Eu_2O_3$ grown by atomic layer deposition, respectively [218, 219], while separations of 1.1 and 1.4 eV have been reported for $HfO_2$ surfaces [213, 214]. The related oxide and molybdate systems included in the lower panel of Table 14 provide further insight into the distribution of oxygen binding energies across different coordination environments [11, 12, 85, 89]. In particular, nanocrystalline $SrMoO_4$ and supported $SrMoO_4/MgO$ exhibit interstitial oxygen contributions at 531.15 and 531.25 eV and adsorbed oxygen contributions at 532.85 and 532.56 eV, respectively [11, 85]. Following $SO_2$ exposure, the latter system exhibits a sulfate-associated oxygen contribution at 532.75 eV [85]. These comparisons illustrate the influence of the coordinating metal and the chemical environment of oxygen on the O 1s binding energy and demonstrate the importance of complementary metal and sulfur core-level measurements in distinguishing oxide formation, surface hydroxylation, oxygen adsorption and sulfur oxidation.

**Table 14.** Surface oxygen species on the five sulfides and comparison with published O 1s spectra. Components A–C follow Figure 12. The right column gives published values on the authors’ energy scales. The lower panel gives published O 1s values for related oxides and molybdates. The percentages for each film are normalized to its fitted O 1s area. Values in parentheses in the lower panel are from the cited sources.

| Sulfide surface | Surface oxygen species and coordination | O 1s BE (eV) | Percentages of each Oxygen Ion Containing Species (%) | Published O 1s binding energies (eV) and assignments |
| --- | --- | --- | --- | --- |
| **$HfS_2$** | **A:** Hf–O in $HfO_2$ and mixed O–Hf–S sites | 529.91 | 61.6 | $HfO_2$ lattice O, 530.0 [212]. Hf–O / Hf–OH, 530.0 / 531.1 [213] and 530.3 / 531.7 [214]. Lattice O and $OH/H_2O$ on $HfO_2$, 530.1 and 532.0 [215]. |
| | **B:** Hf–OH and chemisorbed O | 530.92 | 29.6 | |
| | **C:** Surface OH and $H_2O$ | 532.20 | 8.8 | |
| **$ReS_2$** | **A:** Re–O in $ReO_2$ | 531.50 | 72.0 | Re(IV) oxide, 530.6 [147]. Annealed $ReO_x$, 529.8 (oxide) and 531.1, 532.8 (surface contaminants) [216]. Adsorbed O on UV-treated $ReS_2$, 530.9 [217]. |
| | **B:** Re–OH and chemisorbed O | 532.73 | 20.0 | |
| | **C:** $H_2O$ and other adsorbates | 534.35 | 8.0 | |
| **$Eu_3S_4$** | **A:** Eu–O in oxide sites | 528.73 | 10.6 | Fe-doped $Eu_2O_3$, 528.9 (Eu–O) and 531.1 (surface OH) [218]. $Eu_2O_3$ grown by atomic layer deposition, 529.3 (lattice O) and 531.7 (OH and defective oxide) [219]. |
| | **B:** Eu–OH, chemisorbed O and possible S–O | 531.05 | 85.1 | |
| | **C:** Surface OH and adsorbates | 532.62 | 4.3 | |
| **EuS** | **A:** Eu–O in oxide sites | 528.68 | 26.9 | $Eu_2O_3$@C, 528.7 (Eu–O) [220]. Eu-doped ceria, 532.7–533.1 (surface OH) [221]. |
| | **B:** Eu–OH, chemisorbed O and possible S–O | 530.95 | 68.6 | |
| | **C:** Surface OH and adsorbates | 532.37 | 4.5 | |
| **$MoS_2$** | **A:** Mo–O in $MoO_3$ | 531.60 | 30.0 | $MoO_3$, 530.90–531.60 [118, 222–228] and 530.3 [229]. $MoS_2$ coatings, 530.8 (lattice) and 532.0 (adsorbed O) [230]. Oxide / OH / $H_2O$ on air-exposed $1T'$-$MoS_2/C$, 530.5 / 531.7 / 533.2 [231], and on $MoS_2$ nanoflakes, 530.7 / 531.8 / 533.4 [232]. |
| | **B:** Surface OH and C–O species | 532.62 | 54.7 | |
| | **C:** $H_2O$ and other adsorbates | 533.46 | 15.3 | |

| Related oxide and molybdate surfaces | Reported O 1s binding energies (eV) and assignments |
| --- | --- |
| Y-doped gadolinium zirconate [89] | 529.5 (single oxide peak) |
| $SrMoO_4$ nanoflowers [12] | 529.82 (lattice O), 531.24 (interstitial or adsorbed O, about 20%) |
| Nanocrystalline $SrMoO_4$ [11] | 530.34 (lattice O, 50%), 531.15 (interstitial O, 37%) and 532.85 (adsorbed O, 13%) |
| As-prepared $SrMoO_4/MgO$ [85] | 530.11 (lattice O, 57%), 531.25 (interstitial O, 24%) and 532.56 (adsorbed O, 19%) |
| $SrMoO_4/MgO$ after $SO_2$ exposure [85] | 530.44 (lattice O, 57%), 531.1 (interstitial O, 7%) and 532.75 (S–O in sulfate, 36%) |

### 3.5.1 Metal-bound oxygen in $HfS_2$ and $ReS_2$

The Hf–O peak at 529.91 eV accounts for 61.6% of O 1s on $HfS_2$ (Figure 12a). Its position agrees with lattice oxygen in $HfO_2$ [212]. The 530.92 and 532.20 eV components agree with the Hf–OH and $OH/H_2O$ bands reported for $HfO_2$ [213–215]. Oxygen-coordinated Hf accounts for 93.8% of Hf 4f at 1.5–2 nm. Sulfide-like sulfur accounts for 90.3% and 89.3% of S 2p at 1.43 and 2.08 nm, respectively (Figures 2b and 7a,b). Together these results support Hf–O bonding in oxide and mixed Hf–O–S environments [28, 30, 129, 130]. At mixed sites, O and S each bond to Hf, so sulfur can retain its sulfide character. On $ReS_2$, O 1s, Re 4f and S 2p probe nearly the same depth (1.7, 1.69 and 1.69 nm, respectively). The dominant O 1s peak at 531.50 eV (72.0%) lies above the 530.6 eV reported for Re(IV) oxide [147] and close to the 531.1 eV attributed to surface contaminants on $ReO_x$ [216]. The assignment to Re–O in $ReO_2$ rests primarily on the $ReO_2$ doublet, which accounts for 93.0% of Re 4f at this depth (Figures 3 and 12b). Oxygen can bind to undercoordinated Re at sulfur vacancies while adjacent sulfur retains its Re–S bonds [53, 140]. In UV-treated $ReS_2$, Huang et al. [217] observed adsorbed oxygen at 530.9 eV and an S–O peak at 166.4 eV. In Figure 8, both doublets retain Re–S character. The highest fitted S $2p_{3/2}$ energy is 163.50 eV. The fractions assigned to oxygen-coordinated metal sites fall to 10.0% of Hf 4f at 4–6 nm and 29.0% of Re 4f at 3.42 nm, consistent with preferential oxidation near both surfaces. The Re–O share of O 1s exceeds the Hf–O share by 10.4 percentage points (Figure 12f).

### 3.5.2 Oxygen in $Eu_3S_4$, EuS and $MoS_2$

#### Eu–O bonding and surface sulfite

The Eu–O peaks at 528.73 eV in $Eu_3S_4$ and 528.68 eV in EuS differ by only 0.05 eV. They agree with the 528.9 eV reported by Kumar et al. [218] for Fe-doped $Eu_2O_3$ and the 528.7 eV reported by Dong et al. [220] for $Eu_2O_3$@C. The Eu–O share rises from 10.6% in $Eu_3S_4$ to 26.9% in EuS, a difference of 16.3 percentage points (Figure 12c,d). $Eu^{3+}$ accounts for 90.27% and 88.62% of the respective Eu 4d signals. $Eu_3S_4$ contains $Eu^{3+}$ intrinsically. In stoichiometric EuS, Eu is divalent, so the strong $Eu^{3+}$ signal and the larger Eu–O fraction support near-surface oxidation (Sections 3.2.3 and 3.2.4). The dominant O 1s bands at 531.05 eV in $Eu_3S_4$ (85.1%) and 530.95 eV in EuS (68.6%) are consistent with contributions from Eu–OH and chemisorbed oxygen [59, 60, 210, 218]. The weak S 2p feature near 167 eV in both sulfides (Figure 9) is consistent with sulfite ($SO_3^{2-}$) [233], whose O 1s contribution can overlap Eu–OH. The S 2p position distinguishes this feature from the sulfate signal at 169.0 eV on $SO_2$-exposed $SrMoO_4/MgO$ [85], where sulfate oxygen contributes at 532.75 eV (Table 14).

#### Mo–O bonding and adsorbates on $MoS_2$

For $MoS_2$, surface hydroxyls and C–O species account for 54.7% of O 1s at 532.62 eV. Adsorbed water and other adsorbates contribute 15.3% at 533.46 eV (Figure 12e). The dominant band lies 0.62 eV above the adsorbed oxygen peak reported by Bondarev et al. [230]. The peak assigned in part to water agrees with the 533.2 and 533.4 eV reported for air-exposed $1T'$-$MoS_2/C$ and $MoS_2$ nanoflakes, respectively [231, 232]. Head et al. [229] found that hydroxyls and defects promote water adsorption on $MoO_3$.

Nine $MoO_3$ entries in the NIST-XPS Database span 530.90–531.60 eV [113, 118, 222–228]. Mo–O peak measured at 531.60 eV coincides with the value reported by Patterson et al. [222]. Gajardo et al. [223], Nefedov et al. [224] and Grünert et al. [225] reported 531.30, 530.90 and 531.00 eV, respectively. Three preparations by Smith and Ozkan [226] gave 531.07, 531.10 and 531.23 eV. Bianchi et al. [227] and Zou [228] reported 531.10 and 531.20 eV, respectively. The median of 531.10 eV coincides with a $MoO_2$ reference [118, 222]. The Mo 3d spectrum distinguishes the oxidation states. The $Mo^{6+}$ doublet at 232.91 and 236.05 eV accounts for 10.8% of the fitted Mo 3d signal, with 89.2% assigned to $Mo^{4+}$ in $MoS_2$ (Figure 6). Lattice sulfide accounts for 64.6% of S 2p at 1.41 nm and 78.5% at 1.99 nm (Figure 10), showing that Mo–S bonding predominates even at the oxidized surface.

## 3.6 Valence-band positions, work functions and ionization energies

The work function and ionization energy have the same final state, an electron in vacuum, but different starting energies [94]. The work function $\Phi$ is measured from the Fermi level. The ionization energy IE is measured from the valence-band maximum. The Fermi edge of a clean metal defines zero binding energy, even when the semiconductor spectrum has no resolved Fermi edge. Extrapolating each leading edge to its baseline gives the valence-band maximum (VBM) offset, $E_{\mathrm{F}} - E_{\mathrm{VBM}}$. The photon energy minus the bias-corrected Fermi-to-cutoff width gives the work function, $\Phi = E_{\mathrm{vac}} - E_{\mathrm{F}}$. The ionization energy is $\mathrm{IE} = \Phi + (E_{\mathrm{F}} - E_{\mathrm{VBM}})$ [94]. For a metal oxide or sulfide film, the difference between its work function and that of a prospective contact gives their Fermi-level separation before contact on a common vacuum scale. The ionization energy places the occupied valence edge on that same scale. Adsorption can shift the local vacuum level through a surface dipole, while band bending changes the position of the valence edge relative to the Fermi level. Measuring both quantities helps distinguish these effects when comparing oxygen-exposed surfaces and assessing possible barriers to charge transfer [80, 82, 92, 94, 95].

### 3.6.1 $HfS_2$ — S 3p–Hf 5d bonding and the valence-band edge

Figure 13 compares the area-normalized $HfS_2$ spectra at 50, 150 and 250 eV and shows how the leading-edge fits locate the valence-band maximum. The $HfS_2$ spectrum shows a broad S 3p maximum at 5.5–6.0 eV and deeper bonding states at 7–8 eV (Figure 13a) [6]. Hf 5d states mix with S 3p states in the occupied band [234]. The 2–4 eV band gains relative intensity at 250 eV as orbital cross sections, matrix elements and data acquisition depth change [68, 73, 235]. The extrapolated onsets are 1.28, 1.45 and 1.36 eV below the Fermi level at 50, 150 and 250 eV, respectively. Their mean is 1.36 eV. Using the bias convention in Section 2.4 gives $\Phi = 3.87 \pm 0.03$ eV and $\mathrm{IE} = 5.23 \pm 0.06$ eV.

Ludwig et al. [95] measured $\Phi = 5.21 \pm 0.10$ eV by ultraviolet photoemission on vacuum-cleaved $HfS_2$, 1.34 eV above the value measured for the film. Azobenzene adsorption lowered $\Phi$ by 0.25 eV. In our film, oxygen-coordinated Hf accounts for 93.8% of the surface-sensitive Hf 4f signal. The two most surface-sensitive S 2p spectra retain predominantly sulfide-like character (90.3% and 89.3%, respectively, at 230 and 360 eV). The O 1s peak at 529.91 eV supports Hf–O bonding. Oxygen incorporation at Hf sites can alter the surface dipole while preserving much of the S 3p band [129]. Adding half the calculated gaps to the vacuum-to-midgap separations of Chae et al. [27] gives IE values of 6.44, 5.70 and 4.78 eV for monolayer, AA-stacked and AB-stacked $HfS_2$, respectively. Guo and Robertson [236] obtained 7.03 eV for a monolayer and 6.70 eV for bulk $HfS_2$ using screened exchange.

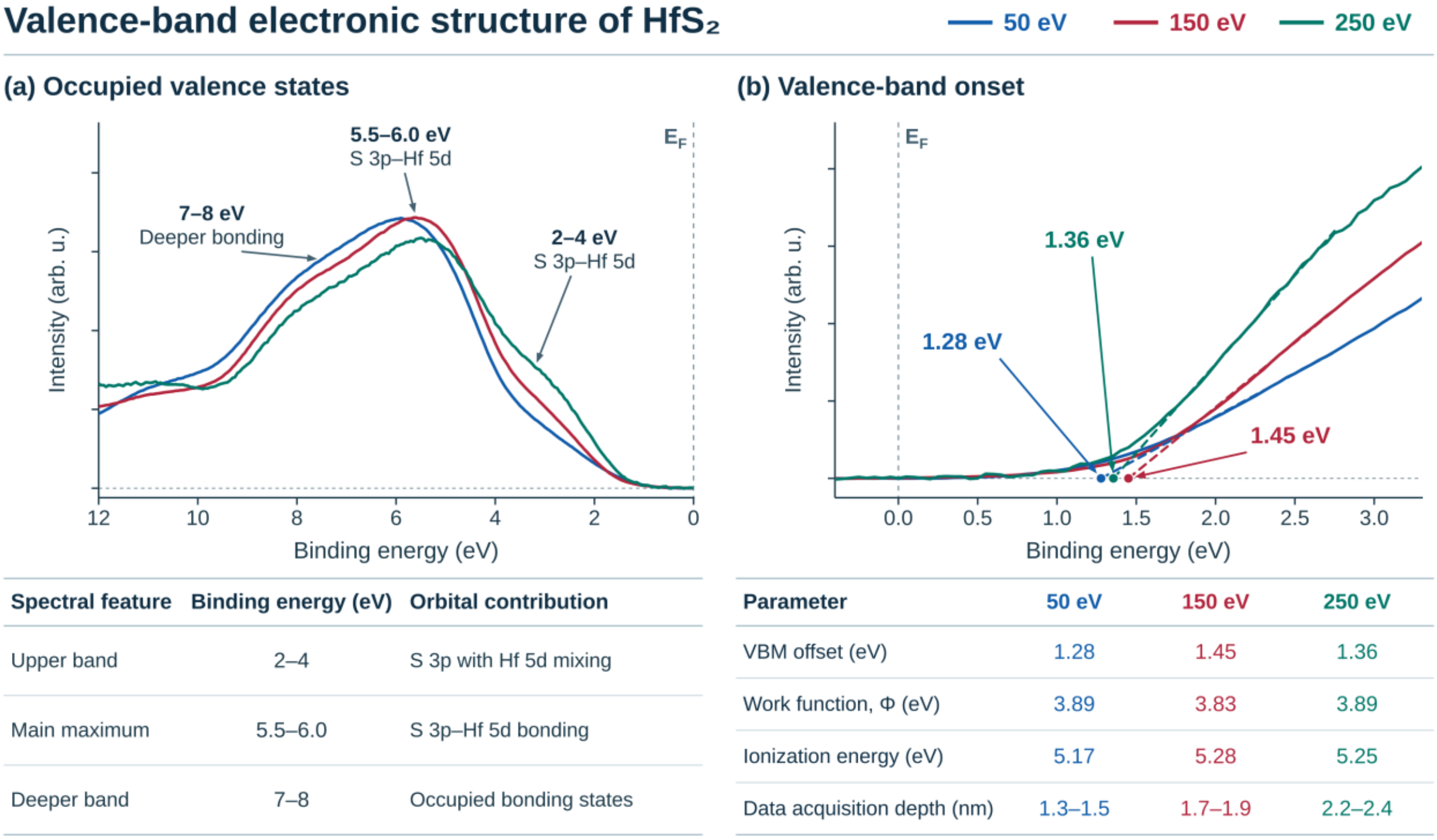

| Spectral feature | Binding energy (eV) | Orbital contribution |
| --- | --- | --- |
| Upper band | 2–4 | S 3p with Hf 5d mixing |
| Main maximum | 5.5–6.0 | S 3p–Hf 5d bonding |
| Deeper band | 7–8 | Occupied bonding states |

| Parameter | 50 eV | 150 eV | 250 eV |
| --- | --- | --- | --- |
| VBM offset (eV) | 1.28 | 1.45 | 1.36 |
| Work function, $\Phi$ (eV) | 3.89 | 3.83 | 3.89 |
| Ionization energy (eV) | 5.17 | 5.28 | 5.25 |
| Data acquisition depth (nm) | 1.3–1.5 | 1.7–1.9 | 2.2–2.4 |

**Figure 13.** Valence-band spectra of $HfS_2$ at 50, 150 and 250 eV. (a) Area-normalized spectra and principal orbital contributions. (b) Dashed lines extrapolate the 1.75–2.75 eV region of each spectrum to the baseline. The intercepts give the VBM offsets relative to $E_F$. The data acquisition depths are estimates for normal emission.

### 3.6.2 $ReS_2$ — Re 5d–S 3p hybridization and the valence-band edge

Figure 14 compares the $ReS_2$ spectra at 150 and 250 eV after scaling both to the 5.8–5.9 eV maximum and shows the corresponding valence onsets. $ReS_2$ shows a maximum at 2.8–2.9 eV and a shoulder at 3.9–4.0 eV from hybridized Re 5d–S 3p states [8, 41]. Both features gain intensity at 250 eV relative to the 5.8–5.9 eV bonding maximum (Figure 14a). The deeper feature at 14.3 eV is consistent with the calculated S 3s band [237]. The VBM offsets are 0.94 and 0.88 eV. The secondary-electron cutoffs at 13.58 and 13.61 eV yield $\Phi$ values of 4.23 and 4.26 eV, respectively. Park et al. [83] measured $\Phi \approx 4.80$ eV by Kelvin probe force microscopy (KPFM) on exfoliated $ReS_2$. Shim et al. [238] obtained ≈5.1 eV on the $ReS_2$ region of a black phosphorus/$ReS_2$ heterostructure by KPFM calibrated against graphite. The two KPFM values exceed the film mean by about 0.55 and 0.85 eV, respectively. Zibouche et al. [239] calculated a vacuum-to-VBM separation of 5.90 eV for monolayer $ReS_2$. This corresponds to IE in our notation, 0.74 eV above the film value. At data acquisition depths of 1.41–1.69 nm, the $ReO_2$ component accounts for 92.5–93.0% of Re 4f. The O 1s feature at 531.50 eV supports Re–O coordination, while the detected sulfur retains Re–S bonding. The lattice and vacancy-associated S 2p components shift by −0.74 and −0.80 eV, respectively, from 1.45 to 3.46 nm (Section 3.3.2). Charge redistribution at sulfur-deficient sites can change the local band alignment [43, 44]. A surface dipole can also shift $E_{vac}$, so the work-function difference alone cannot establish the magnitude of band bending.

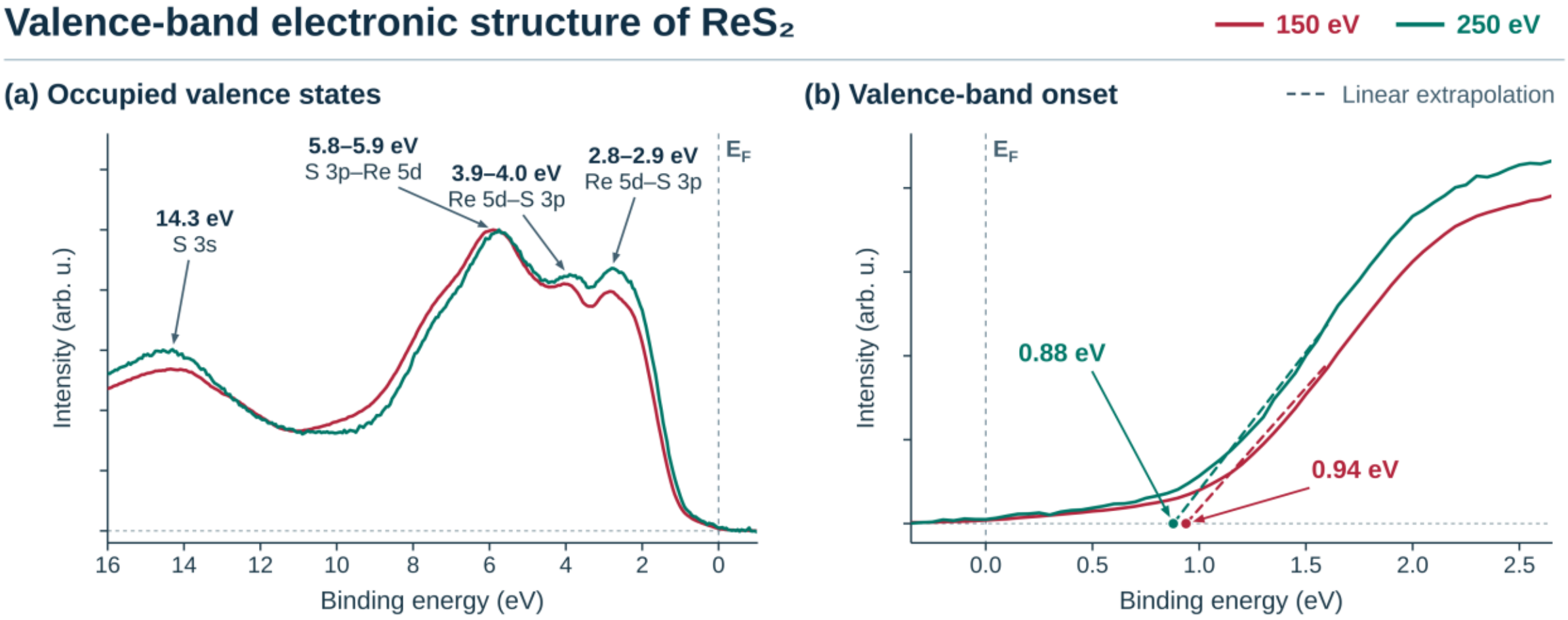

| Spectral feature | Binding energy (eV) | Orbital contribution |
| --- | --- | --- |
| Upper band | 2.8–2.9 | Re 5d–S 3p states |
| Shoulder | 3.9–4.0 | Re 5d–S 3p mixing |
| Main maximum | 5.8–5.9 | S 3p bonding with Re 5d |
| Deeper band | 14.3 | S 3s states |

| Parameter | 150 eV | 250 eV |
| --- | --- | --- |
| VBM offset (eV) | 0.94 | 0.88 |
| Work function, $\Phi$ (eV) | 4.23 | 4.26 |
| Ionization energy (eV) | 5.17 | 5.14 |
| Data acquisition depth (nm) | ≈1.6 | ≈2.1 |

**Figure 14.** Valence-band spectra of $ReS_2$ at 150 and 250 eV. (a) Spectra scaled to the 5.8–5.9 eV maximum. (b) Linear extrapolations of the leading edges to the common baseline. At the 5.8–5.9 eV peak, the estimated data acquisition depths for normal emission are 1.6 and 2.1 nm, respectively.

### 3.6.3 $Eu_3S_4$, EuS and $MoS_2$ — near-edge states and valence-band structure

#### 3.6.3.1 $Eu_3S_4$ — mixed valence and Eu 4f intensity

Figure 15 tracks the $Eu_3S_4$ valence band at 50, 100 and 200 eV and shows the extrapolation of each leading edge to its baseline. In $Eu_3S_4$, the localized $Eu^{2+}$ 4f feature is most clearly resolved at 200 eV, where it peaks at 1.05 eV (Figure 15a). Predominantly S 3p states involved in Eu–S bonding extend from 2 to 6 eV. The broad maximum near 8 eV gains relative intensity with increasing photon energy and includes $Eu^{3+}$ 4f multiplets that overlap the sulfur-derived band [20, 21, 240]. The extrapolated offsets of 0.22, 0.23 and 0.21 eV give a mean of $0.22 \pm 0.01$ eV. The energy dependence of the Eu 4f and S 3p photoionization cross sections contributes to this intensity change [73, 241]. The first rises at 13.07, 13.08 and 13.04 eV give apparent work functions of 3.62, 3.63 and 3.59 eV. Pairing each cutoff with the valence onset at the same photon energy yields mean values of $\Phi = 3.61 \pm 0.02$ eV and IE = $3.83 \pm 0.03$ eV. The quoted spreads exclude the uncertainty in selecting the threshold, since the 100 and 200 eV spectra also show later rises [242]. $Eu_3S_4$ contains $Eu^{2+}$ and $Eu^{3+}$ in a nominal ratio of 1:2 [5, 20]. Resonant photoemission from $Eu_2O_3$ reveals mixing of Eu 4f and O 2p states [243]. The Eu–O component at 528.73 eV in O 1s indicates that oxygen-coordinated Eu can also contribute to the broad 8 eV band. The localized $Eu^{2+}$ feature near the valence edge therefore provides a clearer comparison with EuS (Figure 16).

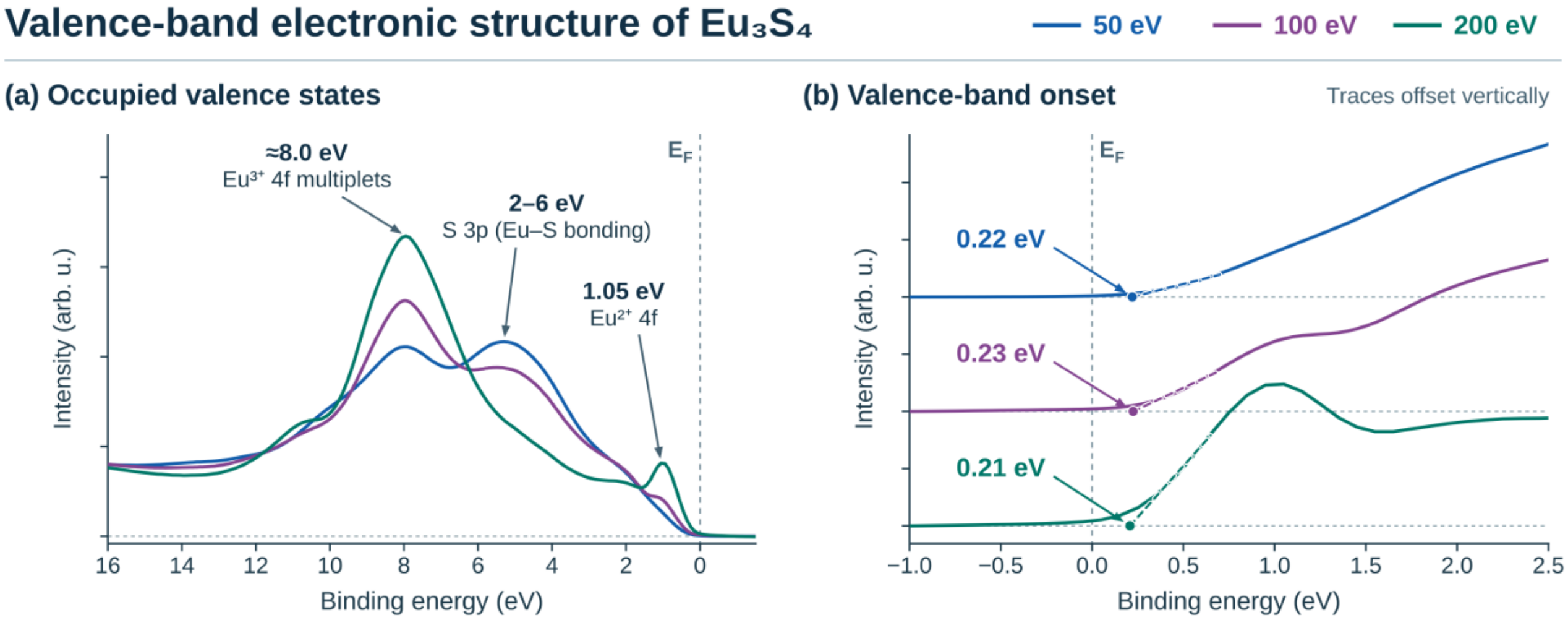

| Spectral feature | Binding energy (eV) | Orbital contribution |
| --- | --- | --- |
| Near edge ($h\nu$ = 200 eV) | 1.05 | Localized $Eu^{2+}$ 4f states |
| Upper band | 2–6 | Mainly S 3p in Eu–S bonds |
| Broad peak | ≈8.0 | $Eu^{3+}$ 4f multiplets<br>S 3p may overlap |
| Deeper region | 10–16 | Deeper states and inelastic background |

| Parameter | 50 eV | 100 eV | 200 eV |
| --- | --- | --- | --- |
| VBM offset (eV) | 0.22 | 0.23 | 0.21 |
| Work function, $\Phi$ (eV) | 3.62 | 3.63 | 3.59 |
| Ionization energy (eV) | 3.84 | 3.85 | 3.79 |
| Data acquisition depth (nm) | ≈1.4 | ≈1.5 | ≈2.0 |

**Figure 15.** Valence-band spectra of $Eu_3S_4$ at 50, 100 and 200 eV. (a) Spectra normalized to the integrated intensity from 0 to 16 eV. (b) Each dashed line extrapolates the 0.3–0.7 eV interval to its own baseline. The work functions and ionization energies use the first rise of the corresponding secondary-electron spectrum.

#### 3.6.3.2 EuS — $Eu^{2+}$ states and the surface work function

Figure 16 compares the $Eu^{2+}$ 4f and Eu–S bonding features of EuS at 150 and 250 eV and shows the fitted valence onsets. In EuS, the $Eu^{2+}$ 4f maximum at 1.5–1.6 eV lies about 0.5 eV farther below $E_F$ than in $Eu_3S_4$. The 3–6 eV shoulder arises mainly from S 3p states involved in Eu–S bonding [3, 244]. The 4f maximum becomes more prominent at 250 eV, while the broad 7.9–8.2 eV band is stronger at 150 eV (Figure 16a). Resonant 4d–4f excitation near the Eu 4d absorption threshold can also modify the relative 4f intensity [241, 245]. The VBM lies 0.58 and 0.54 eV below $E_F$, giving a mean offset of $0.56 \pm 0.03$ eV. The 150 eV cutoff at 12.99 eV yields $\Phi = 3.54$ eV. Combining the same $\Phi$ with each onset gives IE values of 4.12 and 4.08 eV, with a mean of 4.10 eV. The difference in ionization energy thus arises mainly from the position of the occupied edge, which has predominantly $Eu^{2+}$ 4f character in both sulfides [3, 241]. Eckstein et al. [246] obtained $\Phi = 3.1 \pm 0.3$ eV by field emission from annealed EuS-coated tungsten tips. The work functions of our EuS and $Eu_3S_4$ films exceed this value by about 0.4 and 0.5 eV, respectively. The different substrates and surface treatments limit a direct comparison. Müller et al. [247] used $\Phi = 3.3 \pm 0.3$ eV and an approximately 4 eV threshold for removal of a 4f electron in their EuS/W model. This threshold is close to the measured IE of 4.10 eV. Osterhoudt et al. [248] also used $\Phi = 3.3$ eV in their analysis of EuS/$Bi_2Se_3$ interfaces. In formally divalent EuS, the $Eu^{3+}$ contribution to Eu 4d supports surface oxidation [9, 249, 250]. Eu–O accounts for 26.9% of O 1s in EuS and 10.6% in $Eu_3S_4$ (Section 3.5). These fractions describe the distribution of detected oxygen. The persistence of the 4f peak and Eu–S shoulder shows that sulfide states remain prominent at both data acquisition depths.

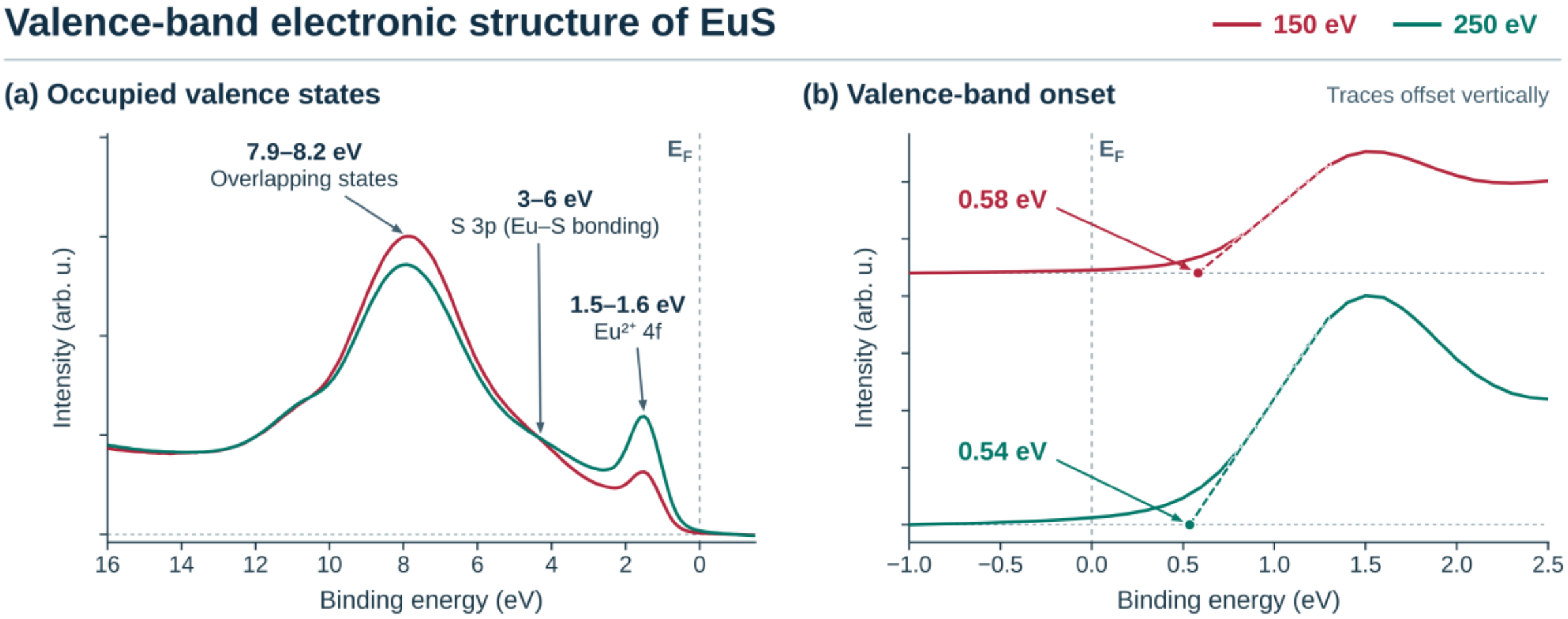

| Spectral feature | Binding energy (eV) | Orbital contribution |
| --- | --- | --- |
| Near edge | 1.5–1.6 | Localized $Eu^{2+}$ 4f states |
| Shoulder | 3–6 | Mainly S 3p in Eu–S bonds |
| Main maximum | 7.9–8.2 | Overlapping occupied states |
| Deeper region | 10–16 | Deeper states and inelastic background |

| Parameter | 150 eV | 250 eV |
| --- | --- | --- |
| VBM offset (eV) | 0.58 | 0.54 |
| Work function, $\Phi$ (eV) | 3.54 (150 eV cutoff) | |
| Ionization energy (eV) | 4.12 | 4.08 |
| Data acquisition depth (nm) | 1.7–2.0 | 2.3–2.6 |

**Figure 16.** Valence-band spectra of EuS at 150 and 250 eV. (a) Spectra normalized to the integrated intensity from 0 to 16 eV, showing the $Eu^{2+}$ 4f maximum and the Eu–S bonding band. (b) Vertically displaced leading edges with linear extrapolations over 0.9–1.3 eV. Both ionization energies use the work function from the 150 eV cutoff.

#### 3.6.3.3 $MoS_2$ — Mo 4d–S 3p hybridization and the valence edge

Figure 17 compares the $MoS_2$ valence spectra at 50 and 150 eV and shows the linear fits used to determine the valence-band offsets. Both spectra exhibit a broad maximum at 6.7–6.8 eV from S 3p–Mo 4d bonding states (Figure 17a). Mo 4d character is most pronounced in the 2.0–3.4 eV band, with S 3p mixing extending through the 3.5–5.0 eV shoulder [7, 15]. Deeper occupied states overlap the inelastic background between 11 and 14 eV. The VBM offsets of 0.54 and 0.61 eV give a mean of $0.58 \pm 0.05$ eV. The cutoffs at 13.29 and 13.04 eV yield $\Phi$ = 3.84 and 3.59 eV and IE = 4.38 and 4.20 eV, respectively. The mean values are $\Phi = 3.71 \pm 0.18$ eV and IE = $4.29 \pm 0.13$ eV.

Jones et al. [7] measured $\Phi$ = 5.30 eV and IE = 5.86 eV by X-ray photoemission on bulk $MoS_2$. Their implied VBM offset of 0.56 eV differs from ours by only 0.02 eV. The film work function and IE are lower by 1.59 and 1.57 eV, respectively. A displacement of $E_F$ alone at fixed valence and vacuum levels would leave IE unchanged. Addou et al. [209] measured work functions of 4.4–5.3 eV by Kelvin probe on freshly exfoliated natural $MoS_2$. Markeev et al. [251] obtained $4.54 \pm 0.03$ eV on Au and $4.46 \pm 0.09$ eV on Al for transferred $MoS_2$ monolayers by KPFM. The lowest value for natural $MoS_2$ exceeds the film mean by 0.69 eV. The $Mo^{6+}$ component assigned to $MoO_3$ accounts for 10.8% of Mo 3d. The lattice sulfide fraction of S 2p rises from 64.6% to 78.5% with data acquisition depth. The O 1s fit assigns 54.7% to hydroxyl and C–O species at 532.62 eV (Section 3.5). Such adsorbates can alter the surface dipole [80, 81]. Lee et al. [80] observed an increase in monolayer $\Phi$ from 4.04 to 4.47 eV during controlled $O_2$ exposure.

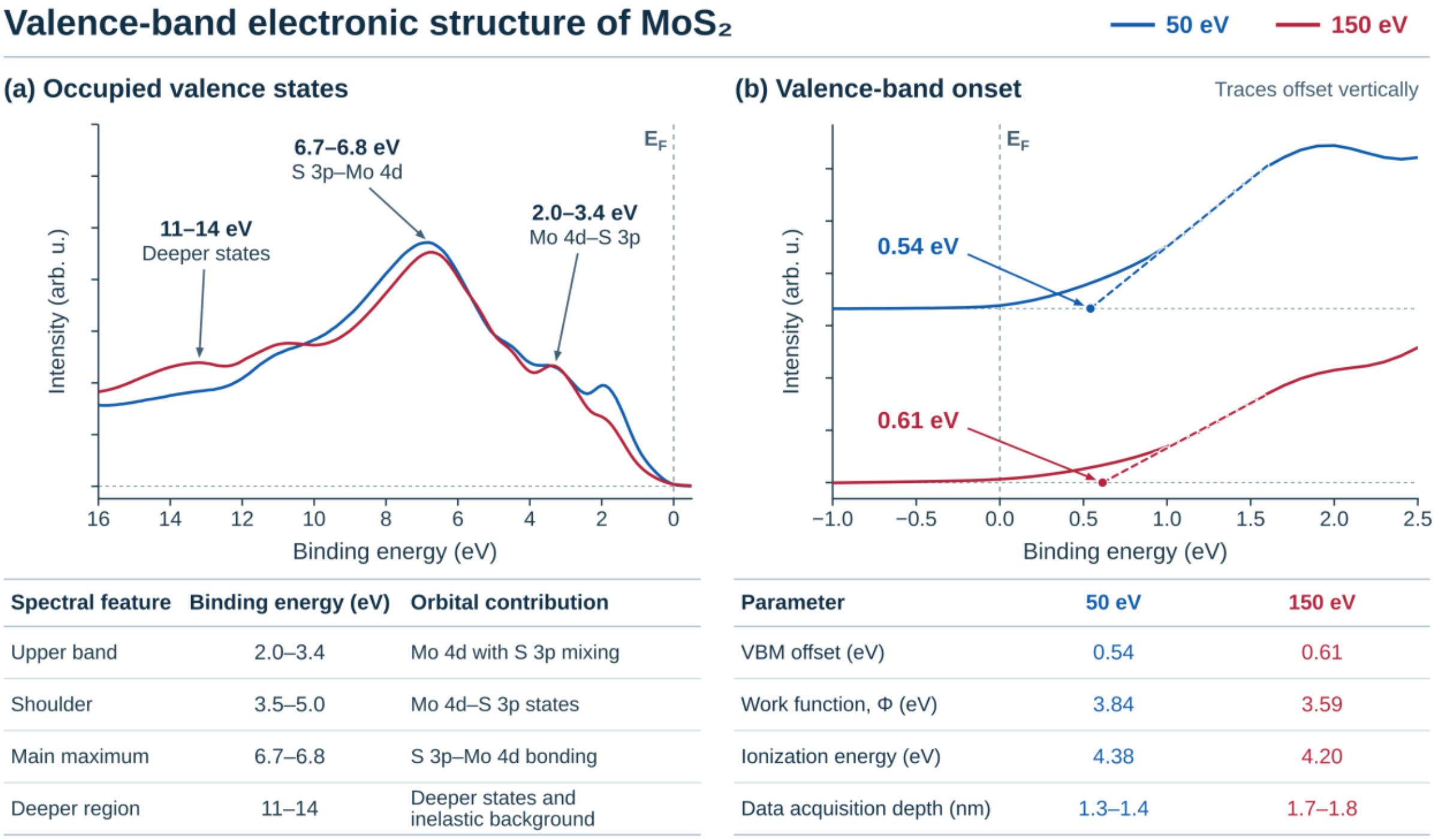

| Spectral feature | Binding energy (eV) | Orbital contribution |
| --- | --- | --- |
| Upper band | 2.0–3.4 | Mo 4d with S 3p mixing |
| Shoulder | 3.5–5.0 | Mo 4d–S 3p states |
| Main maximum | 6.7–6.8 | S 3p–Mo 4d bonding |
| Deeper region | 11–14 | Deeper states and inelastic background |

| Parameter | 50 eV | 150 eV |
| --- | --- | --- |
| VBM offset (eV) | 0.54 | 0.61 |
| Work function, $\Phi$ (eV) | 3.84 | 3.59 |
| Ionization energy (eV) | 4.38 | 4.20 |
| Data acquisition depth (nm) | 1.3–1.4 | 1.7–1.8 |

**Figure 17.** Valence-band spectra of $MoS_2$ at 50 and 150 eV. (a) Spectra normalized to the integrated intensity from 0 to 16 eV. (b) Vertically displaced leading edges with dashed linear fits over 1.0–1.6 eV. The intercepts give the VBM offsets from $E_F$. The tables list orbital contributions, electronic energies and estimated data acquisition depths.

# 4. Comparison of surface chemistry, energy alignment and occupied states in sulfide films

## 4.1 Valence-band positions and work functions

Table 15 compares the measured work functions, derived ionization energies and principal occupied states of the five films. Table 16 links each valence edge to the local bonding environments identified by core-level spectroscopy. The work function ($\Phi$) is the energy required to remove an electron from the Fermi level to vacuum. The ionization energy (IE) measures the corresponding energy from the valence-band maximum (VBM). The difference is the valence offset $\Delta_V = E_F - E_{VBM}$, so $IE = \Phi + \Delta_V$ [94]. With the local vacuum level of each film set to zero, $E_F = -\Phi$ and $E_{VBM} = -IE$ (Figure 18). The work function increases from EuS (3.54 eV) through $Eu_3S_4$ (3.61 eV), $MoS_2$ (3.71 eV) and $HfS_2$ (3.87 eV) to $ReS_2$ (4.25 eV). $Eu_3S_4$ has the lowest mean IE (3.83 eV), followed by EuS (4.10 eV), $MoS_2$ (4.29 eV), $ReS_2$ (5.16 eV) and $HfS_2$ (5.23 eV). $MoS_2$ ranks third in both series. Including the valence offset reverses the order within the EuS–$Eu_3S_4$ and $HfS_2$–$ReS_2$ pairs.

**Table 15. Work functions, ionization energies and principal occupied states of the five sulfide films.** Binding energies refer to $E_F$. Section 3.6 describes how the onsets and work functions were measured.

| Sulfide | Work function $\Phi$ (eV) | Ionization energy (eV) | Occupied features below $E_F$ (eV) |
| --- | --- | --- | --- |
| **$Eu_3S_4$** | 3.61 ± 0.02 | 3.83 ± 0.03 | $Eu^{2+}$ 4f at 1.05, Eu–S at 2–6, broad peak near 8 |
| **EuS** | 3.54 | 4.10 | $Eu^{2+}$ 4f at 1.5–1.6, shoulder at 3–6, peak at 7.9–8.2 |
| **$HfS_2$** | 3.87 ± 0.03 | 5.23 ± 0.06 | Upper band at 2–4, peak at 5.5–6.0, states at 7–8 |
| **$MoS_2$** | 3.71 ± 0.18 | 4.29 ± 0.13 | Mo–S bands at 2.0–3.4 and 3.5–5.0, maximum at 6.7–6.8 |
| **$ReS_2$** | 4.25 ± 0.05 | 5.16 ± 0.06 | Maxima at 2.8–2.9 and 5.8–5.9, shoulder at 3.9–4.0 and S 3s near 14.3 |

The assignments in Table 16 draw on the metal, S 2p and O 1s spectra. In Figures 13–17 of Section 3.6, panel (a) shows the occupied bands and panel (b) gives the onset relative to $E_F$. The peak maximum identifies where a band contributes most strongly to the spectrum. Its leading edge determines the onset used to calculate IE.

**Table 16. Orbital character of the valence edge and near-surface bonding in the five sulfide films.**

| Sulfide | Occupied states | Valence edge | Near-surface coordination |
| --- | --- | --- | --- |
| **$Eu_3S_4$**<br>Fig. 15 | $Eu^{2+}$ 4f and deeper $Eu^{3+}$ multiplets | Nearest to $E_F$ (0.22 eV below) | Intrinsic mixed valence, Eu–O sites and surface S–S environments |
| **EuS**<br>Fig. 16 | $Eu^{2+}$ 4f states and Eu–S bonding | 0.34 eV farther below $E_F$ than in $Eu_3S_4$ | Eu–O sites and a $Eu^{3+}$ contribution in a formally divalent sulfide |
| **$HfS_2$**<br>Fig. 13 | S 3p bonding with Hf 5d mixing | Farthest below $E_F$ (1.36 eV) | Hf–O–S and $HfO_x$ dominate shallow Hf 4f. Lattice sulfide dominates S 2p. |
| **$MoS_2$**<br>Fig. 17 | Hybridized Mo 4d and S 3p states | Within 0.02 eV of the EuS onset | $Mo^{4+}$ in $MoS_2$ and $Mo^{6+}$ in $MoO_3$ account for 89.2% and 10.8% of Mo 3d. |
| **$ReS_2$**<br>Fig. 14 | Re 5d–S 3p and deeper S 3p states | 0.45 eV closer to $E_F$ than in $HfS_2$ | $ReO_2$ dominates shallow Re 4f. Both S 2p components retain Re–S bonds. |

Figure 18 separates the ionization energy of each film into the work function (green arrow) and the offset between the occupied edge and the Fermi level (gray bracket). $Eu^{2+}$ 4f states dominate both europium sulfide edges (Figures 15a and 16a) [3, 244]. In $Eu_3S_4$, $Eu^{3+}$ multiplets overlap the sulfur band near 8 eV, where oxygen-coordinated Eu may also contribute [20, 243]. The EuS onset lies 0.34 eV farther below $E_F$ than that of $Eu_3S_4$ (Figures 15b and 16b). Its work function is 0.07 eV lower, so its IE is 0.27 eV higher (Figure 18). In $MoS_2$, hybridized Mo 4d and S 3p states form the upper band (Figure 17a) [7, 15], consistent with the predominance of $Mo^{4+}$ in Mo 3d (Table 16). Despite their different edge states, EuS and $MoS_2$ have nearly identical offsets of 0.56 and 0.58 eV (Figures 16b and 17b). Of the 0.19 eV difference in mean IE, 0.17 eV comes from $\Phi$, comparable to the 0.18 eV spread in the $MoS_2$ work function.

The Hf 4f and S 2p fractions describe different atomic populations. In $HfS_2$, oxygen-coordinated Hf contributes 93.8% of the shallow Hf 4f signal, while Hf–S accounts for 90.3% of S 2p at 1.43 nm and 89.3% at 2.08 nm (Figures 2b and 7a,b). Mixed Hf–O–S sites can contribute to both signals. In $ReS_2$, $ReO_2$ accounts for 92.5–93.0% of shallow Re 4f, yet both S 2p components retain Re–S character. The sulfide fraction of Re 4f rises from 7.5% to 74.6% as the acquisition depth increases from 1.41 to 3.99 nm (Figures 3 and 8). At 250 eV, the Hf 5d–S 3p band at 2–4 eV (Figure 13a) [6, 234] and the Re 5d–S 3p features at 2.8–2.9 and 3.9–4.0 eV (Figure 14a) [8, 237] gain intensity relative to the deeper bands. Compared with $HfS_2$, $ReS_2$ has a 0.45 eV smaller offset (Figures 13b and 14b) and a 0.38 eV higher $\Phi$. Their mean IE values differ by just 0.07 eV (5.16 eV for $ReS_2$ and 5.23 eV for $HfS_2$). The 0.07 eV difference is comparable to the spread of 0.06 eV reported for each film. These measurements do not establish a reliable ordering of the two valence edges.

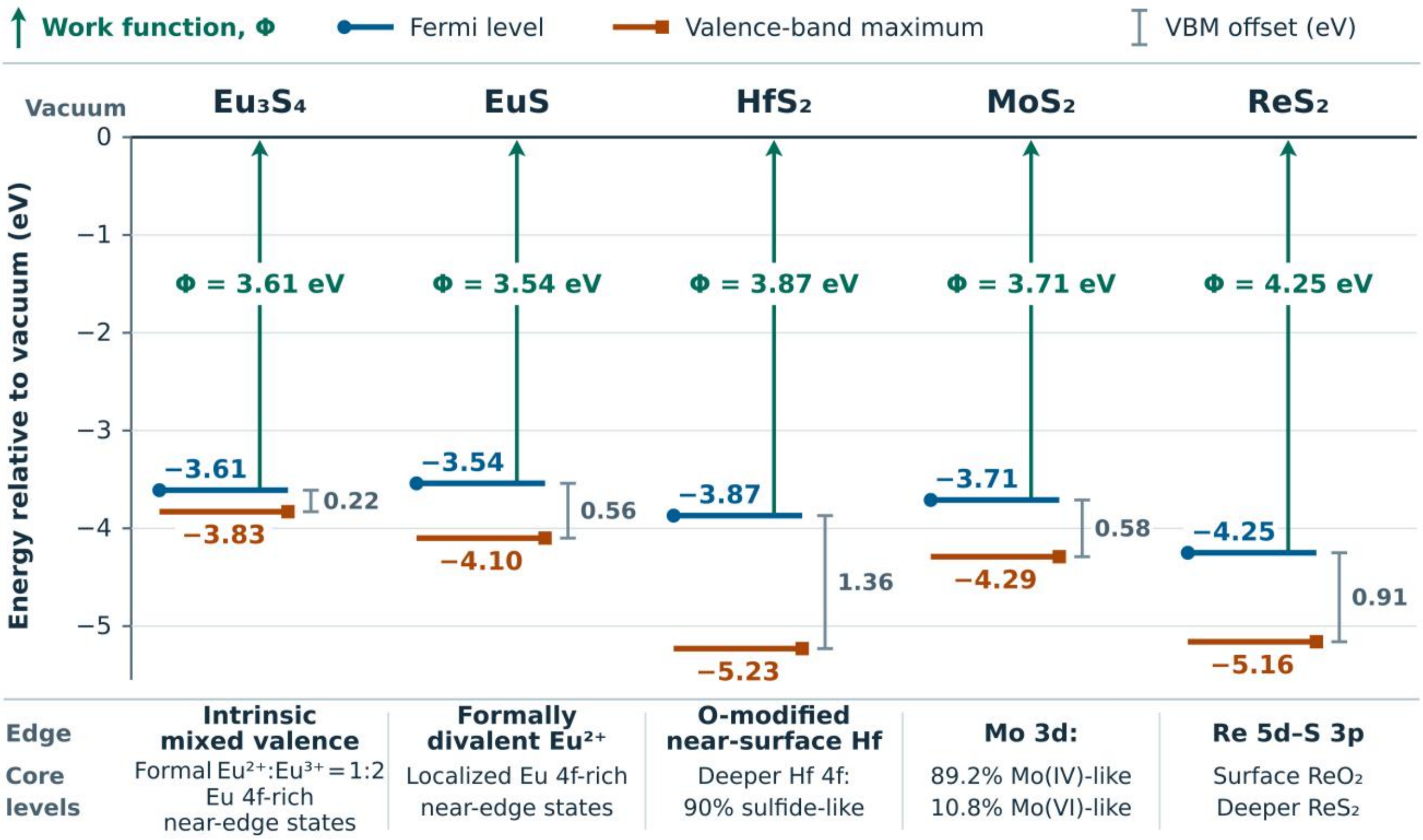

**Figure 18.** Work functions, Fermi levels and valence edges of the five sulfide films. Green arrows give $\Phi = E_{\mathrm{vac}} - E_{\mathrm{F}}$. Blue circles mark $E_{\mathrm{F}}$ and orange squares mark $E_{\mathrm{VBM}}$ for $E_{\mathrm{vac}} = 0$. Gray brackets give the separation between the two levels. The lower labels summarize Table 16. Table 15 gives the reported spreads in $\Phi$ and IE.

## 4.2 Work functions of deposited films and reference surfaces

Table 17 compares the measured work functions with published values for the same compounds. EuS lies above the value for annealed EuS on tungsten. All three disulfide films lie below their respective reference surfaces, including those measured by photoemission. We found no independent measurement of $\Phi$ for $Eu_3S_4$, so we compare it with EuS prepared in the same study.

**Table 17.** Work functions of the deposited films and reference surfaces. Each literature value is paired with the specimen and method used to obtain it.

| Sulfide | This work $\Phi$ (eV) | Literature $\Phi$ (eV) | Reference surface and measurement method |
| --- | --- | --- | --- |
| **$Eu_3S_4$** | 3.61 ± 0.02 | — | No independent measurement found |
| **EuS** | 3.54 | 3.1 ± 0.3 | Annealed EuS/W tips, field emission [246] |
| **$HfS_2$** | 3.87 ± 0.03 | 5.21 ± 0.10 | Vacuum-cleaved single crystal, UPS [95] |
| **$MoS_2$** | 3.71 ± 0.18 | 5.30 ± 0.10 | Bulk crystal, laboratory XPS [7] |
| | | 4.4–5.3 | Exfoliated natural crystals, Kelvin probe [209] |
| | | 4.54 ± 0.03 | Transferred monolayer on Au, KPFM [251] |
| | | 4.46 ± 0.09 | Transferred monolayer on Al, KPFM [251] |
| | | 4.04 | Monolayer in vacuum, Kelvin probe [80] |
| | | 4.47 | Monolayer in $O_2$, Kelvin probe [80] |
| **$ReS_2$** | 4.25 ± 0.05 | ≈4.8 | Exfoliated layers, KPFM [83] |
| | | 5.0 | $ReS_2$ nanosheets on carbon cloth, UPS [252] |
| | | ≈5.1 | Black phosphorus/$ReS_2$ junction, KPFM [238] |

Eckstein et al. [246] derived work functions of 1.8 eV for freshly evaporated EuS on tungsten tips and 3.1 ± 0.3 eV after annealing. Their field-emission analysis assumes that coating preserves the tip geometry. The change in emission pattern after annealing illustrates why preparation and geometry matter in comparing these values with our planar film on Si(100). Our $\Phi$ of 3.54 eV is 0.44 eV above the annealed-tip value, a smaller difference than the 1.3 eV change between the two tip preparations. Our EuS value lies within the 3.3 ± 0.3 eV interval used in the EuS/W model of Müller et al. [247]. Their estimated energy of about 4 eV for removing a 4f electron is also close to our IE of 4.10 eV. Osterhoudt et al. [248] adopted 3.3 eV in their EuS/$Bi_2Se_3$ analysis. The work functions of EuS and $Eu_3S_4$ differ by only 0.07 eV despite the different origins of their $Eu^{3+}$ signals. $Eu_3S_4$ is intrinsically mixed-valent [20]. In formally divalent EuS, the combined $Eu^{3+}$ and Eu–O signals support surface oxidation [9, 250].

For $HfS_2$, Ludwig et al. [95] measured 5.21 ± 0.10 eV on a vacuum-cleaved crystal, 1.34 eV above the 3.87 eV obtained for our air-exposed film using the energy reference in Section 2.4. The substrate reference of 5.12 eV used by Iwicki et al. [253] exceeds our result by 1.25 eV. The Hf–O–S and $HfO_x$ signals indicate that the air-exposed film differs chemically from the freshly cleaved $HfS_2$ surface. Iordanidou et al. [129] predicted strong Hf–O bonding when oxygen replaces sulfur. Such local charge redistribution can change the surface dipole and hence the vacuum level [94]. Azobenzene adsorption lowered $\Phi$ by 0.25 eV on cleaved $HfS_2$ [95]. This result shows that adsorbates can alter $\Phi$, although oxidation may produce a shift of different magnitude or sign. The 6.70 and 7.03 eV values calculated by Guo and Robertson [236] for bulk and monolayer $HfS_2$ are ionization energies and exceed the film IE by 1.47 and 1.80 eV, respectively.

$MoS_2$ provides a direct test of whether a shift in $E_F$ can account for the difference. Jones et al. [7] obtained $\Phi$ = 5.30 eV and IE = 5.86 eV for a bulk crystal. Their implied offset of 0.56 eV differs from our 0.58 ± 0.05 eV by only 0.02 eV, although $\Phi$ and IE are lower in the film by 1.59 and 1.57 eV. A shift of $E_F$ alone at fixed vacuum and valence levels would leave IE unchanged. A surface dipole that shifts the vacuum level would move $\Phi$ and IE together, as would a systematic difference in determining the secondary-electron cutoff [94, 242]. Addou et al. [209] attributed the 4.4–5.3 eV range on natural $MoS_2$ to local variations in defects and impurities. Our film lies 0.69 eV below the lower limit. Markeev et al. [251] measured 4.54 eV on Au and 4.46 eV on Al. The monolayer values differed by just 0.08 eV even though the supporting electrodes differed by 0.8 eV. They attributed this weak substrate dependence to Fermi-level pinning. Both monolayer values exceed ours by at least 0.75 eV, so changing the support alone in that system had a much smaller effect than the observed film-to-monolayer difference. Lee et al. [80] found that $O_2$ exposure raised the work function of monolayer $MoS_2$ from 4.04 to 4.47 eV. Our value is 0.33 eV below their vacuum measurement and 0.76 eV below their $O_2$-exposed value. In our spectra, $MoO_3$ contributes 10.8% of Mo 3d, while the O 1s fit assigns 54.7% to hydroxyl and C–O species.

For $ReS_2$, Park et al. [83] found about 4.8 eV with little dependence on layer thickness. Shim et al. [238] obtained about 5.1 eV on the $ReS_2$ region of a black phosphorus/$ReS_2$ junction. These local measurements exceed our 4.25 eV by about 0.55 and 0.85 eV. A comparable difference persists in photoemission. Zhang et al. [252] measured a cutoff of 16.2 eV with 21.2 eV photons on $ReS_2$ nanosheets. Their work function of 5.0 eV and valence onset of about 0.8 eV imply an IE of about 5.8 eV. The offset thus differs from ours by only about 0.1 eV, while $\Phi$ differs by 0.75 eV. Bangolla et al. [44] observed surface electron accumulation in $ReS_2$ and proposed a contribution from sulfur vacancies. Redistribution of charge at these sites can shift $E_F$ relative to the valence edge. The Re–O-rich surface in our film can also modify the vacuum level. As in $MoS_2$, the small difference in valence offsets compared with the much larger difference in $\Phi$ argues against a shift in $E_F$ alone. Of the five isolated surfaces in Figure 18, EuS and $ReS_2$ have the largest work-function difference (0.71 eV). Charge redistribution and interface dipoles can change their alignment after contact [94, 251]. For gas sensing, tracking both $\Phi$ and the valence offset during adsorption would show whether the energy required to remove a valence electron changes. At constant offset, IE follows $\Phi$. Equal and opposite changes in $\Phi$ and the offset leave IE unchanged [80, 94].

## 5. Conclusions

The comparison of $Eu_3S_4$, EuS, $HfS_2$, $MoS_2$ and $ReS_2$ thin films reveals relationships between depth-dependent chemical-state distributions, local metal–sulfur and metal–oxygen coordination, occupied electronic states and vacuum-referenced electronic energy alignment. The five sulfides encompass intrinsically mixed-valent and formally divalent europium compounds together with transition-metal disulfides exhibiting distinct electronic configurations and metal–sulfur bonding environments. Their investigation within a common photoelectron spectroscopic framework enables direct comparison of the chemical and electronic responses of these materials to near-surface modification. Variation of the excitation energy changes the photoelectron kinetic energy and attenuation length, allowing surface and subsurface chemical environments to be investigated without sequential material removal or the accompanying risk of ion-induced reduction, preferential sulfur removal and chemical reconstruction. The specimen details in Table 1 and the photon energies in Sections 2.2 and 2.4 provide the basis for comparing the spectra. Each spectrum integrates emission from the surface and the material beneath it. The calculated acquisition depths therefore describe overlapping sampling volumes.

The Eu 4d measurements establish a comparative spectroscopic reference for distinguishing intrinsic mixed valence in $Eu_3S_4$ from surface-related chemical modifications in EuS (Figures 4 and 5 and Tables 6 and 7). In $Eu_3S_4$, the effective $Eu^{2+}$ doublet occurs at 128.16 and 133.76 eV, while the $Eu^{3+}$ doublet occurs at 136.27 and 141.68 eV, corresponding to effective energy separations of 5.60 and 5.41 eV, respectively. The fitted $Eu^{2+}$ and $Eu^{3+}$ contributions account for 9.73% and 90.27% of the Eu 4d intensity. The enhanced trivalent spectral contribution relative to the formal bulk $Eu^{2+}$:$Eu^{3+}$ population ratio of 1:2 is consistent with additional oxygen-modified europium environments near the surface. In formally divalent EuS, the corresponding $Eu^{2+}$ and $Eu^{3+}$ contributions account for 11.38% and 88.62% of the fitted Eu 4d intensity. The similarity of the higher-binding-energy contributions in these two chemically distinct sulfides demonstrates the importance of considering multiplet structure, final-state screening and complementary oxygen, sulfur and valence-band measurements when interpreting europium oxidation states. The extensive Eu 4d literature compilation in Table 7 further illustrates the overlap between divalent europium contributions, trivalent europium satellite features and binding energies reported for different europium compounds. The $Eu^{3+}$ centers measured in EuS differ by 0.54–0.64 eV from those reported for EuS nanocrystals [47], whereas the corresponding $Eu^{2+}$ centers differ by 1.10–1.55 eV. Differences in surface oxidation, specimen morphology, data acquisition depth, energy referencing and multiplet treatment can contribute to these variations. The fitted Eu 4d spectral fractions consequently require interpretation within the experimental and spectroscopic conditions of each investigation. Their comparison with the S 2p, O 1s and occupied Eu 4f states provides a more reliable distinction between intrinsic europium valence and surface-related chemical modification.

$HfS_2$ exhibits a pronounced redistribution of metal–sulfur and metal–oxygen coordination with data acquisition depth (Figure 2 and Tables 3 and 4). At an estimated depth of 1.5–2 nm, oxygen-modified Hf environments associated with Hf–O–S and $HfO_x$ account for 93.8% of the Hf 4f intensity. At 4–6 nm, the Hf–S contribution increases to 90.0%. The Hf–S doublet remains at 16.88 and 18.55 eV, with a spin–orbit separation of 1.67 eV, whereas the oxygen-associated doublet exhibits a positive chemical shift of approximately 0.98–0.99 eV. These values agree closely with the published Hf–S doublet of 16.9 and 18.6 eV for $HfS_2$ on Au [124] and the approximately 1.0 eV chemical shift reported for multilayer $HfS_2$ [127]. The Hf 4f component positions change by at most 0.01 eV across the two measurements, although the relative areas change substantially.

The S 2p spectra show a different response. At estimated acquisition depths of 1.43, 2.08, 3.23 and 3.91 nm, sulfide-like sulfur accounts for 90.3%, 89.3%, 92.6% and 94.9% of the fitted S 2p area, respectively (Figure 7 and Table 10). The contribution assigned to oxygen-modified sulfur is largest in the two most surface-sensitive spectra (9.7% and 10.7%) and falls to 7.4% and 5.1% at greater depths. The sulfide S $2p_{3/2}$ peak shifts from 161.30 to 160.45 eV, while the second component shifts from 162.44 to 161.76 eV. The dominance of Hf–S in S 2p, despite extensive oxygen coordination in the shallow Hf 4f spectrum, is consistent with mixed Hf–O–S environments. Each fitted fraction refers to the signal from its own core level.

In $MoS_2$, the $Mo^{4+}$ doublet at 229.38 and 232.52 eV accounts for 89.2% of the fitted Mo 3d intensity, while the $Mo^{6+}$ doublet at 232.91 and 236.05 eV accounts for 10.8% (Figure 6 and Table 8). Both doublets exhibit a spin–orbit separation of 3.14 eV, and the corresponding $3d_{5/2}$ components are separated by 3.53 eV. The dominant $Mo^{4+}$ binding energies agree within 0.02 eV with those reported by Jiménez-Arévalo et al. [175], while the $Mo^{6+}$ positions closely approach published values for crystalline $MoO_3$ (Table 9). The separation of only 0.39 eV between $Mo^{4+}$ $3d_{3/2}$ and $Mo^{6+}$ $3d_{5/2}$ highlights the importance of accounting for overlapping contributions during spectral decomposition. The S 2p results independently establish the preferential occurrence of modified sulfur environments near the surface. The lattice sulfide contribution increases from 64.6% to 78.5% between 1.41 and 1.99 nm, accompanied by decreasing contributions from undercoordinated sulfur and disulfide/polysulfide environments (Figure 10 and Table 13).

$ReS_2$ exhibits substantial depth-dependent changes in both chemical-state contributions and core-level binding energies (Figure 3 and Table 5). The $ReO_2$-associated contribution accounts for 92.5–93.0% of the Re 4f intensity at acquisition depths of 1.41–1.69 nm. At 3.42 and 3.99 nm, the $ReS_2$-associated contribution increases to 71.0% and 74.6%, respectively. At the greatest acquisition depth, the $ReS_2$ doublet occurs at 41.77 and 44.20 eV, with a spin–orbit separation of 2.43 eV, while the $ReO_2$ doublet occurs at 42.34 and 44.77 eV. The $ReS_2$ $4f_{7/2}$ binding energy agrees within 0.07 eV with the published reference value of 41.70 eV [118, 132]. The literature compilation in Table 5 reveals a considerably broader distribution of $ReS_2$ $4f_{7/2}$ binding energies, extending from 41.40 to 42.60 eV, compared with the relatively consistent spin–orbit separations of approximately 2.40–2.50 eV. The latter provide an additional criterion for assessing Re chemical-state assignments across specimens prepared and measured under different conditions.

The comparative sulfur analysis demonstrates the sensitivity of S 2p binding energies to local coordination and electronic structure across the five sulfides (Figures 7–11 and Tables 10–13). At the shallowest investigated depths, lattice S $2p_{3/2}$ binding energies increase from 160.70 eV in EuS and

160.79 eV in $Eu_3S_4$ to 161.30 eV in $HfS_2$, 162.30 eV in $MoS_2$ and 162.88 eV in $ReS_2$. This 2.18 eV range occurs despite the common formal $S^{2-}$ oxidation state. In the two europium sulfides, the lattice sulfur binding energies converge to 160.73 eV at greater acquisition depths, although the lattice sulfide contributions differ substantially, reaching 56.1% in $Eu_3S_4$ and 28.9% in EuS. The lattice binding energy shifts by at most 0.06 eV in the europium sulfides and $MoS_2$ over their measured intervals. The largest decrease, 0.85 eV, occurs in $HfS_2$ over the wider interval of 1.43–3.91 nm. In $ReS_2$, the S 2p maximum shifts by −0.95 eV between 1.45 and 3.46 nm. The fitted peaks shift to lower binding energy by 0.74 and 0.80 eV for lattice and vacancy-associated sulfur, respectively (Figure 8 and Table 11). The latter assignment is supported by published vacancy-related spectra [189].

The O 1s measurements provide complementary evidence for differences in metal–oxygen bonding, hydroxylation and surface adsorption (Figure 12 and Table 14). The Hf–O and Re–O contributions occur at 529.91 and 531.50 eV and account for 61.6% and 72.0% of their respective O 1s intensities. The Eu–O components at 528.73 eV in $Eu_3S_4$ and 528.68 eV in EuS agree closely with published europium oxide binding energies [218, 220]. Their relative contributions increase from 10.6% in $Eu_3S_4$ to 26.9% in EuS, supporting the importance of surface oxidation in formally divalent EuS. For $MoS_2$, 54.7% of O 1s is found to be in hydroxyl and C–O environments. The Mo–O component reaches to 30.0% and 531.60 eV. The overlap between published oxide, hydroxyl and adsorbate binding energies demonstrates the value of interpreting O 1s spectra alongside the corresponding metal and sulfur core levels.

The valence-band spectra connect the metal and sulfur assignments to the occupied electronic states (Figures 13–17 and Tables 15 and 16). Localized $Eu^{2+}$ 4f states dominate the occupied edges of $Eu_3S_4$ and EuS, with maxima at 1.05 and 1.5–1.6 eV below the Fermi level, respectively. $HfS_2$ exhibits predominantly S 3p bonding states with Hf 5d mixing, while hybridized Mo 4d–S 3p and Re 5d–S 3p states characterize the upper valence bands of $MoS_2$ and $ReS_2$. The experimentally determined valence-band offsets are 0.22, 0.56, 1.36, 0.58 and 0.91 eV for $Eu_3S_4$, EuS, $HfS_2$, $MoS_2$ and $ReS_2$, respectively. The independently established metallic Fermi-edge reference permits determination of these offsets and the corresponding work functions even when the semiconducting specimens exhibit no resolved Fermi edge. The vacuum-referenced energy comparison reveals different material rankings for work function and ionization energy (Tables 15 and 16 and Figure 18).

The work functions increase in the order EuS (3.54 eV), $Eu_3S_4$ (3.61 eV), $MoS_2$ (3.71 eV), $HfS_2$ (3.87 eV) and $ReS_2$ (4.25 eV). The corresponding mean ionization energies increase in the order $Eu_3S_4$ (3.83 eV), EuS (4.10 eV), $MoS_2$ (4.29 eV), $ReS_2$ (5.16 eV) and $HfS_2$ (5.23 eV). The 0.34 eV greater valence-band offset of EuS relative to $Eu_3S_4$ exceeds their opposing work-function difference of 0.07 eV, resulting in a 0.27 eV higher ionization energy. Similarly, the 0.38 eV higher work function of $ReS_2$ relative to $HfS_2$ is largely compensated by its 0.45 eV smaller valence-band offset, leaving only 0.07 eV between their mean ionization energies. This small difference is comparable to the reported uncertainties.

Comparison with published electronic-energy measurements and calculations (Table 17 and Section 4.2) highlights the sensitivity of vacuum-referenced energies to specimen preparation and surface condition. The EuS work function exceeds the reported value for annealed EuS-coated tungsten tips by 0.44 eV [246]. The $HfS_2$ film exhibits a work function 1.34 eV below that measured on vacuum-cleaved $HfS_2$ [95], while the calculated bulk and monolayer ionization energies of 6.70 and 7.03 eV also exceed the experimental film ionization energy. For $MoS_2$, the measured work function and ionization energy lie 1.59 and 1.57 eV below the corresponding bulk-crystal values [7], although the valence-band offsets differ by only 0.02 eV. $ReS_2$ exhibits a comparable relationship between its measured valence-band offset and published photoemission results. These comparisons indicate that differences in Fermi-level position alone cannot account for the observed electronic-energy variations. Surface dipoles, oxygen coordination, adsorbates, defect-related charge redistribution and differences in secondary-electron cutoff determination may contribute to the observed discrepancies.

The experimental results and extensive quantitative literature comparisons provide a spectroscopic reference for chemical-state identification, core-level fitting and electronic-structure interpretation in rare-earth and transition-metal sulfides. The compiled binding energies, chemical shifts, spin–orbit separations, chemical-state distributions and electronic-energy parameters are relevant to both conventional laboratory-based XPS and variable-energy photoelectron spectroscopy. Combining nondestructive depth profiling with valence-band and work-function measurements provides a basis for evaluating how surface modification influences the electronic states available for interfacial charge transfer. These findings can guide future investigations of sulfide surface functionalization, semiconductor contacts, heterostructures and chemical sensing, particularly where adsorption, oxidation and changes in local coordination influence the electronic properties of the exposed surface.

## Author Contributions

E.C. and K.S. conceived the study. E.C. developed the methodology, curated the data, reviewed the literature, prepared the figures and wrote the first draft. E.C. and Z.L. conducted the experiments. E.C., Z.L. and K.S. analyzed and validated the results. E.C. and K.S. reviewed and edited the manuscript.

## Funding

Engin Ciftyürek and Klaus Schierbaum gratefully acknowledge financial support from the European Regional Development Fund (EFRE-0800672-FunALD).

## Acknowledgments

The authors acknowledge the use of the MATLine beamline at ASTRID2, ISA, Aarhus University, Denmark, for the synchrotron photoelectron spectroscopy measurements.

## Data Availability

The spectra, fitted component areas, binding energies and derived electronic energies reported in this study are presented in Figures 1–18 and Tables 3–17.

## Conflicts of Interest

The authors declare no conflicts of interest.